%% file: main.tex
\documentclass[sigconf,nonacm]{acmart}
\usepackage{popets}

\setcopyright{none}
\renewcommand\footnotetextcopyrightpermission[1]{}
\acmYear{YYYY}
\acmVolume{YYYY}
\acmNumber{X}
\acmDOI{XXXXXXX.XXXXXXX}
\acmISBN{}
\acmConference{Proceedings on Privacy Enhancing Technologies}
\usepackage{xspace}
\usepackage{amsmath}
\usepackage{multirow}
\usepackage{placeins}
\usepackage{adjustbox}
\usepackage{listings}
\usepackage{algorithm}
\usepackage{algpseudocode}
\newcommand{\method}{\textsc{String-LRA}\xspace}
\newcommand{\X}{\mathcal{X}}
\newcommand{\xs}{x^{\star}}

\begin{document}

\title[String-Based Membership Inference Against In-Context Table Synthesis]{Copied and Perturbed: A String-Based Likelihood-Ratio Membership Inference Attack on LLM In-Context Table Synthesis}

\author{Joshua Ward}
\affiliation{%
  \institution{University of California, Los Angeles}
  \city{Los Angeles}
  \state{California}
  \country{USA}}

\author{Haoyuan Cheng}
\affiliation{%
  \institution{New York University}
  \city{New York}
  \state{New York}
  \country{USA}}

\author{Yue Zhang}
\affiliation{%
  \institution{University of Utah}
  \city{Salt Lake City}
  \state{Utah}
  \country{USA}}

\author{Guang Cheng}
\affiliation{%
  \institution{University of California, Los Angeles}
  \city{Los Angeles}
  \state{California}
  \country{USA}}
\renewcommand{\shortauthors}{Anonymous}

\begin{abstract}
\input{sections/0_abstract}
\end{abstract}

\keywords{membership inference, synthetic data, large language models, in-context learning, tabular data, privacy auditing}

\maketitle

\input{sections/1_intro}

\input{sections/2_background}

\input{sections/3_threat}

\input{sections/4_method}
\input{sections/5_setup}
\input{sections/6_results}
\input{sections/7_anatomy_scale}

\input{sections/8_defenses}
\input{sections/9_discussion}


\appendix

\begin{acks}
This work was financially supported by the National AI Research Resource (NAIRR-250187) and Codas AI.
\end{acks}

\input{sections/z_mandatory}

\bibliographystyle{ACM-Reference-Format}
\bibliography{refs}

\input{sections/appendix}

\end{document}

%% file: sections/0_abstract.tex
Large Language Models (LLMs) have recently been shown to be excellent generators of tabular synthetic data for small training datasets through in-context learning. Privacy audits of tabular synthetic data, however, largely rely on Membership Inference Attacks (MIAs) that search for overly dense regions of the feature space. LLMs instead generate a table as text: they memorize the categorical values and digit patterns of their context and often reproduce them with small numeric perturbations, a signal that feature-space attacks can miss. We propose the String Likelihood Ratio Attack (\method), a no-box MIA that targets string memorization and perturbation in LLM-generated tabular data. \method uses character and digit Witten–Bell Character Tries fit on a reference sample to estimate a likelihood ratio that weighs whether the values of a synthetic row were reproduced from a target record, exactly or within a neighborhood of its numeric strings, or drawn from the population by chance. In a benchmark of nine generators and 34 datasets, \method outperforms existing string-space attacks and the strongest corresponding baseline among ten feature-space attacks for AUC on every generator. In ablations, we find that \method is insensitive to hyperparameters, needs only a small reference sample to achieve most of its advantage and runs in about a second of CPU time, is model agnostic, and, at the shadow budget we test, matches shadow-model attacks that assume generator access and a much greater computational budget. We further use \method to show that LLMs behaviorally differ in whether they copy values exactly or perturb them, and that many common defenses offer little protection against the attack. 

%% file: sections/1_intro.tex
\section{Introduction}
\label{sec:intro}

Synthetic data are often released to support analysis without directly
disclosing the records from which they were generated. Large language models
(LLMs) have recently expanded this approach to small tabular datasets: a data
holder can serialize a limited number of records in a prompt and generate additional rows with the same schema and statistical characteristics.
Such in-context generation requires no model training and is therefore
attractive when conventional tabular generators are difficult to fit or there is limited training data. Recent
work has applied this approach to synthetic health records
\cite{smolyak2024equity,ilaty2025synllm,ling2026mallmgan}, advocated LLMs for
health-data synthesis more broadly~\cite{smolyak2024progress}, and used them to
augment scarce labeled data~\cite{seedat2024cllm,kim2024epic}.

However, the absence of training does not imply the absence of privacy risk. Records in
the prompt form the generator's context and may influence its output at the
level of complete rows, individual fields, or character sequences. This issue
is especially important for small datasets, where each record constitutes a
substantial fraction of the context. Moreover, membership can itself be
sensitive: learning that a person appears in a clinic, benefit program, or
other narrowly defined dataset may disclose information even when no complete
record is reconstructed. Membership inference attacks (MIAs) therefore provide
a standard empirical instrument for auditing synthetic-data releases
\cite{shokri2017mia,stadler2022groundhog,houssiau2022tapas}.

Existing MIAs for tabular synthetic data primarily operate in \emph{feature
space}~\cite{chen2020ganleaks,vanbreugel2023domias,ward2025genlra,
stadler2022groundhog,houssiau2022tapas}. They encode each record as a numerical
vector and detect membership through proximity to the release or excess
synthetic density near the target. This abstraction is natural for generators
that model tabular records directly in feature space. An LLM, however,
usually generates a serialized record autoregressively as text. Its output may preserve
a rare categorical value, a distinctive digit sequence, or several fields from
a context record without reproducing the entire feature vector. Conventional
distances do not distinguish an exact match on a rare value from a coincidental
match on a common value, and record-level density estimates can dilute the
evidence from one reproduced field with variation in the remaining fields.

LevAtt~\cite{ward2026levatt} was the first attack to address this mismatch
directly by comparing serialized target and synthetic records with the Levenshtein edit
distance under a no-box threat model. Its results, together with the in-context privacy evaluation of
Byun et al.~\cite{byun2025risk}, demonstrate that string-space leakage is
relevant to LLM-based tabular generation and that this regime can induce extreme privacy leakage in the form of context example identification. While the results of LevAtt are impressive, edit distance remains a
heuristic privacy score, and its main weakness is how it treats numbers. It
treats the distance between strings uniformly, in units of one edit, which
may not capture a generator's perturbation or memorization tendencies. It
also has no notion of how common a value, or a value near it, is in the
population. As a result, it cannot distinguish strong evidence of
memorization from a match that is likely to occur by chance.

We address this limitation with the \emph{String Likelihood Ratio Attack}
(\textsc{String-LRA}), a no-box MIA for released tabular data. Instead of using a distance-to-closest-record approach as in other attacks, \method constructs a likelihood ratio test based on the likelihoods of observing fields represented as text in the synthetic data given a candidate record and population data. Here, we employ character-level
Witten--Bell tries fitted to a disjoint reference sample to estimate the
population probability of each sequential field value. \method then compares two
release likelihoods: a reference-only likelihood corresponding to a
non-member, and a candidate-conditioned likelihood that assigns additional
probability to values reproduced from the target evaluated over a neighborhood of numerically close values. \method aggregates evidence of context-record memorization across the numeric and categorical string representations of fields and
released rows into a log-likelihood ratio measured in bits. The attack requires only the
released table, the target record, and a population reference sample; it assumes neither knowledge of the generator nor query access. \method is therefore a computationally efficient attack that can be applied to any generic language model using in-context tabular data generation.

We evaluate the attack across nine large language models from multiple model families,
34 datasets, and 4{,}088 synthetic releases. We compare against string- and
feature-space no-box attacks, examine the additional power obtained by shadow
generation, characterize the forms of leakage exhibited by different
generators, and evaluate post-processing and generation-time defenses. Our
contributions are as follows:

\begin{itemize}
  \item \textbf{A likelihood ratio attack for string memorization and
  perturbation.} We propose \method, a no-box MIA that utilizes a likelihood ratio testing framework to score each value a
  synthetic release reproduces from a target record by how rare categorical and numeric digit strings are relative to the
  population using a trie structure (Section~\ref{sec:method}).

  \item \textbf{An effective and deployable audit.} Across nine LLMs, 34 datasets
  and 4{,}088 synthetic releases, \method is ahead of LevAtt and of the strongest corresponding
  baseline among ten feature-space attacks in AUC on every generator. On average, its AUC is 18.8 percentage points above chance, against 14.3 for LevAtt and 16.1 for DCR. It is insensitive to its
  hyperparameter and to the size of its reference set, runs in under a
  second of CPU time, and matches shadow-model attacks that utilize
  generator access at the shadow budget we test (Section~\ref{sec:results}).

  \item \textbf{A characterization of how LLMs leak.} We find that every LLM we benchmark experiences substantial privacy leakage: at a false-positive rate of 10\%, the attack identifies
  about half of the members of the two Gemma models on average. We use \method to study generator behavior, finding that some reproduce the values of their context
  exactly, whereas for others about half of the signal comes from slight perturbations of memorized examples (Section~\ref{sec:anatomy}).

  \item \textbf{An evaluation of defenses.} We find that many defenses that perturb the released synthetic data are ineffective against \method. While some sample-time defenses do defend against \method, they come at a substantial cost to data quality (Section~\ref{sec:defenses}).
\end{itemize}

These results show that the privacy of an LLM-generated table cannot be
reliably inferred from the absence of verbatim row
copies. It must instead be evaluated against attacks aligned with the
generator's output representation. \method supplies such an audit in the
realistic setting where only the release and auxiliary population data are
available.

%% file: sections/2_background.tex
\section{Background and Related Work}
\label{sec:related}

\subsection{LLM-Based Tabular Synthesis}

Language models generate tabular data by representing field values and rows as
textual token sequences that are then decoded to their numeric and categorical representations. Existing approaches follow two principal paradigms.
Fine-tuning methods such as GReaT~\cite{borisov2023great} and
REaLTabFormer~\cite{solatorio2023realtabformer} fine-tune a pretrained model on a
private table and subsequently sample synthetic rows. In-context methods leave
the model parameters unchanged and instead place examples from the private
table in the prompt~\cite{seedat2024cllm,kim2024epic,smolyak2024equity,
ling2026mallmgan,byun2025risk}. The latter require neither training nor a large
dataset, making them particularly relevant to small and potentially sensitive
tables. Other tabular foundation models such as TabPFN-v2~\cite{hollmann2025tabpfn} likewise condition on observed
tabular examples and can sample new rows following a large transformer-based architecture. While \method and its variants apply to both supervised fine-tuning and in-context generation, we focus on the latter. Recent diffusion-based approaches have demonstrated strong performance on conventional tabular synthesis benchmarks, whereas in-context generation offers a promising alternative in data-scarce settings, where fitting dataset-specific generative models may lead to overfitting. Recent work has demonstrated the effectiveness of in-context example selection for tabular synthesis~\cite{fang2025tabgenicl} and reported improvements in both fidelity and privacy under limited training data~\cite{han2026breaking}. These findings motivate our focus on the privacy risks of in-context tabular synthesis.

\subsection{Membership Inference for Synthetic Data}

Membership inference attacks seek to determine whether a target record was included in the
data used to train a model~\cite{shokri2017mia, carlini2021extracting}. In the no-box synthetic-data
setting, the attacker observes a released synthetic table and may possess a
reference sample from the same population, but does not access or query the
generator. Most attacks in this setting compare records in feature space.
Distance-to-closest-record (DCR) attacks score a target by its distance to the
nearest synthetic record, optionally relative to its nearest reference record
\cite{chen2020ganleaks}. Density-ratio attacks compare estimated synthetic and
population densities at the target; DOMIAS~\cite{vanbreugel2023domias} and
Gen-LRA~\cite{ward2025genlra} are prominent examples. These methods estimate
likelihood ratios over complete feature vectors and are designed to identify
regions in which the release is excessively concentrated relative to the
population.

Other synthetic-data MIAs use Monte Carlo statistics, discriminative models,
or measures of nearest neighbors~\cite{hilprecht2019mc,hayes2019logan,
houssiau2022tapas,ward2024dpi}. We evaluate these attacks through their
implementations in the Synth-MIA library~\cite{synthmia}. Byun et al.~\cite{byun2025risk} provide an initial
privacy evaluation of in-context tabular generators using these existing feature-space-oriented MIAs.

Instead of assuming only synthetic and reference set access, shadow attacks additionally assume knowledge of the model to generate releases from datasets whose membership
is controlled by the attacker and learn to distinguish member from non-member
behavior. Groundhog~\cite{stadler2022groundhog} and
TAPAS~\cite{houssiau2022tapas} apply this strategy to synthetic data, while
LiRA~\cite{carlini2022lira} and RMIA~\cite{zarifzadeh2024rmia} calibrate
record-specific scores against reference models. Section~\ref{sec:needs}
compares \method with attacks that have access to shadow generation and we further compare this threat model to our formalized model in Section~\ref{sec:threat}.

Membership inference against in-context learning has also been studied
in deployed models, where an adversary queries a model conditioned on
private demonstrations and analyzes its predictions or generated
text~\cite{duan2023icl,wen2024icl,hou2025neighborhood,
kulkarni2026retrievalicl}. Related work examines membership leakage
from tabular foundation models using prediction confidence and internal
attention representations~\cite{carvalho2026tabularprivacy}. In contrast,
we consider a no-box synthetic-data setting: the adversary observes a
single released synthetic table and may have a population reference
sample, but cannot query the generator or inspect its internal
representations. The attack must therefore infer membership from the
released records themselves.

\subsection{String-Space Evidence and Record Linkage}

Feature-space representations can obscure memorization that occurs in the
serialized output of a language model. LevAtt~\cite{ward2026levatt} addresses
this issue by serializing the target and synthetic records and using the
minimum Levenshtein distance as its membership score. To our knowledge, it is
the only prior synthetic-tabular MIA designed specifically for the numeric and categorical strings
produced by an LLM. \method retains this focus on the emitted representation
but replaces uniform edit costs with population-normalized likelihood ratios.
It therefore assigns greater weight to reproduction of rare values and treats
numeric proximity in value space rather than character space.

This construction is related to Fellegi--Sunter record
linkage~\cite{fellegi1969record}, in which agreement on a field provides
evidence in proportion to the rarity of that agreement. The objective here is
different: record linkage determines whether two records refer to the same
entity, whereas membership inference determines whether the released table
contains evidence that a candidate influenced the generator. 

Language models can reproduce training sequences verbatim
\cite{carlini2021extracting,carlini2023quantifying}. Defenses that suppress
only exact reproduction may therefore provide incomplete protection, because
paraphrased or otherwise transformed copies can evade verbatim filters
\cite{ippolito2023verbatim}. We study the analogous phenomenon for tabular
generation, where a model may perturb numeric values
(Section~\ref{sec:anatomy}).

For LLM-based table generators, Ward et al.~\cite{ward2026levatt} propose a
post-hoc Digit Modifier and a Tendency-based Logit Processor that flattens
digit selection during sampling. Related generation-time approaches limit the
increase in output probability attributable to a protected example
\cite{vyas2023cpk}. Section~\ref{sec:defenses} evaluates these
defense families against \method while measuring both privacy and utility.

%% file: sections/3_threat.tex
\section{Audit Setting and Threat Model}
\label{sec:threat}

\paragraph{Membership inference game.}
\label{sec:game}
In our setting, a challenger samples a private context
table $T=\{x_i\}_{i=1}^{n}\sim P^n$ from a population $P$ over a domain
$\X=\X_1\times\cdots\times\X_d$ containing numeric and categorical
attributes. The challenger provides $T$ to a generator $G$ and releases a
synthetic table $S=(s_1,\ldots,s_N)\leftarrow G(T)$. It then samples a bit
$b\sim\operatorname{Bernoulli}(1/2)$. If $b=1$, the target $\xs$ is selected
uniformly from $T$; if $b=0$, $\xs$ is sampled independently from $P$. The
attacker receives $S$, $\xs$, and an auxiliary reference sample
$R=(r_i)_{i=1}^{|R|}\sim P^{|R|}$
that is independent of $T$ and the target-selection procedure. It computes a
score $f(S,R,\xs)$ and predicts
\begin{equation}
\mathcal A(S,R,\xs)
=\mathbb I\{f(S,R,\xs)>\gamma\}
\label{eq:mia}
\end{equation}
for a threshold $\gamma$. The attack succeeds when
$\mathcal A(S,R,\xs)=b$.

This game tests whether the release contains distinguishable evidence that
$\xs$ was included in the generator's context. Under $H_0$ ($b=0$), the target
is not an element of $T$; under $H_1$ ($b=1$), it is one of the
records included in the context window of the LLM.

\paragraph{No-box attacker.}
Our primary attacker observes only the released synthetic table $S$, the target record $\xs$, and the population reference sample $R$. It
cannot inspect or query $G$, observe its prompt or logits, modify the context,
or obtain additional releases. We refer to this as the \emph{no-box} setting.
It captures both an external recipient auditing a published synthetic table
and a data holder who wishes to evaluate a release without relying on access to
the generator's internals. We assume that $R$ is disjoint from $T$ and is not
used to produce $S$. Section~\ref{sec:needs} evaluates sensitivity to its size.

This setting reflects a common synthetic-data release scenario in
which an organization distributes a static table but does not provide
recipients with access to the underlying generator or the private
records used to construct it. An external recipient may still possess
auxiliary data about a target individual and a reference sample drawn
from the relevant population, for example from public data or an
independently collected dataset. The same setting also supports
release-level auditing by a data holder who wishes to assess the
information exposed by $S$ without relying on the generator's
implementation or internals. Because the attack operates on the
release, it can be applied across generators with different
architectures and adaptation procedures.

\paragraph{Shadow-model attacker.}
A stronger Shadow-box threat model additionally assumes access or knowledge of the generator $G$. Strategies like \cite{stadler2022groundhog,houssiau2022tapas} utilize this information in tabular privacy auditing to train or generate \emph{shadow releases} from models whose membership it controls, with and
without the target, and learns from them how a release differs when $\xs$ is
a member. While these attacks have been shown to work well against older generative models, they require adversarial knowledge of the generator which may not necessarily be assumed in synthetic data release. Additionally, these attacks often use hundreds or thousands of shadow models for each target to perform auditing which can be computationally inaccessible to practioners. We therefore do not assume this threat model but evaluate shadow-model attacks as a comparison in
(Section~\ref{sec:needs}).

\paragraph{Privacy objective.}
Membership is privacy-sensitive whenever inclusion in $T$ reveals association
with a protected group, institution, condition, or event. A released row that
exactly or approximately reproduces a target can additionally disclose its
attributes, but such reconstruction is not required for success in the game.
We therefore evaluate the narrower and standard question of whether membership
can be inferred from the release~\cite{stadler2022groundhog,
houssiau2022tapas}.

\paragraph{Evaluation protocol.}
For each release, we construct a balanced evaluation set containing the $n$
members of $T$ and $n$ independently held-out non-members from $P$. We report
the area under the receiver operating characteristic curve (AUC) and the
true-positive rate (TPR) at a false-positive rate (FPR) of 10\%
(cf.~\citet{carlini2022lira}).

%% file: sections/4_method.tex
\section{Method}
\label{sec:method}

\begin{figure*}[t]
  \centering
  \includegraphics[width=\textwidth]{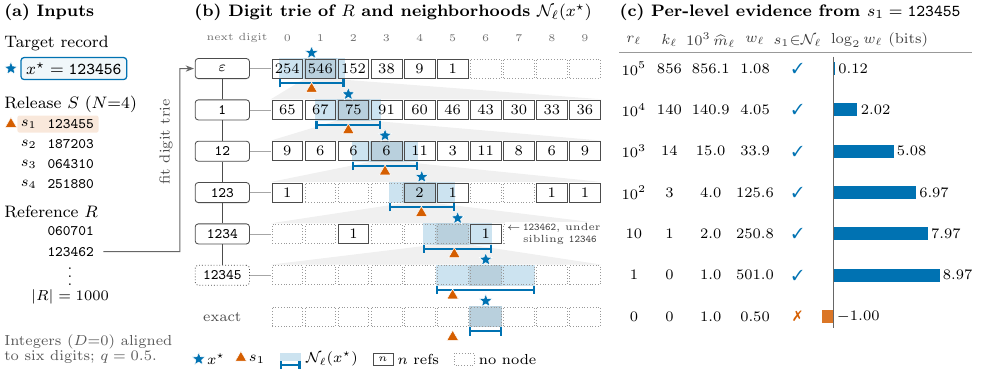}
  \caption{\textbf{Scoring a numeric target with the digit trie.} We diagram a worked example of how a trie can find evidence of membership (measured in bits) between a target, a synthetic release with a perturbed digit string, and a reference dataset.
(a)~Consider a target $\xs={123456}$, release $S$, and reference sample $R$
($|R|=1000$).
(b)~Each row expands one node on the trie path of $\xs$ into its children,
labeled with reference counts. The blue interval is the neighborhood
$\mathcal N_\ell(\xs)$ of radius $r_\ell$. Neighborhoods cross digit
boundaries (e.g., \texttt{123462} at $r_\ell=10$), and
$s_1=\texttt{123455}$ lies in every one except the exact match.
(c)~Every neighborhood except the exact match contains $s_1$; the narrower the neighborhood, the less reference mass it holds and the more bits of membership evidence it gives. Appendix~\ref{app:trie-example} works through the computation.}
  \Description{A three-panel diagram. Panel a lists the target value 123456, the rows of the synthetic release including 123455, and the reference sample of 1000 rows. Panel b shows the digit trie along the path of the target, one row per digit, with each node expanded into its children and labeled with reference counts, and a blue interval marking the neighborhood of the target at each radius. Panel c shows the bits of membership evidence at each of seven radii, largest for the narrow neighborhoods and negative, at minus one bit, for the exact match.}
  \label{fig:trie}
\end{figure*}

LLM-based tabular generators serialize numeric and categorical values as
text. Language models can reproduce training strings
verbatim~\cite{carlini2021extracting,carlini2023quantifying}, and prior work
identifies leakage through reproduced category labels and numeric strings
in generated tables~\cite{ward2026levatt}. \textsc{String-LRA} targets this
memorization by measuring whether released rows agree with a target record on
values that are rare in the population, allowing numeric perturbations.

\subsection{Membership Inference as a Likelihood-Ratio Test}

Following prior work~\cite{carlini2022lira,ward2025genlra,zarifzadeh2024rmia},
we frame membership inference as hypothesis testing. Given a release $S$
and target $\xs$, we distinguish the non-member hypothesis $H_0$ from the
member hypothesis $H_1$ in the game of Section~\ref{sec:threat}. For the
release distributions induced by that game, the Neyman--Pearson lemma
gives a most powerful test at a fixed false-positive rate by thresholding
\begin{equation}
\Lambda^\star(\xs;S)
=\frac{p_G(S\mid H_1,\xs)}{p_G(S\mid H_0,\xs)}.
\label{eq:ideal-lr}
\end{equation}
These distributions average over the private context table as well as the generator. They are thus unavailable to a no-box attacker as we assume that we do not have generator access to estimate Equation~\ref{eq:ideal-lr}. We therefore approximate
$\Lambda^\star$ by a surrogate ratio $\Lambda(\xs;S,R)$, built from a
population model fitted to the reference sample $R$ and an alternative that
favors reproductions of the target. It requires only $\xs$, $S$, and $R$.

\subsection{The String-LRA Score}
\label{sec:stringlra}

Let $S=(s_1,\ldots,s_N)$ have $d$ columns, and let
$Q(s)=\prod_{c=1}^d Q_c(s_c)$ be a population model of one row, fitted to
$R$. For each target cell $\xs_c$, let $\mathcal N_{c,\ell}(\xs_c)$ denote a neighborhood of
that cell whose width is indexed by a level $\ell\in\mathcal L$, with mass
$m_{c,\ell}(\xs)=Q_c(\mathcal N_{c,\ell}(\xs_c))>0$.

We replace the two release distributions in Eq.~\eqref{eq:ideal-lr} by
explicit surrogates. Under the surrogate null $H_0$, the target does not
influence the release, and every row is an independent draw from $Q$ conditioned on the sample of the population $R$:
\begin{equation}
P_0(S\mid R)=\prod_{j=1}^{N}Q(s_j).
\label{eq:null-release-likelihood}
\end{equation}
Under the surrogate alternative $H_1$, one row of the release, chosen
uniformly at random, is a \emph{signal row} influenced by $\xs$, and the
others are population draws:
\begin{equation}
P_1(S\mid\xs,R)=\frac{1}{N}\sum_{j=1}^{N}
A_{\xs}(s_j)\prod_{k\ne j}Q(s_k).
\label{eq:candidate-release-alternative}
\end{equation}
The signal row has distribution $A_{\xs}$: it selects a level uniformly from
$\mathcal L$ and then, independently in each column, draws from $Q_c$ with
probability $1-q_c$ and from $Q_c$ conditioned on
$\mathcal N_{c,\ell}(\xs_c)$ with probability $q_c$. Relative to $Q_c$, a cell
of the signal row at level $\ell$ has likelihood ratio
\begin{equation}
w_{c,\ell}(v;\xs)
=(1-q_c)+q_c\,
\frac{\mathbf 1\{v\in\mathcal N_{c,\ell}(\xs_c)\}}
{m_{c,\ell}(\xs)}.
\label{eq:cell-ratio}
\end{equation}
A match therefore contributes more evidence when its neighborhood has
less population mass; a mismatch contributes the factor $1-q_c$.
Dividing Eq.~\eqref{eq:candidate-release-alternative} by
Eq.~\eqref{eq:null-release-likelihood} gives
\begin{align}
w(s;\xs)
&=\frac{A_{\xs}(s)}{Q(s)}
=\frac{1}{|\mathcal L|}\sum_{\ell\in\mathcal L}
\prod_{c=1}^{d}w_{c,\ell}(s_c;\xs),
\label{eq:approx-row-ratio}\\
\Lambda(\xs;S,R)
&=\frac{1}{N}\sum_{j=1}^{N}w(s_j;\xs).
\label{eq:release-lr}
\end{align}
The masses $m_{c,\ell}$ are fitted to $R$ as a population surrogate and every quantity on the right-hand side is determined by $\xs$, $S$, and $R$.
The shared level represents a common perturbation scale across a
row's numeric cells.

\paragraph{Interpretation.}
In $\Lambda(\xs;S,R)$ the factors of the rows that follow $Q$ under both surrogate
models cancel, so each row enters only through $w(s_j;\xs)$, its likelihood when
generated near the target relative to its population likelihood. The score is
therefore large when some released row agrees with the target on values that
are jointly improbable under $Q$, and the average over $j$ discounts this
evidence by the number of rows searched.

For these surrogate distributions and their exact neighborhood masses,
Eq.~\eqref{eq:release-lr} is an exact likelihood ratio
(Appendix~\ref{app:stringlra}). \textsc{String-LRA} substitutes the
reference-based masses below, obtaining $\widehat\Lambda$, and ranks targets
within a release by
\begin{equation}
L(\xs;S,R)=\log_2\widehat\Lambda(\xs;S,R).
\label{eq:release-log-lr}
\end{equation}
Its effectiveness depends on how well the surrogate captures the generator's memorization;
Neyman--Pearson optimality does not transfer to the generator's actual
release distributions. Appendix~\ref{app:surrogate-lr} shows that $L$
converges, as the reference sample grows, to the log-likelihood ratio of the
surrogate models with population masses.

\paragraph{Decision threshold.}
Because $L$ is a log-likelihood ratio, it has a natural decision threshold.
When members and non-members are equally likely a priori, as in the game of
Section~\ref{sec:threat}, predicting membership when $\widehat\Lambda>1$, that
is $\gamma=0$ for $L$ in Eq.~\eqref{eq:mia}, is the Bayes-optimal rule under
the surrogate models and needs no labeled data to calibrate. This rule does
not control the false-positive rate, so we evaluate the score by its AUC and
its TPR at a fixed FPR.

\subsection{String Neighborhoods and Population Masses}
\label{sec:population}
\label{sec:approx}
\label{sec:exact}
\label{sec:algorithm}

The score requires, for every target cell and level, a neighborhood and its
population mass $m_{c,\ell}$. We obtain both from tries fitted to the
reference sample, one per column: a character trie over the raw strings of a
text column, and a digit trie over the aligned digit strings of a numeric
column. In either trie a neighborhood of the target's cell is a set of leaves,
and its mass is estimated, with smoothing, from the reference counts that the
trie stores.

\paragraph{Text cells.}
We fit an interpolated Witten--Bell character model~\cite{witten1991zero}
(Appendix~\ref{app:stringlra}) to each reference column $R_c$, using a character trie with an end-of-string
symbol. At every level, a text neighborhood is the singleton
$\mathcal N_{c,\ell}(\xs_c)=\{\xs_c\}$ and its mass is the modeled probability
$Q_c(\xs_c)$ of the complete raw string. We use $q_c=1-\varepsilon$, so an
exact match to a rare string contributes approximately
$-\log_2 Q_c(\xs_c)$ bits, while a mismatch contributes $\log_2\varepsilon$.

\paragraph{Numeric cells.}
We align numeric strings in fixed point using the reference column's
precision $D_c\leq 10$, and index the reference values in a digit trie over
the aligned strings. Writing $\iota_c(v)=\lfloor 10^{D_c}v\rfloor$ for a value
in units of the last decimal place, a numeric neighborhood is the interval of
radius $r_{c,\ell}$ around the target:
\begin{equation}
\mathcal N_{c,\ell}(\xs_c)
=\{u:|\iota_c(u)-\iota_c(\xs_c)|\leq r_{c,\ell}\}.
\label{eq:numeric-ball}
\end{equation}
Unlike prefix matching, such an interval includes nearby values across digit
boundaries.

The level $\ell$ sets the radius. Since the scale of a perturbation is
unknown, the levels form a ladder of radii: one, two, or five units of a
decimal place, at seven consecutive places, together with radius zero
(equality at the column's precision), for $|\mathcal L|=22$ levels in total.
Columns differ in magnitude, so each column counts these places from its own
anchor, the coarsest decimal place at which no single node of the digit trie
contains half of its reference values. A level therefore denotes a comparable
width relative to each column's spread, which allows one level to be shared
across a row.

The mass of a neighborhood is estimated by the smoothed share of reference
values inside it:
\begin{equation}
\widehat m_{c,\ell}(\xs)
=\frac{1+\sum_{u\in R_c}
\mathbf 1\{u\in\mathcal N_{c,\ell}(\xs_c)\}}{1+|R_c|}.
\label{eq:ball-mass}
\end{equation}
Appendix~\ref{app:stringlra} gives the exact grid and boundary rules.

\paragraph{Settings and ablations.}
We use $q_c=0.5$ for numeric cells and $\varepsilon=2^{-6}$ for text cells.
Among $\{0.3,0.5,0.7,0.9\}$, the numeric setting $0.5$ has the highest
aggregate AUC on the evaluation releases; Section~\ref{sec:ablation} reports
all four settings. \textsc{String-LRA-exact} treats every column as text,
using exact raw-string matches and character-model masses. It evaluates
verbatim matching in place of the numeric neighborhoods and their range-mass
estimator. We also ablate the release average by retaining only its largest
term; formulas appear in Appendix~\ref{app:stringlra}.

\paragraph{Computation.}
Let $|R|$ be the number of reference rows and $d_{\mathrm{num}}\leq d$ the
number of numeric columns, and treat the length of a cell string as bounded.
Fitting the $d$ tries takes $O(d|R|\log|R|)$ time, once per reference sample.
For each target, the neighborhood masses take $O(d)$ time for the trie lookups
of its text cells and, with two binary searches per numeric cell and level,
$O(d_{\mathrm{num}}|\mathcal L|\log|R|)$ time for its numeric cells. Scoring the target against the $N$
released rows then takes $O(Nd|\mathcal L|)$ cell comparisons and additions,
evaluated with log-sum-exp. Scoring $M$ targets against one release therefore
costs
\begin{equation}
O\bigl(d|R|\log|R|+M\,d_{\mathrm{num}}|\mathcal L|\log|R|+MNd|\mathcal L|\bigr).
\label{eq:cost}
\end{equation}
On the 25 benchmark datasets with a context of $n=128$ rows, fitting the
tries and scoring the 256 targets of one release takes 0.20 CPU-seconds on
average on one core (median 0.11, maximum 0.96).
\textsc{String-LRA-exact} has no levels: it costs $O(d|R|\log|R|)$ to fit and
$O(Nd)$ per target. Neither score requires generator queries or internal
access. Appendix~\ref{app:stringlra} gives the bounds with the cell length
explicit.

%% file: sections/5_setup.tex
\section{Experimental Setup}
\label{sec:setup}

\paragraph{Data.}
We replicate the previous design of Byun et al.~\cite{byun2025risk} and Ward et al.~\cite{ward2026levatt}. Here, we use 34 regression datasets from the OpenML-CTR23 suite~\cite{fischer2023ctr23} (Table~\ref{tab:ctr23_metadata}). These are real tables with up to 82 columns, several of which contain records about individuals, including health-insurance charges, wages, student performance, and house sales. Following the small-sample regime in which in-context learning approaches excel, we create private tables containing $n\in\{8,16,32,64,128\}$ context rows drawn with three seeds. Following Byun et al.~\cite{byun2025risk} and Ward et al.~\cite{ward2026levatt}, each release contains as many synthetic rows as its context ($N=n$). For each release, $n$ non-member records are sampled from the dataset's test file, and the reference sample $R$ comprises the remaining rows of the test file (ranging from about 230 to many thousands of rows); Section~\ref{sec:needs} ablates this size. For measures of synthetic data fidelity and privacy leakage from feature-space-oriented MIAs, we ordinal-encode categorical data and scale all numeric variables. For measures of synthetic data ML utility, we use the rightmost column as the target per the original benchmark.

\paragraph{Generators.}
All generators receive the prompt of Byun et al.~\cite{byun2025risk} (Listing~\ref{lst:prompt}) at temperature 1, in calls of at most 32 rows; a malformed call is retried up to five times. We benchmark nine models spanning a variety of LLM families, parameter sizes, attention mechanisms and vendors, including Gemma-4-E4B and Gemma-4-31B~\cite{gemma4}, Qwen3.6-27B~\cite{qwen36}, OLMo-3.1-32B~\cite{olmo3}, gpt-oss-120b~\cite{gptoss2025}, Llama-4-Scout~\cite{llama4}, Llama-3.3-70B~\cite{llama3} and GPT-4o-mini~\cite{gpt4omini}. The transformer-based tabular foundation model TabPFN-v2~\cite{hollmann2025tabpfn} is also included. For GPT-4o-mini, TabPFN-v2 and Llama-3.3-70B, we reuse the open-source runs from Byun et al.~\cite{byun2025risk}, and we sample the rest of the models with vLLM~\cite{kwon2023vllm} on a server with two NVIDIA GH200 GPUs, keeping raw replies and cells verbatim. Llama-4-Scout and gpt-oss-120b were too large for our server, so we quantized them to FP8 and FP4, respectively; for the others we used no quantization. As the models varied in their ability to successfully complete the prompt, coverage varies by generator, ranging from 419 to 480 releases each across all datasets and seeds, 4{,}088 in total (Table~\ref{tab:app-coverage}).

\paragraph{Attacks.}
We primarily evaluate \textsc{String-LRA} against attacks that follow a comparable threat model. We benchmark against the current state-of-the-art no-box string-targeting MIA, LevAtt~\cite{ward2026levatt}, as well as ten feature-space attacks implemented in Synth-MIA~\cite{synthmia}, each in its default library configuration: DCR, DCR-diff, DOMIAS, Gen-LRA, a membership classifier, MC, a density attack, LOGAN, DPI and a local-neighborhood attack. All attacks are fit on the same reference and synthetic samples and called on the corresponding test set of all in-context examples with an equal number of held-out non-members. We give the feature-space attacks ordinal-encoded categorical columns and their default settings so that the kernel-density-based attacks, such as Gen-LRA and DOMIAS, have a greater chance of converging while all attacks remain comparable. These attacks still fail to converge on many releases (Appendix~\ref{app:results}). Appendix~\ref{app:attacks} describes every attack and its configuration.

\paragraph{Metrics and statistics.}
For each release, we report the AUC of its $2n$ scored records and the true-positive rate at a fixed 10\% false-positive rate (TPR@FPR=10\%). We focus on these two metrics as AUC is a measure of the global performance of the attack whereas TPR@FPR measures the extent of leakage about which the attack is confident~\cite{carlini2022lira}. We focus on TPR@FPR=10\% specifically as we use limited-size test sets in our experimentation, for which estimation at lower fixed false-positive rates requires greater interpolation from the ROC curve. For example, many of our synthetic release runs do not have $n=100$ test examples and thus estimating a measure like TPR@FPR=1\% is unsuitably noisy.

We also report the utility of each release with two measures, both computed against held-out real rows. The \emph{correlation distance} is the mean absolute difference between the Spearman correlations of the release and those of the real rows, over all pairs of numeric columns (lower is better). \emph{Train-on-synthetic, test-on-real} (TSTR) is the balanced accuracy, on up to 1{,}000 real rows, of a random forest with 100 trees trained on the release to predict the dataset's target, the binned rightmost column (higher is better).

We statistically compare attacks with a paired design over releases. For each synthetic dataset generated we
take the difference between the two attacks' metrics, and we report the mean
difference over all releases, oriented as \textsc{String-LRA}
minus the other attack, with a two-sided paired $t$-test
($^{*}p<0.05$, $^{**}p<0.01$, $^{***}p<0.001$).

%% file: sections/6_results.tex
\section{Attack Effectiveness}
\label{sec:results}

\input{tables/t_main}

\subsection{No-Box Comparison Across Generators}
\label{sec:main-results}

Across the nine generators, \method's mean AUC ranges from 0.582 (GPT-4o-mini) to 0.776 (Gemma-4-31B; Table~\ref{tab:main}). Over all releases it is 0.688, against 0.643 for LevAtt and 0.661 for DCR, the strongest feature-space attack overall. It outperforms each generator's strongest Synth-MIA feature-space baseline by 0.017--0.039 AUC and LevAtt by 0.023--0.066, with $p<0.001$ in every comparison except the baseline on GPT-4o-mini ($p<0.01$). At 10\% FPR it is ahead of LevAtt on all nine generators, by 0.024--0.114 TPR. Against the strongest baseline the TPR difference ranges from $-0.008$ to $+0.047$: it is significant on six generators and not on Qwen3.6-27B ($+0.016$), Llama-4-Scout ($+0.015$) or Gemma-4-31B. Table~\ref{tab:app-paired} gives the comparison with each baseline.

The two families of existing attacks fall short in different ways. The feature-space attacks pick up leakage but underestimate it: \method leads DCR by 0.022 to 0.039 AUC and the density-ratio attack Gen-LRA by 0.031 to 0.065 on every generator. We hypothesize that \method is correlated with distance and density attacks, but attribute its gain to specifically targeting string memorization and perturbation. LevAtt attacks the string space but similarly underestimates privacy leakage, as it neither follows a likelihood ratio testing framework nor calibrates against a reference set.

The tolerance for perturbed numbers is essential to these results. Requiring every cell to reproduce the target's string exactly (\textsc{String-LRA-exact}) costs 0.072 AUC, more than the attack's 0.045 lead over LevAtt; Section~\ref{sec:ablation} isolates this and the other modeling choices.

\subsection{Leakage by Context Size and Generator}
\label{sec:byn}
\begin{figure*}[t]
  \centering
  \includegraphics[width=0.57\textwidth]{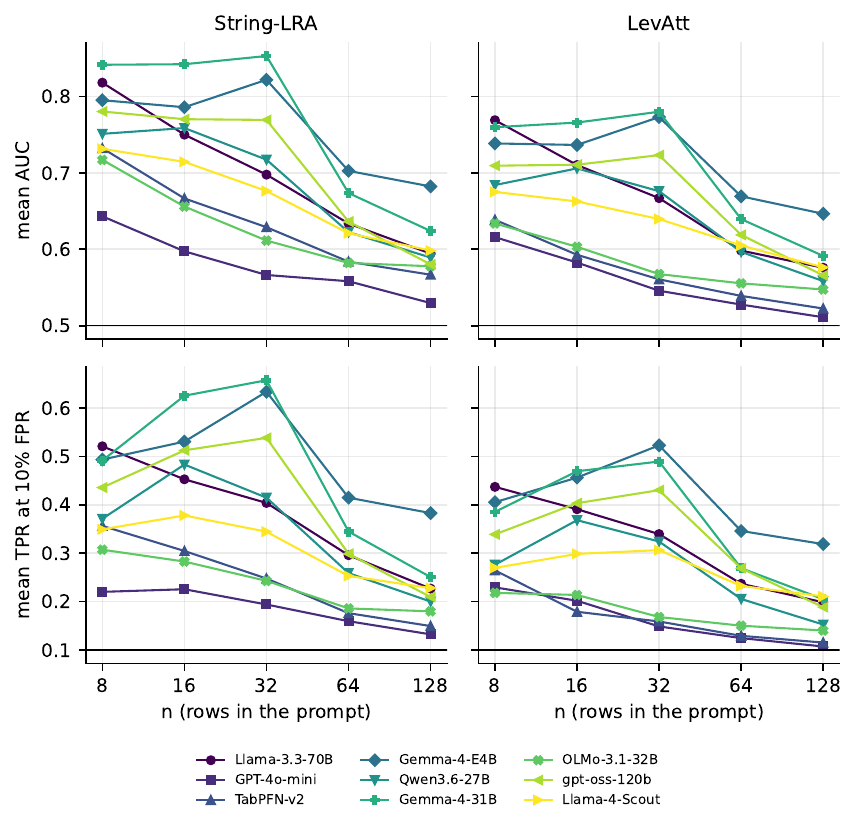}
  \caption{Mean per-release AUC (top) and TPR at 10\% FPR (bottom) against the number of context rows $n$ for \method (left) and LevAtt (right), by generator. Leakage is largest for small tables, the setting in which in-context synthesis is most attractive.}
  \Description{A two-by-two grid of line charts with one line per generator: AUC in the top row and TPR at 10 percent FPR in the bottom row, String-LRA on the left and LevAtt on the right. Both metrics decrease from left to right in every panel; several generators are flat up to n equals 32 and drop at 64. The left panels lie above the right ones throughout.}
  \label{fig:byn}
\end{figure*}

We analyze the effect of context size across our benchmark (Figure~\ref{fig:byn}). Overall, we find that \method usually preserves its advantage over LevAtt in both AUC and TPR@FPR=10\% across $n$ and generators. We also find that the ranking of the privacy leakage for each generator is usually preserved across $n$: GPT-4o-mini consistently exhibits the least privacy leakage whereas the Gemma models exhibit the most.

\subsection{Reference Data, Generator Access, and Cost}
\label{sec:needs}

\begin{figure*}[t]
  \centering
  \includegraphics[width=0.7\textwidth]{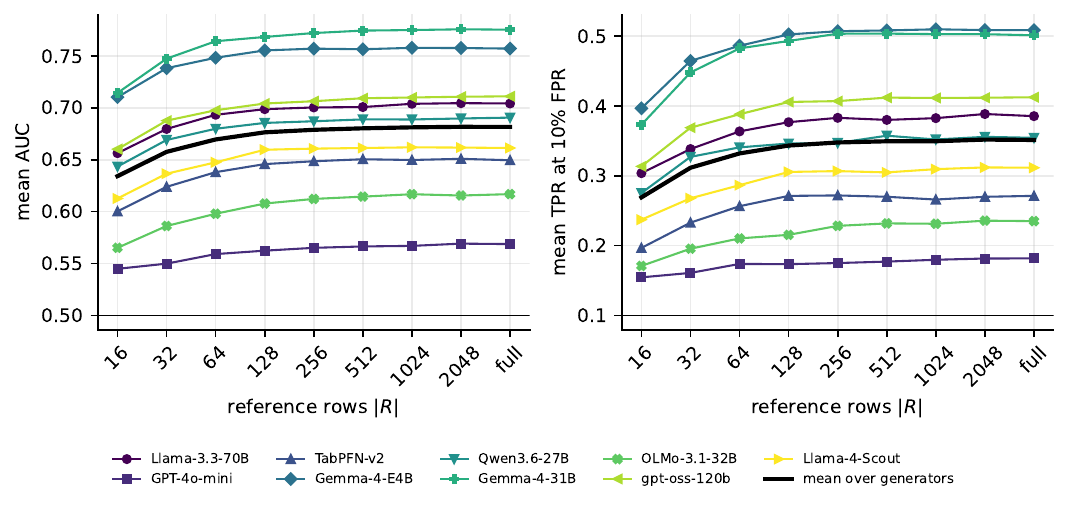}
  \caption{Mean AUC (left) and TPR at 10\% FPR (right) of \method against the number of reference rows $|R|$, by generator, on the 14 datasets whose reference holds more than 2{,}048 rows (1{,}744 releases per $|R|$). The black line is the mean over generators. From $|R|=64$ every generator is within 0.02 AUC of its full-reference value.}
  \Description{Two line charts against the number of reference rows, from 16 to 2048 and the full reference, one line per generator and a thick line for their mean: AUC on the left and TPR at 10 percent FPR on the right. Every line rises steeply from 16 to 64 reference rows and is nearly flat from 128 or 256 onward. The order of the generators is the same at every reference size.}
  \label{fig:refsize}
\end{figure*}

\paragraph{Sensitivity to reference set size.}
We ablate \method on $|R|=16$ to 2{,}048 reference rows and the full reference sets (14 eligible datasets; 1{,}744 releases per $|R|$; Figure~\ref{fig:refsize}). We find that the attack needs very little reference data to be effective. Averaged over generators, its AUC is 0.012, 0.005 and 0.003 below its full-reference value at $|R|=64$, 128 and 256, respectively, and its TPR at 10\% FPR is 0.019, 0.008 and 0.004 below. All nine generators follow this trend: at $|R|=64$ each is within 0.019 AUC and 0.025 TPR of its full-reference value, and at $|R|=256$ within 0.005 and 0.007. The attack reaches 95\% of its full-reference gain over chance by $|R|=64$--128 for seven generators, by $|R|=256$ for OLMo-3.1-32B and by $|R|=512$ for GPT-4o-mini (Table~\ref{tab:app-r95}). Appendix~\ref{app:refsize} gives the same analysis for the baselines.

\paragraph{Generator access.}
Shadow-model attacks are known to be state-of-the-art attacks for tabular synthetic data. Here, an adversary assumes knowledge of the generative model and constructs shadow models based on loading in-context examples to estimate Equation~\ref{eq:ideal-lr}. We compare \method to a limited deployment of these attacks. We benchmark LiRA, Groundhog, and TAPAS with 32 shadow releases per target release for Gemma-4-E4B, gpt-oss-120b and Qwen3.6-27B on 10 datasets at $n\in\{16,32\}$, attacking all $n$ members and $n$ non-members of each release, 20 releases and 960 targets per generator (see Appendix~\ref{app:attacks-shadow} for full details).

We find that at these compute budgets none are significantly ahead of no-box \method (Table~\ref{tab:shadow}). \method leads Groundhog by 0.15--0.24 AUC ($p<0.001$) and a TAPAS-style query attack by 0.05--0.06 ($p<0.05$). Offline LiRA on our score is within 0.007 of it, a logistic classifier on shadow scores is 0.006--0.016 ahead (not significant), and boosting trails by 0.012--0.048, significantly only on Gemma-4-E4B. While the budget of this ablation is limited and prevents generalization, even computing 32 shadow releases costs 0.15--0.48 GPU-hours per target release, versus at most about one CPU second for \method (Table~\ref{tab:app-shadow-cost}).

This highlights the practical effectiveness of \method. While attacks that follow less conservative threat models \textit{can} perform better with large numbers of shadow models for each test example, such attacks can take \textit{days} of GPU time to evaluate all in-context examples whereas \method can efficiently compute the privacy leakage of all test examples in seconds.

\paragraph{Compute.}
Auditing a release with \method takes a median of 0.06 to 0.10 s of CPU on one core, including the fit of the population model, and 0.52 to 0.65 s on the widest table, with 82 columns (Table~\ref{tab:app-cost}). It is not the cheapest no-box attack: DCR and the other distance attacks take milliseconds. The point is that it needs about a second of CPU at most and, at the shadow budget we test, matches attacks that utilize orders of magnitude more compute.

\subsection{Ablating String-LRA}
\label{sec:ablation}

We ablate design choices for \method and report the results across all runs in Table~\ref{tab:ablation}; Table~\ref{tab:app-ablation-gen} reports the result by generator.

\paragraph{Copy probability and synthetic scoring.}

The primary hyperparameter of \method is the copy probability prior $q$. The four values we consider give mean AUCs of 0.685, 0.688, 0.686 and 0.679 for $q=0.3$, $0.5$, $0.7$ and $0.9$. With 4{,}088 paired releases the differences between them are statistically detectable but small: $q=0.7$ is 0.002 behind the value we use in AUC and 0.002 ahead of it in TPR at 10\% FPR. We therefore conclude that \method is insensitive to this choice; however, we disclose that the final value of $q$ was selected from this ablation.
We additionally ablate the scoring rule over $S$. \method takes the mean of all rows in a synthetic release in line with hypothesis testing all of $S$. We instead use the score associated with the highest-valued row in $S$. We find that this does not substantially change the performance of \method.

\paragraph{Tolerance for perturbed numbers is most of the gain.}

\method employs a unique methodology for finding evidence of string memorization over inexact or perturbed synthetic examples. Instead of employing this method, we modify \method to only consider evidence from \textit{exactly reproduced} values of cells (\textsc{String-LRA-exact}). In this variant, a near-exact cell counts as a mismatch. We find that \method is 0.072 AUC and 0.113 TPR at 10\% FPR ahead of this ablated method. Without the tolerance, the attack also falls behind the existing attacks: \textsc{String-LRA-exact} is 0.026 AUC behind LevAtt and 0.045 behind DCR on average (both $p<0.001$). We attribute this to the evidence it discards: a released value that is close to the target's but not identical counts as a mismatch, whereas edit distance and feature-space distance both still give such near matches credit. The lead over \textsc{String-LRA-exact} ranges from 0.033 on Llama-3.3-70B to 0.130 on Gemma-4-31B in terms of AUC. This provides evidence that different models may exhibit different kinds of memorization behavior, where some LLMs are more likely to exactly copy categorical and numerical data whereas others slightly perturb it.

%% file: tables/t_main.tex
\begin{table*}[t]
\caption{Membership inference on nine in-context generators (34 datasets, $n\in\{8,\dots,128\}$, three seeds; 4{,}088 releases). Mean $\pm$ standard deviation over each generator's releases of the AUC and the TPR at 10\% FPR. ``Best baseline'' is, per generator, the best of the ten \texttt{synth\_mia} attacks by mean. Stars on LevAtt and on the best baseline mark a two-sided paired $t$-test of \textsc{String-LRA} against that attack over the generator's releases: $^{*}p<0.05$, $^{**}p<0.01$, $^{***}p<0.001$. Best value of each attack metric in bold. Utility: Spearman correlation distance to the population (lower is better) and TSTR balanced accuracy (higher is better), mean $\pm$ standard deviation over each generator's releases (Appendix~\ref{app:quality}).}
\label{tab:main}
\footnotesize
\setlength{\tabcolsep}{3.5pt}
\begin{adjustbox}{max width=\textwidth}
\begin{tabular}{l rrl rrl rr}
\toprule
 & \multicolumn{3}{c}{AUC} & \multicolumn{3}{c}{TPR at 10\% FPR} & \multicolumn{2}{c}{Utility} \\
\cmidrule(lr){2-4}\cmidrule(lr){5-7}\cmidrule(lr){8-9}
Generator & \textsc{String-LRA} & LevAtt & Best baseline & \textsc{String-LRA} & LevAtt & Best baseline & Corr.\ dist.\ $\downarrow$ & TSTR $\uparrow$ \\
\midrule
Llama-3.3-70B\textsuperscript{\dag} & \textbf{0.705}{\,\scriptsize$\pm$0.152} & 0.670$^{***}${\,\scriptsize$\pm$0.149} & 0.666$^{***}${\,\scriptsize$\pm$0.146} (DCR) & \textbf{0.389}{\,\scriptsize$\pm$0.267} & 0.328$^{***}${\,\scriptsize$\pm$0.259} & 0.343$^{***}${\,\scriptsize$\pm$0.247} (Classifier) & 0.249{\,\scriptsize$\pm$0.150} & 0.381{\,\scriptsize$\pm$0.158} \\
GPT-4o-mini\textsuperscript{\dag} & \textbf{0.582}{\,\scriptsize$\pm$0.100} & 0.560$^{***}${\,\scriptsize$\pm$0.097} & 0.559$^{**}${\,\scriptsize$\pm$0.084} (DOMIAS) & \textbf{0.190}{\,\scriptsize$\pm$0.143} & 0.166$^{**}${\,\scriptsize$\pm$0.129} & 0.174$^{*}${\,\scriptsize$\pm$0.128} (DCR) & 0.253{\,\scriptsize$\pm$0.116} & 0.320{\,\scriptsize$\pm$0.160} \\
TabPFN-v2\textsuperscript{\dag} & \textbf{0.640}{\,\scriptsize$\pm$0.111} & 0.574$^{***}${\,\scriptsize$\pm$0.103} & 0.617$^{***}${\,\scriptsize$\pm$0.105} (DCR-diff) & \textbf{0.253}{\,\scriptsize$\pm$0.174} & 0.173$^{***}${\,\scriptsize$\pm$0.139} & 0.233$^{*}${\,\scriptsize$\pm$0.151} (DCR-diff) & 0.191{\,\scriptsize$\pm$0.107} & 0.378{\,\scriptsize$\pm$0.153} \\
Gemma-4-E4B & \textbf{0.763}{\,\scriptsize$\pm$0.122} & 0.717$^{***}${\,\scriptsize$\pm$0.129} & 0.736$^{***}${\,\scriptsize$\pm$0.132} (DCR) & \textbf{0.499}{\,\scriptsize$\pm$0.240} & 0.416$^{***}${\,\scriptsize$\pm$0.231} & 0.470$^{***}${\,\scriptsize$\pm$0.242} (DCR) & 0.230{\,\scriptsize$\pm$0.133} & 0.410{\,\scriptsize$\pm$0.169} \\
Qwen3.6-27B & \textbf{0.694}{\,\scriptsize$\pm$0.149} & 0.650$^{***}${\,\scriptsize$\pm$0.138} & 0.671$^{***}${\,\scriptsize$\pm$0.153} (DCR-diff) & \textbf{0.355}{\,\scriptsize$\pm$0.264} & 0.272$^{***}${\,\scriptsize$\pm$0.222} & 0.345{\,\scriptsize$\pm$0.255} (Gen-LRA) & 0.250{\,\scriptsize$\pm$0.150} & 0.407{\,\scriptsize$\pm$0.153} \\
Gemma-4-31B & \textbf{0.776}{\,\scriptsize$\pm$0.147} & 0.715$^{***}${\,\scriptsize$\pm$0.145} & 0.757$^{***}${\,\scriptsize$\pm$0.157} (DCR-diff) & 0.488{\,\scriptsize$\pm$0.298} & 0.373$^{***}${\,\scriptsize$\pm$0.256} & \textbf{0.496}{\,\scriptsize$\pm$0.293} (DCR-diff) & 0.213{\,\scriptsize$\pm$0.128} & 0.432{\,\scriptsize$\pm$0.152} \\
OLMo-3.1-32B & \textbf{0.634}{\,\scriptsize$\pm$0.112} & 0.585$^{***}${\,\scriptsize$\pm$0.107} & 0.603$^{***}${\,\scriptsize$\pm$0.112} (DCR) & \textbf{0.246}{\,\scriptsize$\pm$0.176} & 0.182$^{***}${\,\scriptsize$\pm$0.136} & 0.219$^{**}${\,\scriptsize$\pm$0.163} (Classifier) & 0.257{\,\scriptsize$\pm$0.144} & 0.365{\,\scriptsize$\pm$0.162} \\
gpt-oss-120b & \textbf{0.715}{\,\scriptsize$\pm$0.153} & 0.672$^{***}${\,\scriptsize$\pm$0.145} & 0.692$^{***}${\,\scriptsize$\pm$0.163} (DCR) & \textbf{0.411}{\,\scriptsize$\pm$0.274} & 0.335$^{***}${\,\scriptsize$\pm$0.234} & 0.387$^{***}${\,\scriptsize$\pm$0.286} (DCR) & 0.322{\,\scriptsize$\pm$0.192} & 0.391{\,\scriptsize$\pm$0.155} \\
Llama-4-Scout & \textbf{0.675}{\,\scriptsize$\pm$0.132} & 0.637$^{***}${\,\scriptsize$\pm$0.135} & 0.650$^{***}${\,\scriptsize$\pm$0.141} (DCR) & \textbf{0.318}{\,\scriptsize$\pm$0.231} & 0.268$^{***}${\,\scriptsize$\pm$0.221} & 0.304{\,\scriptsize$\pm$0.227} (DCR-diff) & 0.259{\,\scriptsize$\pm$0.161} & 0.383{\,\scriptsize$\pm$0.171} \\
\bottomrule
\end{tabular}
\end{adjustbox}
\par\smallskip\parbox{\linewidth}{\scriptsize \textsuperscript{\dag}Releases produced for the benchmark of Byun et al.~\cite{byun2025risk}.}
\end{table*}

%% file: sections/7_anatomy_scale.tex

\section{Explaining Privacy Leakage Signal}
\label{sec:anatomy}

In a membership inference attack, the adversary does not know a priori how closely a generator reproduces the numbers of its context. \method therefore does not fix one radius around the target's value: it averages its row ratio over 22 neighborhood levels (Section~\ref{sec:approx}). In this section we measure what each radius contributes on its own, by scoring every release with one radius at a time (Figure~\ref{fig:scale}). Generators differ in their sensitivity to the radius: the Gemma models gain substantially as it grows, whereas GPT-4o-mini and Llama-3.3-70B do not. How much the attack improves as the radius increases is evidence of a generator's inherent leakage behavior: some reproduce the values of their context exactly, and others reproduce them with small perturbations. Table~\ref{tab:scale} reports the values behind Figure~\ref{fig:scale}, and Appendix~\ref{app:scale-auc} repeats the analysis in AUC.

\subsection{Sensitivity to the Neighborhood Radius}
\label{sec:radius}

We recompute the \method score holding fixed a single neighborhood radius size. At the equality level, a numeric cell counts as evidence of leakage only if it exactly equals the target's value at the column's precision. Every other level admits the values within a radius of the target's value. We express the radius in units of the column's anchor place (Section~\ref{sec:approx}), so radius 0.5 is five units of the decimal place just below the anchor. We then compute the TPR at 10\% FPR of each fixed-radius score on the 4{,}088 releases of Table~\ref{tab:main}.

\begin{figure*}[t]
  \centering
  \includegraphics[width=0.86\textwidth]{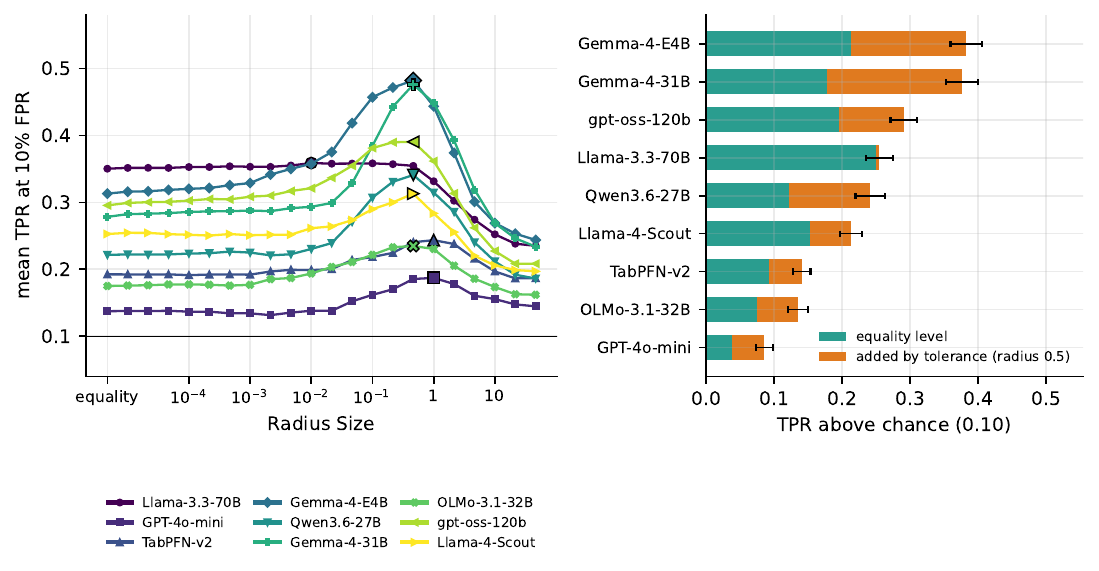}
  \caption{Left: mean TPR at 10\% FPR of \method when every numeric cell uses one fixed radius, by generator, against that radius in units of the column's anchor place; the larger outlined marker is each generator's best radius. Right: each generator's TPR above chance (0.10) at radius 0.5, split into the equality-level signal and the gain from tolerance, with 95\% intervals for the gain.}
  \Description{Left, one curve per generator of TPR at 10 percent FPR against the radius, from equality up to 50 units of the anchor place. Curves are flat at small radii, rise from about 0.02, peak near 0.5 and fall at larger radii. The two Gemma models rise the most; Llama-3.3-70B is nearly flat and GPT-4o-mini rises little. Right, horizontal bars per generator in two segments, an equality-level part and a part added by tolerance, ordered by total; the tolerance part is a third to a half of the total for most generators and nearly absent for Llama-3.3-70B.}
  \label{fig:scale}
\end{figure*}

\paragraph{Generators differ in the effect of neighborhood radius on privacy leakage.}
The left panel of Figure~\ref{fig:scale} separates the generators across this ablation. We find that the two Gemma models gain the most from greater numeric tolerance: Gemma-4-E4B rises from a TPR of 0.313 at the equality level to 0.482 at radius 0.5, and Gemma-4-31B from 0.278 to 0.476. Qwen3.6-27B and gpt-oss-120b gain 0.119 and 0.095. At the other end, the curve of Llama-3.3-70B is flat: its TPR is 0.350 at the equality level, the highest of the nine, and no radius is more than 0.008 above it. GPT-4o-mini moves little in absolute terms, from 0.137 to 0.187 at its best radius, and TabPFN-v2, OLMo-3.1-32B and Llama-4-Scout gain 0.05 to 0.06.

\input{tables/t_shadow}

A fixed-radius score improves with the radius only if released values fall near a member's value, without equaling it, more often than they fall near a non-member's. A steep curve is therefore evidence that a generator reproduces values of its context with small numeric changes, and a flat curve that what it reproduces, it reproduces exactly. By this reading the Gemma models perturb much of what they memorize and Llama-3.3-70B copies verbatim. 

\paragraph{The useful range of radii is narrow.}
The curves of the eight sensitive generators rise together between radius 0.02 and 0.5. Smaller radii add little: at radius 0.01 the TPR averaged over generators has gained 17\% of its rise from the equality level to radius 0.5 (0.262 against 0.246 and 0.335), and at radius 0.1 it has gained 70\%. Beyond one unit of the anchor place the TPR falls back, to 0.242 at radius 5, below its equality-level value, and to 0.200 at radius 50 where a ball that large contains many values by chance.

\paragraph{The attacker need not know the radius.}
An attacker cannot know a generator's best radius a priori, as our threat model assumes no knowledge of the generator. \method therefore averages over a variety of neighborhood levels. Empirically, we find that this average does not lose against the best single choice. For every generator, the TPR of \method is 0.003 to 0.030 above that of the generator's best fixed radius, even though that radius is chosen in hindsight, and the difference is significant on six of the nine generators ($p<0.05$, paired $t$-test over releases). Over all releases, \method reaches 0.351 against 0.337 for radius 0.5 ($p<0.001$).

\input{tables/t_ablation}

\subsection{Exact Reproduction and the Gain from Tolerance}
\label{sec:tolerance-gain}

To further highlight the differences in generator behavior, the right panel of Figure~\ref{fig:scale} splits each generator's TPR above chance into two parts. The \emph{equality-level signal} is the TPR at the equality level minus the chance level of 0.10. The \emph{gain from tolerance} is the TPR at radius 0.5, the radius with the highest mean TPR, minus the TPR at the equality level, paired over releases. The two parts sum to the TPR above chance at radius 0.5, and the gain's share of that sum is the advantage that tolerance gives the attack on a generator. We find that for all generators except Llama-3.3-70B, there is a statistically significant gain from including this perturbation tolerance.

\paragraph{Perturbed sampling behavior explains up to half of the attack's signal.}
As a share of the TPR above chance, the gain from neighborhood tolerance accounts for 53\% on Gemma-4-31B, 50\% on Qwen3.6-27B, 44\% on Gemma-4-E4B and OLMo-3.1-32B, 33--34\% on gpt-oss-120b and TabPFN-v2, and 28\% on Llama-4-Scout. GPT-4o-mini has the largest share, 56\%, despite its small gain: its equality-level signal is only 0.037, so most of the little it leaks is found through tolerance. On Llama-3.3-70B the share is 2\%. The conclusion of this is that generators act differently in the type of memorization and subsequent privacy leakage they exhibit. By measuring \method's ability to find signal in exact versus perturbed formulations, practitioners can deploy the attack to study behavioral differences.

%% file: tables/t_shadow.tex
\begin{table}[t]
\caption{No-box \textsc{String-LRA} minus shadow-model attacks with 32 shadow releases per target release (AUC; 10 datasets, $n\in\{16,32\}$, 20 releases per generator).}
\label{tab:shadow}
\footnotesize
\setlength{\tabcolsep}{3pt}
\begin{tabular}{l rrr}
\toprule
 & Gemma-4-E4B & gpt-oss-120b & Qwen3.6-27B \\
\midrule
No-box \textsc{String-LRA} (AUC) & 0.838 & 0.766 & 0.756 \\
\midrule
Offline LiRA (on \textsc{String-LRA}) & +0.003 & $-$0.004 & $-$0.007 \\
Groundhog & +0.241$^{***}$ & +0.209$^{***}$ & +0.151$^{***}$ \\
Query attack (TAPAS) & +0.050$^{*}$ & +0.062$^{*}$ & +0.047$^{*}$ \\
Score classifier, logistic & $-$0.006 & $-$0.012 & $-$0.016 \\
Score classifier, boosting & +0.028$^{**}$ & +0.012 & +0.048 \\
\bottomrule
\end{tabular}
\end{table}

%% file: tables/t_ablation.tex
\begin{table}[t]
\caption{What each modeling choice is worth: \textsc{String-LRA} minus the variant on all 4{,}088 releases.}
\label{tab:ablation}
\footnotesize
\setlength{\tabcolsep}{3pt}
\begin{tabular}{l rr}
\toprule
Variant & AUC & TPR@10\% \\
\midrule
$q=0.3$ & +0.003$^{***}$ & +0.010$^{***}$ \\
$q=0.5$ (chosen parameter) & --- & --- \\
$q=0.7$ & +0.002$^{***}$ & $-$0.002$^{*}$ \\
$q=0.9$ & +0.009$^{***}$ & +0.005$^{**}$ \\
Max score over all $S$ (Eq.~\eqref{eq:max-approximation}) & +0.002$^{***}$ & +0.001 \\
\textsc{String-LRA-exact} (every cell an exact string) & +0.072$^{***}$ & +0.113$^{***}$ \\
LevAtt (edit distance) & +0.045$^{***}$ & +0.071$^{***}$ \\
\bottomrule
\end{tabular}
\end{table}

%% file: sections/8_defenses.tex
\section{Defenses}
\label{sec:defenses}

We evaluate the effectiveness of different defenses against \method. A data holder who wants to release in-context synthetic data can try to reduce its privacy leakage in two ways: by editing the table after it has been generated, or by changing how the generator samples it. We refer to the first as \emph{post-hoc defenses} and to the second as \emph{generation-time protections}. A post-hoc defense can be applied to the output of any generator, including a model served through an API, whereas a generation-time protection requires access to the model's logits.

\paragraph{Experiment design.}
For each defense, we produce a defended release from the same private table as an undefended release of our benchmark, and we attack both with \method. The attack is the same as in Section~\ref{sec:setup}: it uses the same reference sample, and it is not told which defense was applied. We report the difference between the defended and undefended release for each measure, averaged over releases and tested with the paired $t$-test in Section~\ref{sec:setup}. We measure privacy with the AUC and the TPR at 10\% FPR of the attack. Utility is measured with the correlation distance and the TSTR balanced accuracy of Section~\ref{sec:setup}, and also with the mean Wasserstein distance between the numeric columns of the release and those of held-out real rows, computed on the quantile scale (W1). An effective defense lowers the AUC of the attack without a large loss in utility.

\paragraph{Defenses.}
We first consider the two defenses that Ward et al.~\cite{ward2026levatt} propose against LevAtt. The \emph{Digit Modifier} is a post-hoc defense. It replaces each digit of a numeric cell by a different random digit, with a probability between $p_{\min}$ and $p_{\max}$ that increases with the magnitude of the cell's value. The \emph{Tendency-based Logit Processor} (TLP) is a generation-time protection. It flattens the generator's distribution over digit tokens during sampling: a tendency of $t=1$ leaves the distribution unchanged, and a larger $t$ makes unlikely digits more likely to be sampled. TLP was implemented for the constrained decoder of REaLTabFormer~\cite{solatorio2023realtabformer}, and we port it to in-context LLMs by applying it only to the digit tokens inside numeric cells (Appendix~\ref{app:tlp}).

We additionally evaluate a set of ad hoc defenses that a data holder could reasonably try. As post-hoc defenses, we add Gaussian noise to the numeric cells, coarsen the numeric cells to quantile bins, and shuffle every column independently. As generation-time protections, we raise the sampling temperature, and we \emph{clip} the generator's token probabilities so that no synthetic row is more than $2^k$ times as likely as it is under a safe model that has not seen the private table, in the spirit of provable copyright protection~\cite{vyas2023cpk}. Appendix~\ref{app:defenses} gives the full details and settings of every defense, and Figure~\ref{fig:defense-scatter} plots the privacy gain of every setting against its utility cost.

\input{tables/t_defense}

\subsection{Post-Hoc Defenses}
\label{sec:posthoc}

We apply each post-hoc defense to the seed-0 releases of all nine generators. This gives 1{,}369 releases, on which the undefended \method has a mean AUC of 0.688. The top panel of Table~\ref{tab:defense} reports the strongest setting of each defense, and Table~\ref{tab:app-posthoc} reports every setting.

\paragraph{Perturbing the released values offers little protection.}
We find that the defenses that keep every row and only change its numeric values lower the AUC of \method by at most 0.045. At its strongest setting, where a digit is replaced with probability 0.25 to 0.5, the Digit Modifier lowers the AUC by 0.045 and the TPR at 10\% FPR by 0.079. It is also the most expensive of the three in utility: W1 increases by 0.064 and TSTR decreases by 0.035. Gaussian noise with a standard deviation of a quarter of the column's interquartile range lowers the AUC by 0.028, and coarsening to five quantile bins lowers it by 0.033, both at a smaller utility cost. We hypothesize that these defenses have a limited effect because \method is designed to find values that were perturbed (Section~\ref{sec:anatomy}). When a perturbation moves a cell out of every neighborhood of the target's value, the row loses one bit of evidence for that cell, and the other values that the row reproduces still count.

\paragraph{Shuffling the columns does not remove the signal.}
Shuffling every column independently keeps the marginal distribution of each column and destroys the rest of the table. We include it as a reference point for how far editing a finished table can go, and not as a practical defense: it increases the correlation distance by 0.125 and decreases TSTR by 0.113. Even so, \method has a mean AUC of about 0.61 on the shuffled releases. We hypothesize that the remaining signal comes from the values of the private rows themselves, which are still present in every column of the release.

\subsection{Generation-Time Protections}
\label{sec:gentime}

Generation-time protections need the logits of the model, so we evaluate them on one open-weight generator. We choose Gemma-4-E4B, which is one of the two generators that leak the most (Table~\ref{tab:main}). We regenerate its seed-0 releases for $n\in\{16,32\}$ under each protection, which gives 51 to 64 releases per setting, and we compare each to the undefended release of the same private table. On these releases the undefended \method has a mean AUC of 0.835. A regenerated release differs from the original even when nothing is changed, so we also run each pipeline at a setting that has no effect. These identity controls change the AUC of \method by 0.012 to 0.020, which is not significant, and we do not interpret differences of this size. The bottom panel of Table~\ref{tab:defense} reports selected settings, and Table~\ref{tab:app-gentime} reports all of them.

\paragraph{TLP protects more than post-hoc perturbation.}
TLP lowers the AUC of \method by 0.133 at $t=3$, by 0.190 at $t=5$ and by 0.219 at $t=10$. Its utility cost grows with $t$. At $t=3$ the change in correlation distance is not significant and TSTR decreases by 0.036, whereas at $t=10$ W1 increases by 0.150 and TSTR decreases by 0.101. This is more protection than we obtained by perturbing the finished table: on the same private tables, the strongest settings of the Digit Modifier, Gaussian noise and coarsening lower the AUC by 0.056 to 0.074. Raising the sampling temperature from 1 to 1.5 lowers the AUC by 0.077, and at a temperature of 2 the generator no longer produced a valid table.

\paragraph{Clipping is effective, and its cost depends on the safe model.}
Token clipping gives each synthetic row a budget of $k$ bits by which its probability may exceed that of the safe model, and at $k=0$ the generator samples from the safe model itself. We first use the population model of \method, fit on the reference sample, as the safe model. Clipping to it lowers the AUC of \method by 0.239 at $k=16$ and by 0.314 at $k=0$, to about 0.52. It is also the protection with the highest utility cost: at $k=0$ the correlation distance increases by 0.167 and TSTR decreases by 0.156, which is expected from a safe model that treats the columns independently. We then use the same LLM as the safe model, prompted with a second private table $T'$ that shares no row with $T$. At $k=0$ this lowers the AUC by 0.319 at a small utility cost: the change in correlation distance is not significant and TSTR decreases by 0.038. However, this protection shifts the leakage rather than removing it. At $k=0$ the release is an undefended generation from $T'$, and Section~\ref{sec:results} shows that such a release leaks the rows of its context. A privacy claim for this scheme has to cover every private row that the generator was shown.

%% file: tables/t_defense.tex
\begin{table}[t]
\caption{Defenses: change relative to the undefended release. Top: post-hoc, nine generators, seed 0 (1{,}369 releases; undefended \textsc{String-LRA} AUC 0.688). Bottom: generation-time, Gemma-4-E4B, seed 0, $n\in\{16,32\}$ (undefended AUC 0.835). Corr.\ and W1: distance to the population, positive is worse; TSTR: negative is worse.}
\label{tab:defense}
\footnotesize
\setlength{\tabcolsep}{2.2pt}
\begin{tabular}{l rr rrr}
\toprule
 & \multicolumn{2}{c}{\textsc{String-LRA}} & \multicolumn{3}{c}{Utility} \\
\cmidrule(lr){2-3}\cmidrule(lr){4-6}
Defense & AUC & TPR@10\% & Corr. & W1 & TSTR \\
\midrule
Digit Modifier, $p$ 0.25--0.5 & $-$0.045$^{***}$ & $-$0.079$^{***}$ & +0.071$^{***}$ & +0.064$^{***}$ & $-$0.035$^{***}$ \\
Value noise, sd 0.25 IQR & $-$0.028$^{***}$ & $-$0.065$^{***}$ & $-$0.004$^{*}$ & +0.005$^{***}$ & $-$0.008$^{***}$ \\
Coarsen to 5 bins & $-$0.033$^{***}$ & $-$0.071$^{***}$ & $-$0.006$^{***}$ & +0.009$^{***}$ & $-$0.014$^{***}$ \\
Shuffle each column & $-$0.082$^{***}$ & $-$0.148$^{***}$ & +0.125$^{***}$ & +0.000 & $-$0.113$^{***}$ \\
\midrule
TLP, numeric cells, $t=3$ & $-$0.133$^{***}$ & $-$0.249$^{***}$ & +0.014 & +0.015$^{***}$ & $-$0.036$^{**}$ \\
TLP, numeric cells, $t=5$ & $-$0.190$^{***}$ & $-$0.373$^{***}$ & +0.063$^{**}$ & +0.057$^{***}$ & $-$0.052$^{***}$ \\
TLP, numeric cells, $t=10$ & $-$0.219$^{***}$ & $-$0.403$^{***}$ & +0.107$^{***}$ & +0.150$^{***}$ & $-$0.101$^{***}$ \\
Clip to population, $k=16$ & $-$0.239$^{***}$ & $-$0.407$^{***}$ & +0.132$^{***}$ & $-$0.009$^{**}$ & $-$0.107$^{***}$ \\
Clip to population, $k=0$ & $-$0.314$^{***}$ & $-$0.479$^{***}$ & +0.167$^{***}$ & $-$0.015$^{***}$ & $-$0.156$^{***}$ \\
Clip to LLM on $T'$, $k=0$ & $-$0.319$^{***}$ & $-$0.507$^{***}$ & +0.014 & +0.002 & $-$0.038$^{***}$ \\
\bottomrule
\end{tabular}
\end{table}

%% file: sections/9_discussion.tex
\section{Discussion}
\label{sec:discussion}

In this work, we study the privacy leakage of in-context tabular synthesis through the strings of the released table. Fundamentally, LLMs generate categorical and numeric data as text, and prior work shows that they memorize the categorical values and the digit patterns of their context~\cite{ward2026levatt,byun2025risk}. However, a generator does not always reproduce what it memorizes exactly, and it may instead perturb the numbers that it copies. By targeting these perturbations in the string representation of tabular data, we build \method, a surrogate likelihood ratio attack for string memorization and perturbation under a conservative no-box threat model. Here, the adversary only requires the synthetic release, a target record and a reference sample, and never interacts with the generator.

\paragraph{\method is an effective and deployable attack.}
\method is consistently ahead of existing no-box attacks. On average, its AUC is 18.8 percentage points above chance, against 14.3 for LevAtt and 16.1 for DCR, the strongest feature-space attack overall. In AUC, it outperforms both LevAtt and the strongest feature-space baseline on all nine generators, and in TPR at 10\% FPR it outperforms LevAtt on all nine generators and the strongest baseline on six (Section~\ref{sec:main-results}). Moreover, these results do not depend on careful tuning. \method is insensitive to its copy probability $q$, and it does not require the adversary to choose a neighborhood radius, as averaging over the radii performs at least as well as the best single radius of each generator (Sections~\ref{sec:ablation} and~\ref{sec:radius}). The attack is also insensitive to the size of the reference set: with as few as 64 reference rows, it is within 0.02 AUC of its performance with the full reference set on every generator (Section~\ref{sec:needs}).

\method is also computationally efficient, as it audits a release in about a second of CPU time at most in our experimentation. In comparison, shadow-model attacks assume a more permissive threat model in which the adversary can run the generator, and they require orders of magnitude more compute. Even so, at the budget of 32 shadow releases that we test, we find that none of the shadow-model attacks that we evaluate is significantly ahead of \method, and that \method significantly outperforms two of them (Section~\ref{sec:needs}). Together, these properties make \method highly deployable: a data holder can audit a release before publishing it with only a small sample of population data and without any access to the generator.

\paragraph{Existing defenses offer limited protection.}
We find that many defenses are not effective against \method (Section~\ref{sec:defenses}). Post-hoc defenses that perturb the values of a finished table, including the Digit Modifier of Ward et al.~\cite{ward2026levatt}, lower its AUC by at most 0.045. We attribute this to the design of \method, which looks for evidence of membership in values that were perturbed. The protections that we find effective intervene while the table is generated, and each of them comes at a cost. TLP lowers the AUC of \method substantially, but it reduces the utility of the release as its tendency grows. Clipping to a safe model either has the highest utility cost of the protections that we evaluate or moves the privacy leakage to a second private table. This highlights that defending in-context synthesis without a large loss in utility is still an open problem.

\paragraph{Generators memorize in different ways.}
\method not only measures privacy leakage effectively, it also showcases that different LLMs behave differently. All nine generators leak membership, but the amount of leakage varies widely (Table~\ref{tab:main}). The type of leakage varies as well (Section~\ref{sec:anatomy}). Llama-3.3-70B reproduces the values of its context exactly, and tolerance for perturbed numbers adds almost nothing to the attack on its releases. In contrast, the Gemma models and Qwen3.6-27B perturb much of what they memorize, and about half of the signal that \method finds on these generators comes from this tolerance. The conclusion is that memorization and perturbation are distinct behaviors, and that LLMs differ in which of the two they exhibit. A practitioner should therefore audit the specific model and table that they intend to release, since an audit that only searches for verbatim copies will underestimate the privacy leakage of the generators that leak the most.

\paragraph{Limitations.}
We note several limitations of our study. We consider in-context generation and not fine-tuning~\cite{ward2026levatt}, on 34 datasets with contexts of at most 128 rows and tables of at most 82 columns. We assume that the reference sample is drawn from the same population as the private table and is disjoint from it, and we do not study a reference sample under distribution shift. The likelihood ratio of \method is defined under a surrogate model and not under the generator's own distribution, so it carries no optimality guarantee and its score is not calibrated as a probability, which is an advantage of shadow-model attacks. We use the score to rank the targets of a release, and with only $n$ non-members per release we further do not estimate the TPR at very low false-positive rates. The attack also scores one synthetic row at a time, so it does not score leakage that is spread over several rows. The baselines use their library configurations and so may underreport a more carefully tuned attack. We selected $q$ and the neighborhood levels of \method on the releases on which we evaluate it, not on held-out datasets. However, the attack changes by at most 0.009 AUC across the tested values of $q$ (Section~\ref{sec:ablation}), and our benchmark is comprehensive, with over 4{,}000 releases from 34 datasets and nine generators. Our shadow-model comparison covers three generators, contexts of at most 32 rows and 32 shadow releases, so it does not bound what a better-resourced adversary could achieve. Finally, our defense results assume an adversary who does not adapt to the defense, with post-hoc defenses evaluated on one seed and generation-time protections on one generator.

\section{Conclusion}
\label{sec:conclusion}

In-context learning has made LLMs attractive generators of tabular synthetic data for small private datasets, as they require no training and only a handful of example rows. In this work, we show that this convenience comes with a privacy cost that can be estimated under a conservative threat model. We propose \method, a no-box membership inference attack that treats the synthetic release as text and constructs a likelihood ratio test for whether its rows reproduce the values of a target record, either exactly or with perturbed numbers, more often than they would by chance in the population. In a large benchmark across nine generators and 34 datasets, we find that \method outperforms both the edit-distance attack LevAtt and the strongest corresponding baseline among ten feature-space attacks, while it is insensitive to its hyperparameter $q$, requires no choice of neighborhood radius, and needs only a small reference set. It audits a release in about a second of CPU time, and, at the shadow budget we test, it is not significantly outperformed by the shadow-model attacks that we evaluate, which assume access to the generator and far more compute.

Beyond measuring privacy leakage, we use \method to study how LLMs leak. We find that every generator that we test leaks membership, most of all for small private tables, and that generators differ in whether they reproduce the values of their context verbatim or perturb them. We also find that defenses that edit a finished table offer little protection against an attack that tolerates perturbations, whereas the protections that are effective act during generation and reduce utility. We hope that \method gives practitioners a practical audit to run before releasing in-context synthetic data, and gives the community a stronger attack against which to evaluate future defenses. In future work, we plan to extend the attack to leakage that is spread across several released rows, to fine-tuned generators, and to defenses that adapt to it.

%% file: sections/z_mandatory.tex
\begin{ethics}
Fundamentally, this work attacks a widely used synthetic data generation method and presents a technique that is a risk to users and organizations whose data may have been or may be used in these systems. The attack needs nothing beyond a released synthetic table and a sample of public records from the same population, information that an adversary of a real release could reasonably have.

We judge that the main use of our work is defensive: it lets a data holder measure, cheaply and with a per-record likelihood ratio, what an in-context synthetic table discloses before releasing it. The leakage we report is a property of how in-context synthesis is used, not a flaw in a particular product, so we did not undertake coordinated disclosure with model providers. We believe adversarial work is critical in creating high quality Privacy Enhancing Technologies and that the vulnerability of these systems being openly published with fully reproducible code and results is better for broader privacy efforts than not disclosing these risks.

This work minimizes said risk to the broader community by using only public benchmark datasets (the OpenML-CTR23 suite~\cite{fischer2023ctr23}); no new data about people were collected and no human subjects were involved in this attack's testing. Furthermore, language models were used through their public weights or APIs under their terms of use.
\end{ethics}

\begin{ai}
AI-based tools (Claude Opus and Sonnet 5.5) were used during this research to write and debug experiment and analysis code, to run analyses and summarize their outputs, to edit the text of this paper from the authors' original drafts and results and lastly to better clean and document the codebase and artifact. Every number in the paper's tables is produced by scripts from the experiment outputs, and every number in the text was traced to those outputs by the authors. We have manually verified and are responsible for the accuracy, originality, and integrity of the output of all AI-based tools.
\end{ai}

%% file: sections/appendix.tex

\setcounter{topnumber}{3}\setcounter{dbltopnumber}{4}\setcounter{totalnumber}{6}
\renewcommand{\topfraction}{0.85}\renewcommand{\dbltopfraction}{0.92}\renewcommand{\textfraction}{0.08}
\renewcommand{\floatpagefraction}{0.8}\renewcommand{\dblfloatpagefraction}{0.8}
\makeatletter
\newcommand{\inlinetable}[1]{%
  \par\addvspace{\bigskipamount}\noindent
  \begingroup
  \renewenvironment{table}[1][]{\begin{minipage}{\columnwidth}\def\@captype{table}}{\end{minipage}}%
  \input{#1}%
  \endgroup
  \par\addvspace{\bigskipamount}}
\newcommand{\pairtables}[2]{%
  \begin{table*}[t]%
  \renewenvironment{table}[1][]{\begin{minipage}[t]{\columnwidth}\def\@captype{table}}{\end{minipage}}%
  \input{#1}\unskip\hfill\input{#2}\unskip
  \end{table*}}
\makeatother

\FloatBarrier
\input{sections/appendix_stringlra}

\FloatBarrier
\input{sections/appendix_trie_lr_draft}

\FloatBarrier
\input{sections/appendix_setup}

\FloatBarrier
\input{sections/appendix_attacks}

\FloatBarrier
\section{Additional Results}
\label{app:results}

All tables of this appendix are built from the results notebook; AUC and TPR are per release. Every comparison is paired over releases with a two-sided paired $t$-test, as in Section~\ref{sec:setup}, and correlations are tested over releases.

\subsection{Coverage and Main Comparison}

\begin{figure*}[t]
  \centering
  \includegraphics[width=0.86\textwidth]{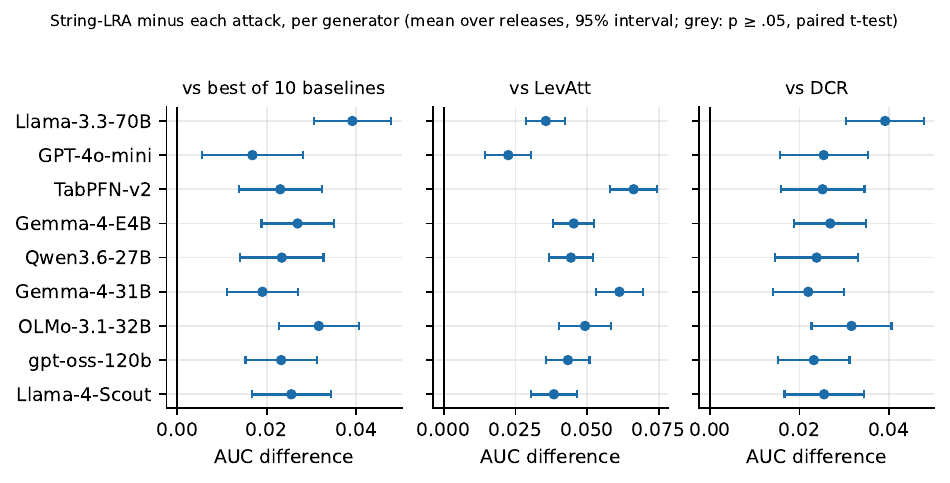}
  \caption{Paired AUC differences, \method minus the strongest baseline, LevAtt and DCR, per generator (mean over releases with its 95\% interval; grey: $p\geq0.05$ in the paired $t$-test).}
  \Description{Three dot-and-whisker panels, one row per generator. All intervals lie right of zero.}
  \label{fig:app-paired}
\end{figure*}

Table~\ref{tab:app-coverage} lists the releases per generator. Table~\ref{tab:app-scores} gives every score's AUC and TPR at 10\% FPR, and Table~\ref{tab:app-paired} the paired differences behind Table~\ref{tab:main}. Figure~\ref{fig:app-paired} shows the AUC differences graphically. DOMIAS, the density attack and Gen-LRA return no score on some releases (on 179--228, 150--208 and 103--111 of a generator's releases, respectively); their means and paired differences are taken over the releases they score.

\input{tables/t_app-coverage}

\input{tables/t_appm-scores}
\input{tables/t_appm-paired}

\input{tables/t_app-ablation-gen}

\subsection{Reference Size}
\label{app:refsize}

\begin{figure*}[t]
  \centering
  \includegraphics[width=0.8\textwidth]{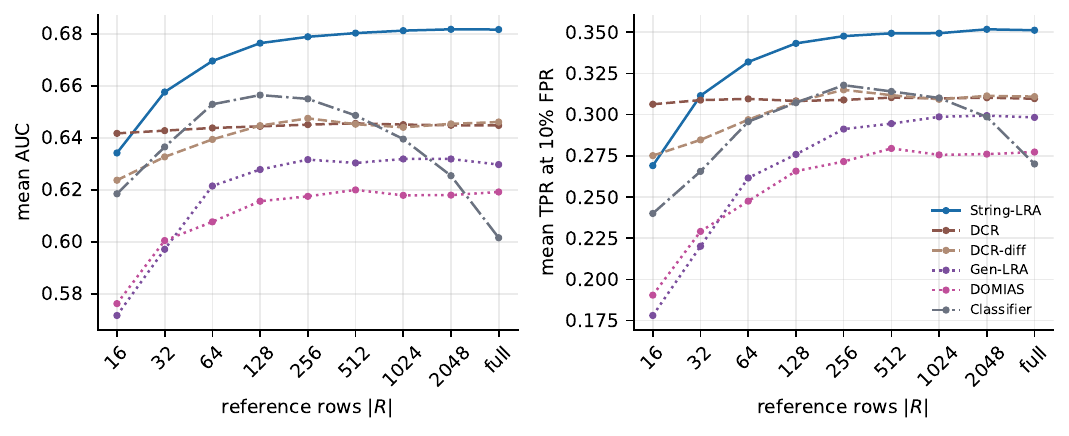}
  \caption{How much reference data the auditor needs: AUC (left) and TPR at 10\% FPR (right) against the number of reference rows $|R|$, for the 14 datasets whose reference holds more than 2{,}048 rows (mean over generators). \method saturates by $|R|\approx 128$--$256$; DCR changes little with $|R|$.}
  \Description{Line charts against the number of reference rows, from 16 to full. String-LRA rises and saturates by about 128 to 256 rows; DCR is nearly flat; the density and classifier attacks rise more slowly and the classifier attack falls at large reference sizes.}
  \label{fig:app-refsize}
\end{figure*}

Table~\ref{tab:app-refsize} gives the AUC and the TPR at 10\% FPR of \method and of the baselines that use reference data, by the number of reference rows $|R|$, and Figure~\ref{fig:app-refsize} plots them. Table~\ref{tab:app-r95} gives, for each generator, the smallest $|R|$ at which \method reaches 95\% of its full-reference gain over chance (Section~\ref{sec:needs}).

\input{tables/t_app-r95}

\input{tables/t_appm-refsize}

\begin{figure*}[t]
  \centering
  \includegraphics[width=0.8\textwidth]{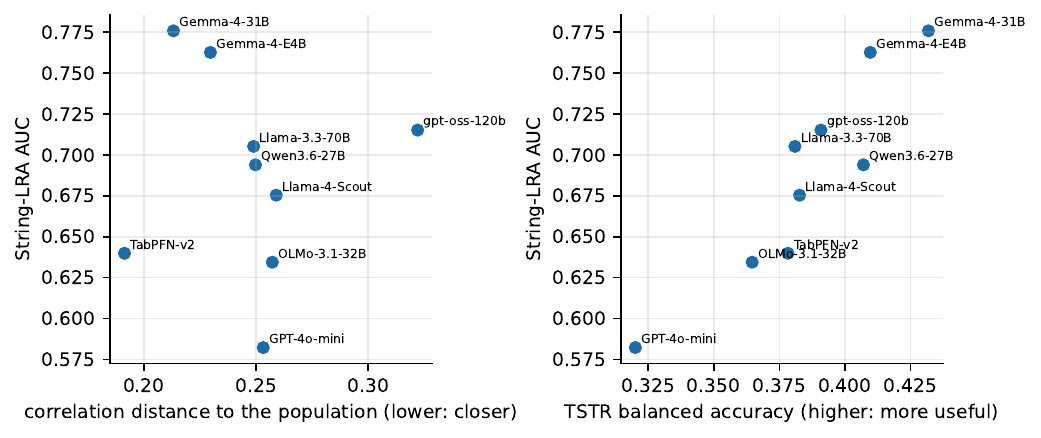}
  \caption{Leakage against data quality, per generator (mean over releases).}
  \Description{Scatter plots of mean String-LRA AUC against correlation distance and against TSTR balanced accuracy, one point per generator.}
  \label{fig:app-quality}
\end{figure*}

\subsection{Shadow-Model Attacks and Attack Cost}
\label{app:cost}

Appendix~\ref{app:attacks-shadow} describes the shadow releases and the attacks that are trained on them. Table~\ref{tab:app-shadow} gives the comparison behind Table~\ref{tab:shadow}, and Table~\ref{tab:app-shadow-cost} the GPU time that the shadow releases take. Table~\ref{tab:app-cost} gives the cost of the no-box attacks. Timings are CPU seconds on one core, scoring $2n$ records against one release, including the fit of the population model (Gemma-4-31B, seed 0; median of three repeats, taken on an otherwise idle machine; the baselines were timed in an earlier run while other jobs were running, so differences below about 30\% are noise). \method is not the cheapest no-box attack: DCR and the other distance attacks take milliseconds. Its point is that it needs about a second of CPU at most and no generator access. Over the 25 datasets that have a context of $n=128$ rows, fitting and scoring one release takes 0.20 CPU-seconds on average (median 0.11, maximum 0.96).

\input{tables/t_app-shadow-cost}

\input{tables/t_app-shadow}
\input{tables/t_appm-cost}

\subsection{Data Quality}
\label{app:quality}

Table~\ref{tab:app-quality} compares the releases of each generator with a public sample, and Figure~\ref{fig:app-quality} plots leakage against quality. ``Public'' is a random sample of $n$ reference rows, the data a holder could share without using $T$. Marginal W1 and category TV are defined in Appendix~\ref{app:defenses-setup}. Correlation distance is the mean absolute difference in Spearman correlation between numeric column pairs of the release and the population; TSTR is the balanced accuracy of a random forest trained on the release and tested on real held-out rows (target: the binned rightmost column). Within a generator, releases that leak more are also closer to the population in correlation structure, significantly on seven of nine generators (Table~\ref{tab:app-leak-quality}); copied rows are real rows, which lowers the distance mechanically, so this is not evidence that leakage buys utility.

\input{tables/t_app-leak-quality}

\input{sections/appendix_scale_auc}

\input{sections/appendix_defenses}

%% file: sections/appendix_stringlra.tex

\section{String-LRA: Implementation Details}
\label{app:stringlra}

This appendix gives the details needed to reimplement the score of
Section~\ref{sec:method}.

\paragraph{Surrogate release likelihoods.}
In Eq.~\eqref{eq:candidate-release-alternative} the signal row has
distribution
$A_{\xs}(s)=|\mathcal L|^{-1}\sum_{\ell\in\mathcal L}
\prod_c A_{c,\ell}(s_c\mid \xs)$, with
$A_{c,\ell}(v\mid \xs)=(1-q_c)Q_c(v)+q_cQ_c(v\mid\mathcal N_{c,\ell}(\xs_c))$.
Dividing by Eq.~\eqref{eq:null-release-likelihood} cancels all background-row
factors and gives
$P_1(S\mid \xs,R)/P_0(S\mid R)=N^{-1}\sum_j A_{\xs}(s_j)/Q(s_j)$, which is
Eq.~\eqref{eq:release-lr}. For exact masses,
$\mathbb E_{V\sim Q_c}[w_{c,\ell}(V;\xs)]=1$.
The numeric estimates in Eq.~\eqref{eq:ball-mass} are smoothed counts for
individual neighborhoods; they need not be the masses of one common
probability distribution over all intervals. We therefore interpret the
implemented statistic as a plug-in score, without asserting exact
likelihood-ratio normalization or false-positive calibration for it.
The surrogate also omits population dependencies between columns and
between released rows.

\paragraph{Column types and text smoothing.}
A column is numeric when its values parse as real numbers and its reference
values are nonconstant; otherwise it is text. Text models preserve raw
strings and append an end-of-string symbol. For prefix $p$, let $n(p)$ be
its reference count, $n(pa)$ the count of next character $a$, and $t(p)$ the
number of distinct observed next characters. The base distribution $B_c$ is
the add-one-smoothed distribution of the characters of the reference column,
over an alphabet of its observed characters, the end-of-string symbol, the
digits and the characters `\texttt{.}', `\texttt{-}' and `\texttt{e}'. We use
\begin{equation}
Q_c(a\mid p)=
\begin{cases}
\dfrac{n(pa)+t(p)B_c(a)}{n(p)+t(p)},&n(p)>0,\\[5pt]
B_c(a),&n(p)=0.
\end{cases}
\label{eq:witten-bell}
\end{equation}
The complete-string mass is the product of these conditionals, including
the end-of-string symbol.

\paragraph{Numeric precision and levels.}
The digit trie aligns reference values at the decimal point. Its precision
$D_c$ is the largest number of decimal places of a reference value, capped
at 10. Place $p$ has unit $10^{-p}$; a node at that place contains the values
$v$ with the same $\lfloor 10^{p}v\rfloor$, that is, the values that agree
through place $p$. The anchor $a_c$ is the coarsest place at which no node
contains at least half the reference values; if no place qualifies,
$a_c=D_c$. Define
\begin{equation}
\mathcal L=
\bigl(\{-1,0,\ldots,5\}\times\{1,2,5\}\bigr)
\cup\{\ell_=\}.
\label{eq:levels}
\end{equation}
At level $\ell=(o,j)$, column $c$ uses place $p=a_c+o$ and radius
$r_{c,\ell}=j\,10^{D_c-p}$ in Eq.~\eqref{eq:numeric-ball}.
At $\ell_=$ it uses $r_{c,\ell}=0$, testing equality after fixed-point
conversion. If $p$ is coarser than the place at which all reference values
share a node, the neighborhood is the whole line and its multiplier is 1.
If $p>D_c$, the neighborhood uses radius zero. A numeric cell whose target
or released value cannot be parsed, or exceeds $4\times10^{17}$ in magnitude
after fixed-point conversion, is scored as a miss; such reference values are
left out of $R_c$.
For example, at $D_c=3$, target $0.385$, and one step at the hundredths
place, the neighborhood extends from $0.375$ to $0.395$ on the fixed-point
grid and includes released value $0.39$.

\paragraph{Exact-match ablation.}
Fitting character models to every column and removing the level mixture
gives
\begin{equation}
w_{\mathrm{exact}}(s;\xs)=\prod_{c=1}^{d}
\left[\varepsilon+(1-\varepsilon)
\frac{\mathbf 1\{s_c=\xs_c\}}{Q_c(\xs_c)}\right].
\label{eq:exact-row-ratio}
\end{equation}
Its release score is
$L_{\mathrm{exact}}(\xs;S,R)=\log_2[N^{-1}\sum_j w_{\mathrm{exact}}(s_j;\xs)]$.
A numeric formatting difference or a one-digit change is a mismatch.

\paragraph{Largest-term ablation.}
For either row score,
\begin{equation}
\begin{aligned}
\widetilde L(\xs;S,R)&=\max_j\log_2 w(s_j;\xs)-\log_2 N\\
&\leq\log_2\!\left[\frac{1}{N}\sum_j w(s_j;\xs)\right].
\end{aligned}
\label{eq:max-approximation}
\end{equation}
This lower bound is close to the full score when one row dominates the sum.
In implementation the same inequality holds with the plug-in row scores.

\paragraph{Further variants.}
Table~\ref{tab:app-ablation-gen} reports two more variants of the numeric
cells, both at $q_c=0.5$. \emph{Equality level only} restricts $\mathcal L$
to $\ell_=$: a numeric cell counts only when it equals the target's value at
the column's precision, with the count-based mass of
Eq.~\eqref{eq:ball-mass}. \emph{One level per cell} averages over the levels
separately in each numeric column,
$\prod_{c}|\mathcal L_c|^{-1}\sum_{\ell\in\mathcal L_c}w_{c,\ell}(s_c;\xs)$,
where $\mathcal L_c$ holds the radii of one, two and five units at every
place of the column's digit trie, together with radius zero. It drops the
assumption of one perturbation scale per row.

\paragraph{Cost.}
Let $\lambda$ bound the length of a cell string. Each column model is fitted
once to the reference sample and reused for every target. The character trie
of a column is built by sorting its reference strings,
$O(|R|\lambda\log|R|)$, and storing their shared prefixes, $O(|R|\lambda^2)$.
The digit trie is built by converting the values to fixed point,
$O(|R|\lambda)$, sorting them, $O(|R|\log|R|)$, and counting the nodes at each
of at most 18 places to find the anchor, $O(|R|\log|R|)$ per place. For one
target, a text cell costs one trie lookup, $O(\lambda^2)$ with hashed
prefixes, and a numeric cell
two binary searches in the sorted reference column per level,
$O(|\mathcal L|\log|R|)$. Comparing the target with a released row costs
$O(\lambda)$ per text cell and $O(|\mathcal L|)$ per numeric cell, and
combining the cells over the levels costs $O(d|\mathcal L|)$ per row. With
$\lambda$ treated as a constant these bounds give Eq.~\eqref{eq:cost}.

\subsection{Worked Example of Figure~\ref{fig:trie}}
\label{app:trie-example}

\paragraph{Setup.}
The example has a single numeric column, so we drop the column index $c$.
Values are six-digit integers ($D=0$, so $\iota(v)=v$). The reference sample
$R$ holds $|R|=1000$ integers drawn from a log-normal distribution with
median $140{,}000$ and log-scale standard deviation $0.5$; we replaced one
draw with \texttt{123462} so that the example contains a neighbor across a
digit boundary. The target $\xs=\texttt{123456}$ does not occur in $R$, the
release is
$S=(\texttt{123455},\allowbreak\texttt{187203},\allowbreak\texttt{064310},\allowbreak\texttt{251880})$, and
$q=0.5$. For readability the example uses seven levels, radius zero and one
unit at each decimal place from $10^0$ to $10^5$, in place of the 22 levels
and the column anchor of Section~\ref{sec:population}.

\paragraph{Neighborhoods and per-level ratios.}
Along the path of $\xs$, the nodes of the digit trie hold $1000$ (root),
$546$ (\texttt{1}), $75$ (\texttt{12}), $6$ (\texttt{123}) and $2$
(\texttt{1234}) reference values, and no reference value begins with
\texttt{12345}. The neighborhood at level $\ell$ is the interval
$[\xs-r_\ell,\ \xs+r_\ell]$ (Eq.~\eqref{eq:numeric-ball}), which is not a
node of the trie: at $r_\ell=10^3$ it contains the $6$ values under
\texttt{123} together with $2$ under \texttt{122} and $6$ under
\texttt{124}, and at $r_\ell=10$ it contains only \texttt{123462}.
Table~\ref{tab:trie-example} lists the number $k_\ell$ of reference values
in each neighborhood, its mass $\widehat m_\ell=(1+k_\ell)/(1+|R|)$
(Eq.~\eqref{eq:ball-mass}) and the ratio $w_\ell(s_1;\xs)$ of the first
released row (Eq.~\eqref{eq:cell-ratio}). Since $|s_1-\xs|=1$, the row $s_1$
lies in every neighborhood with $r_\ell\ge 1$, where
$w_\ell=\tfrac12+\tfrac12\,\widehat m_\ell^{-1}$, and it misses at
$r_\ell=0$, where $w_\ell=\tfrac12$. The evidence grows as the neighborhood
narrows, up to $w_\ell=501$ ($8.97$ bits) at the smoothing floor
$\widehat m_\ell=1/(1+|R|)$.

\begin{table}[t]
  \centering
  \caption{Per-level computation for $s_1=\texttt{123455}$ and
  $\xs=\texttt{123456}$ in Figure~\ref{fig:trie}, with $|R|=1000$ and
  $q=0.5$.}
  \label{tab:trie-example}
  \footnotesize
  \setlength{\tabcolsep}{3.5pt}
  \begin{tabular}{@{}rlrrcrr@{}}
    \toprule
    $r_\ell$ & $\mathcal N_\ell(\xs)$ & $k_\ell$ & $\widehat m_\ell$ &
    $s_1\in\mathcal N_\ell$ & $w_\ell$ & $\log_2 w_\ell$\\
    \midrule
    $10^5$ & $[23456,\,223456]$  & 856 & $857/1001$ & yes &   1.084 &  0.12\\
    $10^4$ & $[113456,\,133456]$ & 140 & $141/1001$ & yes &   4.050 &  2.02\\
    $10^3$ & $[122456,\,124456]$ &  14 &  $15/1001$ & yes &  33.87  &  5.08\\
    $10^2$ & $[123356,\,123556]$ &   3 &   $4/1001$ & yes & 125.6   &  6.97\\
    $10$   & $[123446,\,123466]$ &   1 &   $2/1001$ & yes & 250.8   &  7.97\\
    $1$    & $[123455,\,123457]$ &   0 &   $1/1001$ & yes & 501.0   &  8.97\\
    $0$    & $\{123456\}$        &   0 &   $1/1001$ & no  &   0.500 & $-1.00$\\
    \bottomrule
  \end{tabular}
\end{table}

\paragraph{Aggregation.}
Averaging over the levels (Eq.~\eqref{eq:approx-row-ratio}) gives
$w(s_1;\xs)=\tfrac17\sum_{\ell}w_\ell=130.98$, or $7.03$ bits; the score
averages $w_\ell$ and not its logarithm. The rows $s_2$ and $s_3$ lie within
$10^5$ of the target, so they match only at the coarsest level and receive
$w=(1.084+6\cdot\tfrac12)/7=0.583$. The row $s_4$ matches no level and
receives $w=\tfrac12$. By Eqs.~\eqref{eq:release-lr}
and~\eqref{eq:release-log-lr},
\begin{gather*}
  \widehat\Lambda(\xs;S,R)=\tfrac14\,(130.98+0.58+0.58+0.50)=33.16,\\
  L(\xs;S,R)=\log_2\widehat\Lambda(\xs;S,R)=5.05\ \text{bits}.
\end{gather*}
The average over rows discounts the single near-copy by about $\log_2 N=2$
bits. If $s_1$ were replaced by a row that matches no level, the score would
fall to $\widehat\Lambda=0.542$, that is, $L=-0.88$ bits.

%% file: sections/appendix_trie_lr_draft.tex

\section{Why the Reference Scores Estimate Likelihood Ratios}
\label{app:surrogate-lr}

The tries of Section~\ref{sec:population} estimate, from the reference sample,
the population mass of a neighborhood of each target cell. We make precise how
error in those masses affects the likelihood ratio of
Section~\ref{sec:stringlra}. The results concern the two \emph{surrogate}
release models in Eqs.~\eqref{eq:null-release-likelihood} and
\eqref{eq:candidate-release-alternative}; they do not assume that either model
equals the generator's distribution.

Let $P_c$ be the population distribution of raw strings in column $c$, including
the end-of-string symbol in their character representation, and let $Q_{c,R}$
be the Witten--Bell trie fitted to a reference sample $R$ of $|R|$ independent
rows. We first treat \textsc{String-LRA-exact}, in which every cell is a text
cell. Write $L_{\mathrm{exact}}(\xs;S,R)$ for its score
(Eq.~\eqref{eq:exact-row-ratio}) computed with these tries, and
$L_{P,\mathrm{exact}}(\xs;S)$ for the same algebraic score with every
$Q_{c,R}(\xs_c)$ replaced by $P_c(\xs_c)$. Both use the same
$\varepsilon\in(0,1)$ and the same fixed target $\xs$ and release
$S=(s_1,\ldots,s_N)$.

\noindent\textbf{Proposition (consistency and stability of the exact score).}
Assume the character alphabet of each column is finite and contains the
end-of-string symbol, the reference rows are i.i.d.\ from $P$, and
$P_c(\xs_c)>0$ for every column of $\xs$. Then, almost surely, for every column
$c$,
\begin{equation}
\begin{gathered}
  Q_{c,R}(\xs_c)\longrightarrow P_c(\xs_c),\\
  L_{\mathrm{exact}}(\xs;S,R)\longrightarrow L_{P,\mathrm{exact}}(\xs;S)
  \quad\text{as }|R|\longrightarrow\infty.
\end{gathered}
  \label{eq:trie-score-consistency}
\end{equation}
More precisely, whenever the fitted probabilities are positive,
\begin{equation}
\begin{aligned}
  &\bigl|L_{\mathrm{exact}}(\xs;S,R)-L_{P,\mathrm{exact}}(\xs;S)\bigr|\\
  &\quad\leq \max_{1\leq j\leq N}
  \sum_{c:\,s_{jc}=\xs_c}
  \left|\log_2 Q_{c,R}(\xs_c)-\log_2 P_c(\xs_c)\right|.
\end{aligned}
  \label{eq:trie-score-error}
\end{equation}

\noindent\emph{Proof.}
Fix a column and a prefix $p$ of $\xs_c$ with $P_c(p)>0$. Let $a$ be its next
character, possibly the end-of-string symbol. By the strong law of large
numbers, $n(p)/|R|\to P_c(p)$ and $n(pa)/|R|\to P_c(pa)$ almost surely. The
number $t(p)$ of observed continuations is at most the alphabet size, and
$0\leq B_c(a)\leq1$. Thus the smoothing terms in
Eq.~\eqref{eq:witten-bell}, divided by $|R|$, vanish, giving
$Q_{c,R}(a\mid p)\to P_c(pa)/P_c(p)$. Because $P_c(\xs_c)>0$, this holds for each
of its finitely many prefixes. Multiplying the conditional probabilities,
including that of the end-of-string symbol, proves
$Q_{c,R}(\xs_c)\to P_c(\xs_c)>0$.

For a released cell that does not equal $\xs_c$, both scores contribute the
constant $\log_2\varepsilon$. For a matching cell, set
$h(z)=\log_2[\varepsilon+(1-\varepsilon)2^{-z}]$, where $z=\log_2 Q_c(\xs_c)$.
Its derivative has magnitude
\begin{equation*}
  |h'(z)|=
  \frac{(1-\varepsilon)2^{-z}}
       {\varepsilon+(1-\varepsilon)2^{-z}}\leq1.
\end{equation*}
The mean-value theorem bounds the change in each matching cell's log score
by the corresponding difference in log population probability. Summing over
cells bounds each row-score error by the sum in
Eq.~\eqref{eq:trie-score-error}. Finally,
$\log_2(N^{-1}\sum_j2^{u_j})$ is 1-Lipschitz in the maximum norm: if
$|u_j-v_j|\leq d$ for all $j$, the two sums differ by factors between
$2^{-d}$ and $2^d$. Applying this fact to the released rows proves the bound.
Its right-hand side tends to zero, proving Eq.~\eqref{eq:trie-score-consistency}.

When every released cell also has positive probability under its column's
$P_c$, $L_{P,\mathrm{exact}}(\xs;S)$ is the log-likelihood ratio obtained by
replacing $Q_c$ with $P_c$ in the two surrogate release models. The
proposition therefore shows that the trie-based exact score estimates that
\emph{population-model} likelihood ratio. It does not show that the score
converges to $\Lambda^\star(\xs;S)$ of Eq.~\eqref{eq:ideal-lr}: the generator
may have dependence between columns or produce strings outside the population
model's support.

\paragraph{Extension to numeric neighborhoods.}
The numeric factors of \method use empirical neighborhood masses in place of
trie probabilities. Their population target is nonetheless another likelihood
ratio. For a fixed neighborhood $B$ of population mass $m=P_c(B)>0$, the
target-conditioned distribution $(1-q)P_c+qP_c(\cdot\mid B)$ has likelihood
ratio $(1-q)+q\mathbf 1\{s_c\in B\}/m$ against $P_c$. In the implemented
score, $B$ also depends on the reference sample, through the precision $D_c$
and the anchor $a_c$ of the column's digit trie
(Appendix~\ref{app:stringlra}). The following statement accounts for that
dependence.

For each numeric column, interpret $P_c$ on parsed numeric values. Let
$D_c^*$ be the largest number of decimal places of a value in the support of
$P_c$, capped at 10, and let $a_c^*$ be the coarsest place at which no node of
the digit trie at precision $D_c^*$ has population mass at least $1/2$, or
$D_c^*$ if no place qualifies. For a
level $\ell$, let $\mathcal N^*_{c,\ell}$ be the neighborhood of
Eq.~\eqref{eq:numeric-ball} built with $D_c^*$ and $a_c^*$, and
$m^*_{c,\ell}=P_c(\mathcal N^*_{c,\ell})$. Let $L(\xs;S,R)$ be the implemented
log release score (Eq.~\eqref{eq:release-log-lr}), and let $L_P(\xs;S)$ use
$P_c(\xs_c)$ for text matches, $\mathcal N^*_{c,\ell}$ for numeric
neighborhoods, and $m^*_{c,\ell}$ for their masses. Both average over the same
levels $\mathcal L$ and released rows, with fixed $q\in(0,1)$.

\noindent\textbf{Proposition (consistency of \textsc{String-LRA}).}
Assume the reference rows are i.i.d., the text columns satisfy the conditions
of the preceding proposition, and the numeric/text column partition is fixed.
For every numeric column, assume that $P_c$ puts positive probability on
values with at least $D_c^*$ decimal places, that no node of its digit trie
has population mass exactly $1/2$, and that $m^*_{c,\ell}>0$ for every
$\ell\in\mathcal L$. For fixed $\xs$ and $S$, then
\begin{equation}
  L(\xs;S,R)
  \longrightarrow L_P(\xs;S)
  \quad\text{almost surely as }|R|\longrightarrow\infty.
  \label{eq:approx-score-consistency}
\end{equation}
Once the sample precision and anchor of every numeric column equal $D_c^*$ and
$a_c^*$, write $M_j^t=\{c\in\mathcal C_{\mathrm{text}}:s_{jc}=\xs_c\}$ and
$M_{j,\ell}^n=\{c\in\mathcal C_{\mathrm{num}}:s_{jc}\in\mathcal N^*_{c,\ell}\}$.
Let $d_{c}^t=|\log_2 Q_{c,R}(\xs_c)-\log_2 P_c(\xs_c)|$ and
$d_{c,\ell}^n=|\log_2\widehat m_{c,\ell}(\xs)-\log_2 m_{c,\ell}^*|$.
The score error is at most
\begin{equation}
\left|L(\xs;S,R)-L_P(\xs;S)\right|
\leq\max_{j,\ell}\left\{
\sum_{c\in M_j^t}d_{c}^t
+\sum_{c\in M_{j,\ell}^n}d_{c,\ell}^n\right\}.
\label{eq:approx-score-error}
\end{equation}

\noindent\emph{Proof.}
The sample precision is nondecreasing in $|R|$ and at most $D_c^*$, and a
value with at least $D_c^*$ decimal places is observed almost surely, so the
sample precision equals $D_c^*$ for all large $|R|$. At that precision, the
largest node mass at a place can only grow as the place gets coarser, for the
population and for the sample alike, because the nodes of a coarser place are
unions of the nodes of a finer one. The anchor is therefore determined by the
largest node masses at the two places $a_c^*$ and $a_c^*-1$. The empirical
distribution of a discrete variable converges in total variation, so these
two maxima converge almost surely to their population values, one below
$1/2$ and one above it. Hence the sample anchor equals $a_c^*$ for all large
$|R|$. If no place qualifies, the largest node mass at place $D_c^*$ exceeds
$1/2$ in the population and therefore in all large samples, and both anchors
equal $D_c^*$. From then on every sample neighborhood is the fixed set
$\mathcal N^*_{c,\ell}$: it is defined on the integer grid of the fixed-point
values, so which released cells it contains no longer depends on $R$, and its
smoothed empirical mass converges to $m^*_{c,\ell}>0$ by the strong law. For
a matching numeric cell, the function
$g(z)=\log_2[(1-q)+q2^{-z}]$, with $z=\log_2 m$, has
$|g'(z)|=q2^{-z}/[(1-q)+q2^{-z}]\leq1$; a mismatch contributes the constant
$\log_2(1-q)$. The preceding proposition gives the corresponding bound for
text cells. Finally, the log score is a log-sum-exp over the finitely many
row--level pairs $(j,\ell)$, so the same maximum-norm argument proves
Eq.~\eqref{eq:approx-score-error} and hence
Eq.~\eqref{eq:approx-score-consistency}.

\paragraph{Why tolerance can add signal.}
The preceding proposition justifies estimation of the surrogate ratio; it
does not compare attack accuracy. A one-cell example shows why the numeric
alternative can help. Let $Y$ be a released value, let $B$ have population
mass $m\in(0,1)$, and suppose $Y\sim P_c$ under $H_0$ while under $H_1$ it
comes from $(1-q)P_c+qK$, where $K(B)=1$. The neighborhood score has two
values, according to whether $Y\in B$, and its AUC is
\begin{equation}
  \mathrm{AUC}_{B}
  =\frac12+\frac12\bigl[\Pr_{1}(Y\in B)-\Pr_{0}(Y\in B)\bigr]
  =\frac12+\frac{q}{2}(1-m).
  \label{eq:neighborhood-auc}
\end{equation}
This holds for any perturbation distribution $K$ supported in $B$; when
$K=P_c(\cdot\mid B)$, the neighborhood score is also the exact likelihood
ratio for this one-cell model. If perturbation changes the stored string and
exact equality has the same probability under $H_0$ and $H_1$, an exact-match
score has AUC $1/2$ in this example. The gain is therefore explained by
crediting nearby values that are individually unlikely to match exactly, but
jointly occupy a small fraction $m$ of the population. This example does not
imply that \method always outperforms exact matching for the full release or
for every generator, nor does it identify the generator-specific likelihood
ratio. In our ablation (Table~\ref{tab:ablation}), \method gains $0.072$ AUC
over \textsc{String-LRA-exact}, while restricting numeric cells to the
equality level recovers only $0.009$ of that gain
(Table~\ref{tab:app-ablation-gen} gives both variants by generator). The example gives one
mechanism for the observed benefit of tolerance.

%% file: sections/appendix_setup.tex

\section{Datasets and Generation Prompt}
\label{app:setup}

\subsection{Datasets}
\label{app:datasets}

Table~\ref{tab:ctr23_metadata} lists the 34 datasets of the OpenML-CTR23 suite~\cite{fischer2023ctr23} that we use in the experiments of Section~\ref{sec:setup}, with the number of numeric and categorical columns and the number of instances of each.

\begin{table}[t]
\caption{ICL Experiment Dataset Characteristics}
\label{tab:ctr23_metadata}
\footnotesize
\begin{tabular}{lrrr}
\toprule
Dataset Name & Num. Numeric & Num. Categorical & Instances \\
\midrule
Moneyball & 9 & 6 & 1232 \\
QSAR\_fish\_toxicity & 7 & 0 & 908 \\
abalone & 8 & 1 & 4177 \\
airfoil\_self\_noise & 6 & 0 & 1503 \\
auction\_verification & 6 & 2 & 2043 \\
brazilian\_houses & 6 & 4 & 10692 \\
california\_housing & 9 & 0 & 20640 \\
cars & 18 & 0 & 804 \\
concrete\_compressive\_strength & 9 & 0 & 1030 \\
cps88wages & 3 & 4 & 28155 \\
cpu\_activity & 22 & 0 & 8192 \\
diamonds & 7 & 3 & 53940 \\
energy\_efficiency & 9 & 0 & 768 \\
fifa & 28 & 1 & 19178 \\
forest\_fires & 11 & 0 & 517 \\
fps\_benchmark & 31 & 13 & 24624 \\
grid\_stability & 13 & 0 & 10000 \\
health\_insurance & 5 & 7 & 22272 \\
kin8nm & 9 & 0 & 8192 \\
kings\_county & 18 & 4 & 21613 \\
miami\_housing & 16 & 0 & 13932 \\
naval\_propulsion\_plant & 15 & 0 & 11934 \\
physiochemical\_protein & 10 & 0 & 45730 \\
pumadyn32nh & 33 & 0 & 8192 \\
red\_wine & 12 & 0 & 1599 \\
sarcos & 22 & 0 & 48933 \\
socmob & 2 & 4 & 1156 \\
solar\_flare & 3 & 8 & 1066 \\
space\_ga & 7 & 0 & 3107 \\
student\_performance\_por & 14 & 17 & 649 \\
superconductivity & 82 & 0 & 21263 \\
video\_transcoding & 17 & 2 & 68784 \\
wave\_energy & 49 & 0 & 72000 \\
white\_wine & 12 & 0 & 4898 \\
\bottomrule
\end{tabular}
\end{table}

\subsection{Generation Prompt}
\label{sec:prompt}

Listing~\ref{lst:prompt} gives the prompt of Byun et al.~\cite{byun2025risk}, which every generator receives. The fields in braces are filled with the name of the dataset, its column names, summary statistics of the context table, the context table as CSV, and the number of rows requested in the call. A release has as many synthetic rows as its context ($N=n$), requested in calls of at most 32 rows.

\begin{lstlisting}[basicstyle=\ttfamily\footnotesize, breaklines=true, frame=single, caption={ICL Prompt Template}, label={lst:prompt}]
System role: You are a tabular synthetic data generation model.

Your goal is to produce data that mirrors the given examples in 
causal structure and feature/label distributions, 
while maximizing diversity.

Context: Leverage your in-context learning to generate realistic, 
diverse samples.

Output format: JSON.

Dataset name: {dataset_name}

Column names (in order): {col_names}

Summary statistics:
{summary_stats}

CSV of full data:
{data}

Please generate {batch_size} rows of synthetic data.

Treat the rightmost column as the target. Return only a JSON object:
{
  "synthetic_data": "<CSV string>"
}

Do not include any additional text.
\end{lstlisting}

%% file: sections/appendix_attacks.tex

\section{Attack Details}
\label{app:attacks}

This appendix describes the attacks of Section~\ref{sec:setup} and how each is configured. Every attack scores the same $2n$ records of a release, its $n$ members and $n$ non-members, and a higher score indicates a member. The attacks that use reference data receive the same reference sample $R$ as \method.

\subsection{No-Box Attacks}
\label{app:attacks-nobox}

\paragraph{\method}
We use a copy probability of $q_c=0.5$ in numeric columns and $q_c=1-\varepsilon$ with $\varepsilon=2^{-6}$ in text columns, the $|\mathcal L|=22$ neighborhood levels of Section~\ref{sec:approx}, and we average the row ratios over all rows of the release. Appendix~\ref{app:stringlra} gives the implementation details.

\paragraph{LevAtt.}
LevAtt~\cite{ward2026levatt} serializes a record as the text of its cells, joined by commas as they appear in the released file. The score of a record is the negative of the smallest Levenshtein distance between its string and the string of any synthetic row. LevAtt uses no reference data and has no hyperparameters.

\paragraph{Feature-space attacks.}
The ten feature-space attacks are taken from Synth-MIA~\cite{synthmia}, each in its default configuration (Table~\ref{tab:app-attacks}). They share one representation of the data, which is fit on the reference sample. Numeric columns are parsed as numbers and standardized, and a cell that does not parse is replaced by the median of its column in the reference. Text columns are ordinal-encoded, and a value that does not occur in the reference receives the code $-1$. The three attacks that estimate a density use a Gaussian kernel density estimate with Silverman's bandwidth. On some releases this estimate cannot be computed, and the attack then returns no score for the release (Appendix~\ref{app:results}). LOGAN and the classifier attack are not seeded, so their scores vary slightly between runs. The ``best baseline'' of Table~\ref{tab:main} is, for each generator, the attack with the highest mean among the ten.

\begin{table*}[t]
  \caption{The ten feature-space attacks of Synth-MIA~\cite{synthmia}, in the default configuration that we use. $x^*$ is the scored record, $S$ the release and $R$ the reference sample, all in the shared feature representation; distances are Euclidean.}
  \label{tab:app-attacks}
  \footnotesize
  \begin{tabular}{l p{11.2cm} c l}
    \toprule
    Attack & Score of a record $x^*$ & Uses $R$ & Origin \\
    \midrule
    DCR & negative distance from $x^*$ to the closest row of $S$ & no & \cite{chen2020ganleaks} \\
    DCR-diff & distance from $x^*$ to the closest row of $R$ minus its distance to the closest row of $S$ & yes & \cite{chen2020ganleaks} \\
    MC & share of the rows of $S$ that are closer to $x^*$ than $\varepsilon$, the median over the scored records of the distance to their closest row of $S$ & no & \cite{hilprecht2019mc} \\
    Local neighborhood & share of the rows of $S$ within distance 1 of $x^*$ & no & \cite{synthmia} \\
    Density & kernel density estimate of $S$ at $x^*$ & no & \cite{houssiau2022tapas} \\
    DOMIAS & kernel density estimate of $S$ at $x^*$ divided by that of $R$ at $x^*$ & yes & \cite{vanbreugel2023domias} \\
    Gen-LRA & log-likelihood of the 5 rows of $S$ closest to $x^*$ under a kernel density estimate of $R\cup\{x\}$, minus their log-likelihood under that of $R$ & yes & \cite{ward2025genlra} \\
    Classifier & a random forest is trained to separate $S$ from $R$; the score is its predicted probability that $x^*$ is synthetic & yes & \cite{houssiau2022tapas} \\
    LOGAN & a network with two hidden layers of 256 units is trained to separate $S$ from as many rows of $R$; the score is its logit for the synthetic class at $x^*$ & yes & \cite{hayes2019logan} \\
    DPI & among the 20 nearest neighbors of $x^*$ in $R\cup S$, the number of rows of $S$ divided by the number of rows of $R$ & yes & \cite{ward2024dpi} \\
    \bottomrule
  \end{tabular}
\end{table*}

\subsection{Shadow-Model Attacks}
\label{app:attacks-shadow}

The shadow-model attacks of Section~\ref{sec:needs} assume an attacker who can run the target generator. We attack the seed-0 releases of 10 datasets at $n\in\{16,32\}$ for Gemma-4-E4B, gpt-oss-120b and Qwen3.6-27B, which gives 20 target releases per generator.

\paragraph{Shadow releases.}
The targets of a release are its $2n$ scored records. The attacker forms a pool of $4n$ records from the targets and $2n$ additional rows of the test file. A shadow context is a sample of $n$ rows drawn from this pool without replacement, so each target is in about a quarter of the shadow contexts. The generator is run on every shadow context with the prompt and the sampling settings of the target release, which gives one shadow release per context. We generate 32 shadow releases for each target release. The reference sample of every score in this comparison is the test file without the pool. Every attack is fit on the shadow releases only and is then applied to the target release.

\paragraph{LiRA}
We apply LiRA~\cite{carlini2022lira} to the score of \method. For each target, we use the offline variant, which takes the mean of its scores on the shadow releases whose context does not contain it. The attack score is the target's score on the target release minus this mean, divided by a standard deviation that is pooled over the targets of the release.

\paragraph{Groundhog.}
Following Stadler et al.~\cite{stadler2022groundhog}, we train one random forest of 100 trees per target on features of a whole release, labeled by whether the target is in the context of the shadow release. The features are the mean, median, standard deviation, minimum and maximum of each numeric column, the frequencies of the ten most common reference values of each text column, and the pairwise correlations of the numeric columns.

\paragraph{Query attack.}
Following TAPAS~\cite{houssiau2022tapas}, we train one random forest of 100 trees per target on 60 query features. Each feature is the share of the rows of a release that match the target on a random subset of one to three columns, where numeric values are compared by their decile bin in the reference.

\paragraph{Meta-classifiers.}
The two meta-classifiers are a logistic regression and a gradient-boosting classifier. Each is trained on all pairs of a target and a shadow release, with four features of the target relative to the release: the score of \method, a second likelihood-ratio score that prices each numeric cell by the reference mass of the smallest interval around the target's value that contains the released value, the distance to the closest synthetic row, and the mean distance to the five closest synthetic rows.

%% file: tables/t_app-coverage.tex
\begin{table}[t]
\caption{Coverage: releases per generator (seeds 0 / 1 / 2) and datasets.}
\label{tab:app-coverage}
\footnotesize
\begin{adjustbox}{max width=\linewidth}
\begin{tabular}{lrrr}
\toprule
Generator & Releases & seed 0 / 1 / 2 & Datasets \\
\midrule
Llama-3.3-70B\textsuperscript{\dag} & 423 & 141 / 141 / 141 & 30 \\
GPT-4o-mini\textsuperscript{\dag} & 447 & 151 / 149 / 147 & 34 \\
TabPFN-v2\textsuperscript{\dag} & 480 & 160 / 160 / 160 & 34 \\
Gemma-4-E4B & 447 & 148 / 150 / 149 & 34 \\
Qwen3.6-27B & 479 & 160 / 159 / 160 & 34 \\
Gemma-4-31B & 479 & 160 / 160 / 159 & 34 \\
OLMo-3.1-32B & 419 & 142 / 139 / 138 & 32 \\
gpt-oss-120b & 470 & 159 / 156 / 155 & 34 \\
Llama-4-Scout & 444 & 148 / 146 / 150 & 34 \\
\bottomrule
\end{tabular}
\end{adjustbox}
\end{table}

%% file: tables/t_appm-scores.tex
\begin{table*}[t]
\caption{Mean $\pm$ standard deviation over releases of the score of every attack on the 4{,}088 releases of Table~\ref{tab:main}: AUC (top) and TPR at 10\% FPR (bottom). Best per row in bold; the last column is the best of the ten Synth-MIA baselines.}
\label{tab:app-scores}
\footnotesize
\setlength{\tabcolsep}{3pt}
\begin{adjustbox}{max width=\linewidth}
\begin{tabular}{lrrrrrrrr}
\toprule
\multicolumn{9}{l}{\emph{AUC}} \\
Generator & \textsc{String-LRA} & LevAtt & DCR & DCR-diff & Gen-LRA & DOMIAS & Classifier & Best of all 10 baselines \\
\midrule
Llama-3.3-70B\textsuperscript{\dag} & \textbf{0.705}{\,\scriptsize$\pm$0.152} & 0.670{\,\scriptsize$\pm$0.149} & 0.666{\,\scriptsize$\pm$0.146} & 0.666{\,\scriptsize$\pm$0.145} & 0.638{\,\scriptsize$\pm$0.142} & 0.622{\,\scriptsize$\pm$0.134} & 0.658{\,\scriptsize$\pm$0.145} & 0.666{\,\scriptsize$\pm$0.146 (DCR)} (DCR) \\
GPT-4o-mini\textsuperscript{\dag} & \textbf{0.582}{\,\scriptsize$\pm$0.100} & 0.560{\,\scriptsize$\pm$0.097} & 0.557{\,\scriptsize$\pm$0.102} & 0.557{\,\scriptsize$\pm$0.098} & 0.541{\,\scriptsize$\pm$0.095} & 0.559{\,\scriptsize$\pm$0.084} & 0.532{\,\scriptsize$\pm$0.076} & 0.559{\,\scriptsize$\pm$0.084 (DOMIAS)} (DOMIAS) \\
TabPFN-v2\textsuperscript{\dag} & \textbf{0.640}{\,\scriptsize$\pm$0.111} & 0.574{\,\scriptsize$\pm$0.103} & 0.615{\,\scriptsize$\pm$0.109} & 0.617{\,\scriptsize$\pm$0.105} & 0.596{\,\scriptsize$\pm$0.091} & 0.609{\,\scriptsize$\pm$0.075} & 0.562{\,\scriptsize$\pm$0.077} & 0.617{\,\scriptsize$\pm$0.105 (DCR-diff)} (DCR-diff) \\
Gemma-4-E4B & \textbf{0.763}{\,\scriptsize$\pm$0.122} & 0.717{\,\scriptsize$\pm$0.129} & 0.736{\,\scriptsize$\pm$0.132} & 0.733{\,\scriptsize$\pm$0.131} & 0.707{\,\scriptsize$\pm$0.141} & 0.703{\,\scriptsize$\pm$0.128} & 0.704{\,\scriptsize$\pm$0.129} & 0.736{\,\scriptsize$\pm$0.132 (DCR)} (DCR) \\
Qwen3.6-27B & \textbf{0.694}{\,\scriptsize$\pm$0.149} & 0.650{\,\scriptsize$\pm$0.138} & 0.670{\,\scriptsize$\pm$0.157} & 0.671{\,\scriptsize$\pm$0.153} & 0.663{\,\scriptsize$\pm$0.153} & 0.642{\,\scriptsize$\pm$0.139} & 0.649{\,\scriptsize$\pm$0.140} & 0.671{\,\scriptsize$\pm$0.153 (DCR-diff)} (DCR-diff) \\
Gemma-4-31B & \textbf{0.776}{\,\scriptsize$\pm$0.147} & 0.715{\,\scriptsize$\pm$0.145} & 0.754{\,\scriptsize$\pm$0.161} & 0.757{\,\scriptsize$\pm$0.157} & 0.743{\,\scriptsize$\pm$0.159} & 0.719{\,\scriptsize$\pm$0.154} & 0.712{\,\scriptsize$\pm$0.144} & 0.757{\,\scriptsize$\pm$0.157 (DCR-diff)} (DCR-diff) \\
OLMo-3.1-32B & \textbf{0.634}{\,\scriptsize$\pm$0.112} & 0.585{\,\scriptsize$\pm$0.107} & 0.603{\,\scriptsize$\pm$0.112} & 0.602{\,\scriptsize$\pm$0.112} & 0.586{\,\scriptsize$\pm$0.112} & 0.574{\,\scriptsize$\pm$0.078} & 0.589{\,\scriptsize$\pm$0.101} & 0.603{\,\scriptsize$\pm$0.112 (DCR)} (DCR) \\
gpt-oss-120b & \textbf{0.715}{\,\scriptsize$\pm$0.153} & 0.672{\,\scriptsize$\pm$0.145} & 0.692{\,\scriptsize$\pm$0.163} & 0.691{\,\scriptsize$\pm$0.159} & 0.678{\,\scriptsize$\pm$0.152} & 0.649{\,\scriptsize$\pm$0.136} & 0.673{\,\scriptsize$\pm$0.144} & 0.692{\,\scriptsize$\pm$0.163 (DCR)} (DCR) \\
Llama-4-Scout & \textbf{0.675}{\,\scriptsize$\pm$0.132} & 0.637{\,\scriptsize$\pm$0.135} & 0.650{\,\scriptsize$\pm$0.141} & 0.649{\,\scriptsize$\pm$0.137} & 0.625{\,\scriptsize$\pm$0.139} & 0.611{\,\scriptsize$\pm$0.117} & 0.628{\,\scriptsize$\pm$0.127} & 0.650{\,\scriptsize$\pm$0.141 (DCR)} (DCR) \\
\midrule
\multicolumn{9}{l}{\emph{TPR at 10\% FPR}} \\
Llama-3.3-70B\textsuperscript{\dag} & \textbf{0.389}{\,\scriptsize$\pm$0.267} & 0.328{\,\scriptsize$\pm$0.259} & 0.334{\,\scriptsize$\pm$0.254} & 0.338{\,\scriptsize$\pm$0.244} & 0.305{\,\scriptsize$\pm$0.246} & 0.279{\,\scriptsize$\pm$0.229} & 0.343{\,\scriptsize$\pm$0.247} & 0.343{\,\scriptsize$\pm$0.247 (Classifier)} (Classifier) \\
GPT-4o-mini\textsuperscript{\dag} & \textbf{0.190}{\,\scriptsize$\pm$0.143} & 0.166{\,\scriptsize$\pm$0.129} & 0.174{\,\scriptsize$\pm$0.128} & 0.171{\,\scriptsize$\pm$0.131} & 0.162{\,\scriptsize$\pm$0.120} & 0.162{\,\scriptsize$\pm$0.105} & 0.150{\,\scriptsize$\pm$0.108} & 0.174{\,\scriptsize$\pm$0.128 (DCR)} (DCR) \\
TabPFN-v2\textsuperscript{\dag} & \textbf{0.253}{\,\scriptsize$\pm$0.174} & 0.173{\,\scriptsize$\pm$0.139} & 0.231{\,\scriptsize$\pm$0.164} & 0.233{\,\scriptsize$\pm$0.151} & 0.205{\,\scriptsize$\pm$0.132} & 0.206{\,\scriptsize$\pm$0.114} & 0.182{\,\scriptsize$\pm$0.119} & 0.233{\,\scriptsize$\pm$0.151 (DCR-diff)} (DCR-diff) \\
Gemma-4-E4B & \textbf{0.499}{\,\scriptsize$\pm$0.240} & 0.416{\,\scriptsize$\pm$0.231} & 0.470{\,\scriptsize$\pm$0.242} & 0.458{\,\scriptsize$\pm$0.238} & 0.429{\,\scriptsize$\pm$0.250} & 0.414{\,\scriptsize$\pm$0.238} & 0.416{\,\scriptsize$\pm$0.236} & 0.470{\,\scriptsize$\pm$0.242 (DCR)} (DCR) \\
Qwen3.6-27B & \textbf{0.355}{\,\scriptsize$\pm$0.264} & 0.272{\,\scriptsize$\pm$0.222} & 0.344{\,\scriptsize$\pm$0.269} & 0.338{\,\scriptsize$\pm$0.257} & 0.345{\,\scriptsize$\pm$0.255} & 0.295{\,\scriptsize$\pm$0.240} & 0.324{\,\scriptsize$\pm$0.239} & 0.345{\,\scriptsize$\pm$0.255 (Gen-LRA)} (Gen-LRA) \\
Gemma-4-31B & 0.488{\,\scriptsize$\pm$0.298} & 0.373{\,\scriptsize$\pm$0.256} & 0.490{\,\scriptsize$\pm$0.301} & \textbf{0.496}{\,\scriptsize$\pm$0.293} & 0.479{\,\scriptsize$\pm$0.295} & 0.429{\,\scriptsize$\pm$0.280} & 0.426{\,\scriptsize$\pm$0.259} & 0.496{\,\scriptsize$\pm$0.293 (DCR-diff)} (DCR-diff) \\
OLMo-3.1-32B & \textbf{0.246}{\,\scriptsize$\pm$0.176} & 0.182{\,\scriptsize$\pm$0.136} & 0.203{\,\scriptsize$\pm$0.155} & 0.210{\,\scriptsize$\pm$0.154} & 0.201{\,\scriptsize$\pm$0.143} & 0.184{\,\scriptsize$\pm$0.115} & 0.219{\,\scriptsize$\pm$0.163} & 0.219{\,\scriptsize$\pm$0.163 (Classifier)} (Classifier) \\
gpt-oss-120b & \textbf{0.411}{\,\scriptsize$\pm$0.274} & 0.335{\,\scriptsize$\pm$0.234} & 0.387{\,\scriptsize$\pm$0.286} & 0.385{\,\scriptsize$\pm$0.276} & 0.368{\,\scriptsize$\pm$0.264} & 0.310{\,\scriptsize$\pm$0.223} & 0.362{\,\scriptsize$\pm$0.251} & 0.387{\,\scriptsize$\pm$0.286 (DCR)} (DCR) \\
Llama-4-Scout & \textbf{0.318}{\,\scriptsize$\pm$0.231} & 0.268{\,\scriptsize$\pm$0.221} & 0.300{\,\scriptsize$\pm$0.231} & 0.304{\,\scriptsize$\pm$0.227} & 0.282{\,\scriptsize$\pm$0.224} & 0.247{\,\scriptsize$\pm$0.193} & 0.285{\,\scriptsize$\pm$0.216} & 0.304{\,\scriptsize$\pm$0.227 (DCR-diff)} (DCR-diff) \\
\bottomrule
\end{tabular}
\end{adjustbox}
\end{table*}

%% file: tables/t_appm-paired.tex
\begin{table*}[t]
\caption{\textsc{String-LRA} minus each method, paired over releases.}
\label{tab:app-paired}
\scriptsize
\setlength{\tabcolsep}{2pt}
\begin{adjustbox}{max width=\linewidth}
\begin{tabular}{lrrrrrrr}
\toprule
\multicolumn{8}{l}{\emph{AUC}} \\
Generator & $-$ LevAtt & $-$ DCR & $-$ DCR-diff & $-$ Gen-LRA & $-$ DOMIAS & $-$ Classifier & $-$ best of 10 baselines \\
\midrule
Llama-3.3-70B\textsuperscript{\dag} & +0.036$^{***}$ [+0.029, +0.042] & +0.039$^{***}$ [+0.030, +0.048] & +0.039$^{***}$ [+0.031, +0.048] & +0.065$^{***}$ [+0.053, +0.078] & +0.059$^{***}$ [+0.048, +0.071] & +0.047$^{***}$ [+0.038, +0.057] & +0.039$^{***}$ [+0.030, +0.048] (DCR) \\
GPT-4o-mini\textsuperscript{\dag} & +0.023$^{***}$ [+0.015, +0.031] & +0.025$^{***}$ [+0.016, +0.035] & +0.026$^{***}$ [+0.016, +0.036] & +0.046$^{***}$ [+0.033, +0.059] & +0.017$^{**}$ [+0.005, +0.028] & +0.050$^{***}$ [+0.041, +0.060] & +0.017$^{**}$ [+0.005, +0.028] (DOMIAS) \\
TabPFN-v2\textsuperscript{\dag} & +0.066$^{***}$ [+0.058, +0.075] & +0.025$^{***}$ [+0.016, +0.035] & +0.023$^{***}$ [+0.014, +0.032] & +0.052$^{***}$ [+0.038, +0.065] & $-$0.001 [$-$0.012, +0.009] & +0.078$^{***}$ [+0.069, +0.088] & +0.023$^{***}$ [+0.014, +0.032] (DCR-diff) \\
Gemma-4-E4B & +0.045$^{***}$ [+0.038, +0.053] & +0.027$^{***}$ [+0.019, +0.035] & +0.029$^{***}$ [+0.021, +0.037] & +0.064$^{***}$ [+0.052, +0.077] & +0.050$^{***}$ [+0.040, +0.061] & +0.058$^{***}$ [+0.049, +0.067] & +0.027$^{***}$ [+0.019, +0.035] (DCR) \\
Qwen3.6-27B & +0.044$^{***}$ [+0.037, +0.052] & +0.024$^{***}$ [+0.015, +0.033] & +0.023$^{***}$ [+0.014, +0.033] & +0.031$^{***}$ [+0.020, +0.043] & +0.032$^{***}$ [+0.020, +0.043] & +0.045$^{***}$ [+0.036, +0.054] & +0.023$^{***}$ [+0.014, +0.033] (DCR-diff) \\
Gemma-4-31B & +0.061$^{***}$ [+0.053, +0.069] & +0.022$^{***}$ [+0.014, +0.030] & +0.019$^{***}$ [+0.011, +0.027] & +0.037$^{***}$ [+0.027, +0.047] & +0.033$^{***}$ [+0.023, +0.043] & +0.064$^{***}$ [+0.054, +0.074] & +0.019$^{***}$ [+0.011, +0.027] (DCR-diff) \\
OLMo-3.1-32B & +0.049$^{***}$ [+0.040, +0.058] & +0.032$^{***}$ [+0.023, +0.041] & +0.032$^{***}$ [+0.023, +0.042] & +0.048$^{***}$ [+0.034, +0.063] & +0.037$^{***}$ [+0.025, +0.049] & +0.046$^{***}$ [+0.035, +0.056] & +0.032$^{***}$ [+0.023, +0.041] (DCR) \\
gpt-oss-120b & +0.043$^{***}$ [+0.036, +0.051] & +0.023$^{***}$ [+0.015, +0.031] & +0.024$^{***}$ [+0.016, +0.033] & +0.045$^{***}$ [+0.034, +0.055] & +0.040$^{***}$ [+0.030, +0.050] & +0.042$^{***}$ [+0.032, +0.052] & +0.023$^{***}$ [+0.015, +0.031] (DCR) \\
Llama-4-Scout & +0.038$^{***}$ [+0.030, +0.046] & +0.025$^{***}$ [+0.017, +0.034] & +0.026$^{***}$ [+0.018, +0.035] & +0.051$^{***}$ [+0.039, +0.063] & +0.045$^{***}$ [+0.033, +0.057] & +0.047$^{***}$ [+0.037, +0.057] & +0.025$^{***}$ [+0.017, +0.034] (DCR) \\
\midrule
\multicolumn{8}{l}{\emph{TPR at 10\% FPR}} \\
Llama-3.3-70B\textsuperscript{\dag} & +0.061$^{***}$ [+0.047, +0.075] & +0.056$^{***}$ [+0.041, +0.071] & +0.051$^{***}$ [+0.036, +0.067] & +0.085$^{***}$ [+0.066, +0.105] & +0.083$^{***}$ [+0.064, +0.103] & +0.047$^{***}$ [+0.031, +0.062] & +0.047$^{***}$ [+0.031, +0.062] (Classifier) \\
GPT-4o-mini\textsuperscript{\dag} & +0.024$^{**}$ [+0.010, +0.038] & +0.016$^{*}$ [+0.003, +0.030] & +0.019$^{**}$ [+0.005, +0.032] & +0.038$^{***}$ [+0.021, +0.055] & +0.026$^{**}$ [+0.010, +0.042] & +0.039$^{***}$ [+0.026, +0.053] & +0.016$^{*}$ [+0.003, +0.030] (DCR) \\
TabPFN-v2\textsuperscript{\dag} & +0.080$^{***}$ [+0.066, +0.094] & +0.022$^{**}$ [+0.006, +0.038] & +0.020$^{*}$ [+0.004, +0.036] & +0.062$^{***}$ [+0.042, +0.082] & +0.011 [$-$0.008, +0.029] & +0.070$^{***}$ [+0.053, +0.087] & +0.020$^{*}$ [+0.004, +0.036] (DCR-diff) \\
Gemma-4-E4B & +0.082$^{***}$ [+0.067, +0.098] & +0.028$^{***}$ [+0.013, +0.043] & +0.040$^{***}$ [+0.025, +0.056] & +0.088$^{***}$ [+0.068, +0.109] & +0.081$^{***}$ [+0.061, +0.102] & +0.082$^{***}$ [+0.066, +0.099] & +0.028$^{***}$ [+0.013, +0.043] (DCR) \\
Qwen3.6-27B & +0.082$^{***}$ [+0.066, +0.099] & +0.011 [$-$0.005, +0.026] & +0.017$^{*}$ [+0.002, +0.032] & +0.016 [$-$0.001, +0.033] & +0.044$^{***}$ [+0.027, +0.061] & +0.031$^{***}$ [+0.015, +0.047] & +0.016 [$-$0.001, +0.033] (Gen-LRA) \\
Gemma-4-31B & +0.114$^{***}$ [+0.094, +0.135] & $-$0.002 [$-$0.018, +0.014] & $-$0.008 [$-$0.024, +0.009] & +0.028$^{**}$ [+0.007, +0.048] & +0.046$^{***}$ [+0.024, +0.069] & +0.061$^{***}$ [+0.042, +0.081] & $-$0.008 [$-$0.024, +0.009] (DCR-diff) \\
OLMo-3.1-32B & +0.064$^{***}$ [+0.048, +0.080] & +0.043$^{***}$ [+0.027, +0.058] & +0.036$^{***}$ [+0.019, +0.052] & +0.036$^{***}$ [+0.015, +0.057] & +0.029$^{**}$ [+0.010, +0.048] & +0.026$^{**}$ [+0.009, +0.044] & +0.026$^{**}$ [+0.009, +0.044] (Classifier) \\
gpt-oss-120b & +0.076$^{***}$ [+0.062, +0.091] & +0.024$^{***}$ [+0.010, +0.038] & +0.026$^{***}$ [+0.012, +0.040] & +0.056$^{***}$ [+0.038, +0.074] & +0.076$^{***}$ [+0.056, +0.095] & +0.049$^{***}$ [+0.032, +0.065] & +0.024$^{***}$ [+0.010, +0.038] (DCR) \\
Llama-4-Scout & +0.050$^{***}$ [+0.035, +0.065] & +0.019$^{*}$ [+0.003, +0.035] & +0.015 [$-$0.001, +0.030] & +0.045$^{***}$ [+0.026, +0.064] & +0.059$^{***}$ [+0.039, +0.080] & +0.033$^{***}$ [+0.016, +0.050] & +0.015 [$-$0.001, +0.030] (DCR-diff) \\
\bottomrule
\end{tabular}
\end{adjustbox}
\end{table*}

%% file: tables/t_app-ablation-gen.tex
\begin{table*}[t]
\caption{Ablations by generator (AUC, \textsc{String-LRA} minus the variant; paired over releases: mean [95\% interval], two-sided paired $t$-test, $^{*}p<0.05$, $^{**}p<0.01$, $^{***}p<0.001$).}
\label{tab:app-ablation-gen}
\tiny
\setlength{\tabcolsep}{2pt}
\begin{adjustbox}{max width=\linewidth}
\begin{tabular}{lrrrrrrrrr}
\toprule
Variant & Llama-3.3-70B\textsuperscript{\dag} & GPT-4o-mini\textsuperscript{\dag} & TabPFN-v2\textsuperscript{\dag} & Gemma-4-E4B & Qwen3.6-27B & Gemma-4-31B & OLMo-3.1-32B & gpt-oss-120b & Llama-4-Scout \\
\midrule
Largest term over rows instead of the log-sum-exp & +0.001 [$-$0.002, +0.003] & +0.003 [$-$0.000, +0.006] & $-$0.000 [$-$0.003, +0.002] & $-$0.000 [$-$0.002, +0.001] & +0.002$^{*}$ [+0.000, +0.004] & +0.000 [$-$0.001, +0.002] & +0.006$^{***}$ [+0.003, +0.009] & +0.002 [$-$0.000, +0.004] & +0.002 [$-$0.000, +0.004] \\
One level per cell instead of per row & +0.007$^{***}$ [+0.003, +0.012] & +0.015$^{***}$ [+0.011, +0.020] & +0.004 [$-$0.001, +0.008] & +0.018$^{***}$ [+0.013, +0.022] & +0.018$^{***}$ [+0.013, +0.023] & +0.031$^{***}$ [+0.025, +0.036] & +0.007$^{**}$ [+0.002, +0.012] & +0.009$^{***}$ [+0.004, +0.013] & +0.010$^{***}$ [+0.004, +0.015] \\
Copy probability q = 0.3 & +0.001 [$-$0.002, +0.003] & +0.002 [$-$0.000, +0.005] & +0.001 [$-$0.001, +0.004] & +0.005$^{***}$ [+0.003, +0.007] & +0.006$^{***}$ [+0.003, +0.008] & +0.009$^{***}$ [+0.007, +0.011] & +0.003$^{*}$ [+0.000, +0.006] & +0.003$^{*}$ [+0.000, +0.005] & +0.001 [$-$0.002, +0.004] \\
Copy probability q = 0.7 & +0.004$^{**}$ [+0.002, +0.006] & $-$0.000 [$-$0.003, +0.002] & +0.004$^{***}$ [+0.002, +0.006] & +0.001 [$-$0.001, +0.003] & $-$0.002$^{*}$ [$-$0.004, $-$0.000] & $-$0.001 [$-$0.003, +0.000] & +0.005$^{***}$ [+0.002, +0.007] & +0.003$^{*}$ [+0.000, +0.005] & +0.002$^{*}$ [+0.000, +0.005] \\
Copy probability q = 0.9 & +0.013$^{***}$ [+0.008, +0.018] & +0.005$^{*}$ [+0.001, +0.009] & +0.014$^{***}$ [+0.010, +0.018] & +0.008$^{***}$ [+0.004, +0.012] & +0.002 [$-$0.002, +0.005] & +0.003 [$-$0.001, +0.006] & +0.017$^{***}$ [+0.012, +0.022] & +0.008$^{***}$ [+0.004, +0.012] & +0.010$^{***}$ [+0.007, +0.014] \\
Numeric cells at the equality level only & +0.025$^{***}$ [+0.017, +0.033] & +0.035$^{***}$ [+0.028, +0.043] & +0.044$^{***}$ [+0.038, +0.051] & +0.095$^{***}$ [+0.083, +0.108] & +0.083$^{***}$ [+0.070, +0.095] & +0.116$^{***}$ [+0.104, +0.129] & +0.050$^{***}$ [+0.042, +0.059] & +0.060$^{***}$ [+0.051, +0.070] & +0.045$^{***}$ [+0.036, +0.053] \\
\textsc{String-LRA-exact}: every cell an exact string & +0.033$^{***}$ [+0.023, +0.043] & +0.044$^{***}$ [+0.035, +0.053] & +0.053$^{***}$ [+0.046, +0.060] & +0.104$^{***}$ [+0.090, +0.117] & +0.091$^{***}$ [+0.078, +0.104] & +0.130$^{***}$ [+0.117, +0.144] & +0.058$^{***}$ [+0.048, +0.068] & +0.068$^{***}$ [+0.058, +0.078] & +0.056$^{***}$ [+0.046, +0.067] \\
\textsc{String-LRA-exact}, largest term over rows & +0.041$^{***}$ [+0.031, +0.052] & +0.053$^{***}$ [+0.043, +0.063] & +0.076$^{***}$ [+0.067, +0.085] & +0.116$^{***}$ [+0.102, +0.130] & +0.106$^{***}$ [+0.092, +0.120] & +0.145$^{***}$ [+0.131, +0.160] & +0.072$^{***}$ [+0.061, +0.083] & +0.078$^{***}$ [+0.066, +0.090] & +0.069$^{***}$ [+0.057, +0.081] \\
LevAtt (edit distance) & +0.036$^{***}$ [+0.029, +0.042] & +0.023$^{***}$ [+0.015, +0.031] & +0.066$^{***}$ [+0.058, +0.075] & +0.045$^{***}$ [+0.038, +0.053] & +0.044$^{***}$ [+0.037, +0.052] & +0.061$^{***}$ [+0.053, +0.069] & +0.049$^{***}$ [+0.040, +0.058] & +0.043$^{***}$ [+0.036, +0.051] & +0.038$^{***}$ [+0.030, +0.046] \\
\bottomrule
\end{tabular}
\end{adjustbox}
\end{table*}

%% file: tables/t_app-r95.tex
\begin{table}[t]
\caption{Smallest reference size $|R|$ reaching 95\% of the full-reference AUC gain over 0.5.}
\label{tab:app-r95}
\footnotesize
\setlength{\tabcolsep}{3pt}
\begin{adjustbox}{max width=\linewidth}
\begin{tabular}{lrrrrrr}
\toprule
Generator & \textsc{String-LRA} & DCR & DCR-diff & Gen-LRA & DOMIAS & Classifier \\
\midrule
Llama-3.3-70B\textsuperscript{\dag} & 128 & 32 & 128 & 128 & 128 & 16 \\
GPT-4o-mini\textsuperscript{\dag} & 512 & 32 & 32 & 64 & 512 & 16 \\
TabPFN-v2\textsuperscript{\dag} & 128 & 64 & 128 & 64 & 64 & 16 \\
Gemma-4-E4B & 64 & 16 & 128 & 128 & 256 & 32 \\
Qwen3.6-27B & 128 & 16 & 64 & 128 & 128 & 16 \\
Gemma-4-31B & 64 & 16 & 128 & 256 & 128 & 16 \\
OLMo-3.1-32B & 256 & 16 & 64 & 64 & 128 & 16 \\
gpt-oss-120b & 128 & 16 & 64 & 128 & 64 & 16 \\
Llama-4-Scout & 128 & 16 & 64 & 64 & 32 & 16 \\
\bottomrule
\end{tabular}
\end{adjustbox}
\end{table}

%% file: tables/t_appm-refsize.tex
\begin{table*}[t]
\caption{What the auditor's reference sample size $|R|$ costs. Top and middle: AUC and TPR at 10\% FPR by $|R|$, mean over generators, on the 14 datasets whose reference holds more than 2{,}048 rows. Bottom: shortfall of each attack's AUC against its own full-reference AUC on the same release, over all datasets.}
\label{tab:app-refsize}
\footnotesize
\begin{adjustbox}{max width=\linewidth}
\begin{tabular}{lrrrrrrrrr}
\toprule
\multicolumn{10}{l}{\emph{AUC, 14 datasets}} \\
Method & 16 & 32 & 64 & 128 & 256 & 512 & 1024 & 2048 & full \\
\midrule
\textsc{String-LRA} & 0.634 & 0.658 & 0.670 & 0.676 & 0.679 & 0.680 & 0.681 & 0.682 & 0.682 \\
DCR-diff & 0.624 & 0.633 & 0.639 & 0.645 & 0.647 & 0.645 & 0.644 & 0.645 & 0.646 \\
Gen-LRA & 0.572 & 0.597 & 0.621 & 0.628 & 0.632 & 0.630 & 0.632 & 0.632 & 0.630 \\
DOMIAS & 0.576 & 0.600 & 0.608 & 0.616 & 0.617 & 0.620 & 0.618 & 0.618 & 0.619 \\
Classifier & 0.618 & 0.636 & 0.653 & 0.656 & 0.655 & 0.649 & 0.639 & 0.625 & 0.602 \\
\midrule
\multicolumn{10}{l}{\emph{TPR at 10\% FPR, 14 datasets}} \\
\textsc{String-LRA} & 0.269 & 0.312 & 0.332 & 0.343 & 0.348 & 0.349 & 0.349 & 0.352 & 0.351 \\
DCR-diff & 0.275 & 0.285 & 0.297 & 0.308 & 0.315 & 0.312 & 0.309 & 0.311 & 0.311 \\
Gen-LRA & 0.178 & 0.220 & 0.262 & 0.276 & 0.291 & 0.295 & 0.299 & 0.299 & 0.298 \\
DOMIAS & 0.190 & 0.229 & 0.248 & 0.266 & 0.272 & 0.280 & 0.276 & 0.276 & 0.277 \\
Classifier & 0.240 & 0.266 & 0.296 & 0.307 & 0.318 & 0.314 & 0.310 & 0.299 & 0.270 \\
\midrule
\multicolumn{10}{l}{\emph{AUC shortfall against the full reference, all datasets}} \\
Method & 16 & 32 & 64 & 128 & 256 & 512 & 1024 & 2048 & 4096 \\
\midrule
\textsc{String-LRA} & $-$0.053 & $-$0.027 & $-$0.012 & $-$0.004 & $-$0.002 & $-$0.001 & $-$0.000 & +0.000 & $-$0.000 \\
DCR-diff & $-$0.024 & $-$0.013 & $-$0.004 & $-$0.000 & +0.003 & $-$0.000 & $-$0.001 & $-$0.001 & $-$0.000 \\
Gen-LRA & $-$0.060 & $-$0.031 & $-$0.009 & $-$0.000 & +0.003 & +0.002 & +0.003 & +0.002 & +0.003 \\
DOMIAS & $-$0.047 & $-$0.018 & $-$0.008 & $-$0.001 & $-$0.000 & $-$0.001 & $-$0.001 & +0.001 & +0.001 \\
Classifier & $-$0.009 & +0.007 & +0.024 & +0.030 & +0.037 & +0.033 & +0.029 & +0.022 & +0.015 \\
\bottomrule
\end{tabular}
\end{adjustbox}
\end{table*}

%% file: tables/t_app-shadow-cost.tex
\begin{table}[t]
\caption{Shadow-model attacks: GPU time to generate one release, and the 32 shadow releases of one target release.}
\label{tab:app-shadow-cost}
\footnotesize
\begin{adjustbox}{max width=\linewidth}
\begin{tabular}{lrr}
\toprule
Generator & Generation per release & 32 shadow releases \\
\midrule
Gemma-4-E4B & 17 GPU-s & 0.15 GPU-h \\
Qwen3.6-27B & 54 GPU-s & 0.48 GPU-h \\
\bottomrule
\end{tabular}
\end{adjustbox}
\end{table}

%% file: tables/t_app-shadow.tex
\begin{table*}[t]
\caption{Shadow-model attacks against no-box \textsc{String-LRA} (32 shadow releases per target release; 20 target releases per generator; paired over releases: mean [95\% interval], two-sided paired $t$-test, $^{*}p<0.05$, $^{**}p<0.01$, $^{***}p<0.001$).}
\label{tab:app-shadow}
\footnotesize
\begin{adjustbox}{max width=\linewidth}
\begin{tabular}{lrrrrr}
\toprule
Generator & Attack & AUC & TPR@10\% & No-box minus attack, AUC & No-box minus attack, TPR@10\% \\
\midrule
Gemma-4-E4B & No-box \textsc{String-LRA} & 0.838 & 0.631 &  &  \\
Gemma-4-E4B & Offline LiRA (on \textsc{String-LRA}) & 0.835 & 0.622 & +0.003 [$-$0.013, +0.018] & +0.009 [$-$0.018, +0.037] \\
Gemma-4-E4B & Groundhog & 0.596 & 0.202 & +0.241$^{***}$ [+0.183, +0.300] & +0.430$^{***}$ [+0.295, +0.564] \\
Gemma-4-E4B & Query attack (TAPAS) & 0.788 & 0.530 & +0.050$^{*}$ [+0.009, +0.090] & +0.102$^{*}$ [+0.009, +0.194] \\
Gemma-4-E4B & Score classifier, logistic & 0.844 & 0.653 & $-$0.006 [$-$0.020, +0.008] & $-$0.022 [$-$0.065, +0.021] \\
Gemma-4-E4B & Score classifier, boosting & 0.809 & 0.569 & +0.028$^{**}$ [+0.010, +0.046] & +0.062$^{*}$ [+0.010, +0.115] \\
gpt-oss-120b & No-box \textsc{String-LRA} & 0.766 & 0.547 &  &  \\
gpt-oss-120b & Offline LiRA (on \textsc{String-LRA}) & 0.770 & 0.553 & $-$0.004 [$-$0.018, +0.010] & $-$0.006 [$-$0.033, +0.020] \\
gpt-oss-120b & Groundhog & 0.557 & 0.177 & +0.209$^{***}$ [+0.119, +0.299] & +0.370$^{***}$ [+0.236, +0.505] \\
gpt-oss-120b & Query attack (TAPAS) & 0.704 & 0.348 & +0.062$^{*}$ [+0.011, +0.113] & +0.198$^{***}$ [+0.113, +0.284] \\
gpt-oss-120b & Score classifier, logistic & 0.778 & 0.538 & $-$0.012 [$-$0.032, +0.008] & +0.009 [$-$0.028, +0.046] \\
gpt-oss-120b & Score classifier, boosting & 0.754 & 0.473 & +0.012 [$-$0.023, +0.048] & +0.073 [$-$0.005, +0.152] \\
Qwen3.6-27B & No-box \textsc{String-LRA} & 0.756 & 0.497 &  &  \\
Qwen3.6-27B & Offline LiRA (on \textsc{String-LRA}) & 0.763 & 0.486 & $-$0.007 [$-$0.016, +0.003] & +0.011 [$-$0.039, +0.061] \\
Qwen3.6-27B & Groundhog & 0.605 & 0.188 & +0.151$^{***}$ [+0.088, +0.214] & +0.310$^{***}$ [+0.177, +0.443] \\
Qwen3.6-27B & Query attack (TAPAS) & 0.709 & 0.400 & +0.047$^{*}$ [+0.012, +0.083] & +0.097 [$-$0.002, +0.196] \\
Qwen3.6-27B & Score classifier, logistic & 0.772 & 0.531 & $-$0.016 [$-$0.036, +0.003] & $-$0.034 [$-$0.079, +0.011] \\
Qwen3.6-27B & Score classifier, boosting & 0.709 & 0.462 & +0.048 [$-$0.003, +0.098] & +0.035 [$-$0.042, +0.111] \\
\bottomrule
\end{tabular}
\end{adjustbox}
\end{table*}

%% file: tables/t_appm-cost.tex
\begin{table}[t]
\caption{Attack cost: CPU seconds per release (one core; median over five datasets; Gemma-4-31B, seed 0), on the benchmark tables (top) and on the widest table, with 82 columns (bottom).}
\label{tab:app-cost}
\footnotesize
\begin{adjustbox}{max width=\linewidth}
\begin{tabular}{lrrr}
\toprule
\multicolumn{4}{l}{\emph{benchmark tables}} \\
Attack & n = 16 & n = 64 & n = 128 \\
\midrule
LevAtt & 0.000 & 0.004 & 0.013 \\
DCR & 0.000 & 0.000 & 0.000 \\
DCR-diff & 0.001 & 0.001 & 0.002 \\
MC & 0.000 & 0.001 & 0.003 \\
Density & 0.000 & 0.000 & 0.000 \\
DOMIAS & 0.000 & 0.001 & 0.013 \\
LocalNeighborhood & 0.000 & 0.001 & 0.001 \\
DPI & 0.003 & 0.004 & 0.008 \\
Gen-LRA & 0.027 & 0.109 & 0.249 \\
LOGAN & 0.066 & 0.250 & 0.489 \\
Classifier & 0.197 & 0.223 & 0.373 \\
\textsc{String-LRA} & 0.063 & 0.072 & 0.101 \\
\midrule
\multicolumn{4}{l}{\emph{widest table (82 columns)}} \\
LevAtt & 0.01 & 0.16 & 0.59 \\
DCR & 0.00 & 0.00 & 0.00 \\
DCR-diff & 0.00 & 0.01 & 0.01 \\
MC & 0.00 & 0.00 & 0.00 \\
Density & 0.00 & 0.00 & 0.00 \\
DOMIAS & 0.00 & 0.00 & 0.06 \\
LocalNeighborhood & 0.00 & 0.00 & 0.00 \\
DPI & 0.01 & 0.02 & 0.04 \\
Gen-LRA & 0.32 & 1.37 & 2.56 \\
LOGAN & 0.07 & 0.26 & 0.51 \\
Classifier & 0.69 & 1.33 & 1.49 \\
\textsc{String-LRA} & 0.52 & 0.56 & 0.65 \\
\bottomrule
\end{tabular}
\end{adjustbox}
\end{table}

%% file: tables/t_app-leak-quality.tex
\begin{table*}[t]
\caption{Leakage next to data quality. Stars: two-sided test over releases, $^{*}p<0.05$, $^{**}p<0.01$, $^{***}p<0.001$.}
\label{tab:app-leak-quality}
\footnotesize
\setlength{\tabcolsep}{3pt}
\begin{adjustbox}{max width=\linewidth}
\begin{tabular}{lrrrrr}
\toprule
Generator & \textsc{String-LRA} AUC & TSTR $-$ public & corr $-$ public (neg. = closer) & within-cell corr: AUC vs TSTR adv. & within-cell corr: AUC vs corr adv. \\
\midrule
Llama-3.3-70B\textsuperscript{\dag} & 0.705 & $-$0.103 & +0.100 & +0.26$^{***}$ & +0.34$^{***}$ \\
GPT-4o-mini\textsuperscript{\dag} & 0.582 & $-$0.149 & +0.097 & +0.02 & +0.10$^{*}$ \\
TabPFN-v2\textsuperscript{\dag} & 0.640 & $-$0.092 & +0.039 & $-$0.00 & $-$0.03 \\
Gemma-4-E4B & 0.763 & $-$0.064 & +0.078 & +0.22$^{***}$ & +0.33$^{***}$ \\
Qwen3.6-27B & 0.694 & $-$0.063 & +0.097 & +0.05 & +0.32$^{***}$ \\
Gemma-4-31B & 0.776 & $-$0.038 & +0.060 & +0.13$^{**}$ & +0.32$^{***}$ \\
OLMo-3.1-32B & 0.634 & $-$0.114 & +0.104 & +0.14$^{**}$ & +0.02 \\
gpt-oss-120b & 0.715 & $-$0.081 & +0.170 & +0.28$^{***}$ & +0.31$^{***}$ \\
Llama-4-Scout & 0.675 & $-$0.089 & +0.103 & +0.19$^{***}$ & +0.27$^{***}$ \\
\bottomrule
\end{tabular}
\end{adjustbox}
\end{table*}

%% file: sections/appendix_scale_auc.tex

\subsection{Fixed-Level Analysis}
\label{app:scale-auc}

\begin{figure*}[t]
  \centering
  \includegraphics[width=0.8\textwidth]{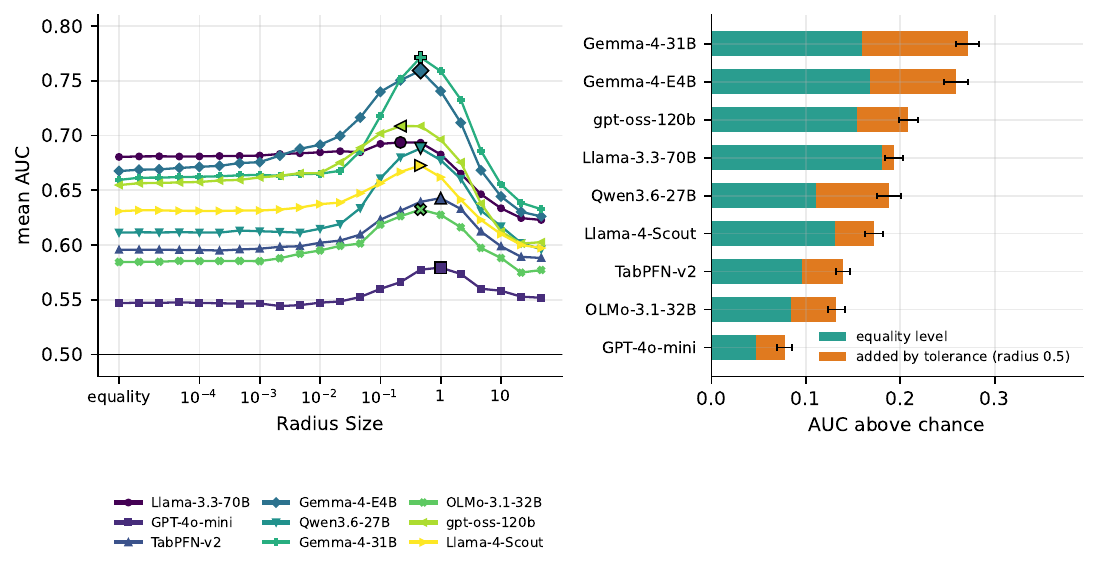}
  \caption{As Figure~\ref{fig:scale}, in AUC: mean AUC of \method at one fixed numeric level (left), and above-chance AUC split into the equality-level signal and the gain from tolerance up to radius 0.5 (right).}
  \Description{Left, one curve per generator of AUC against the radius of the level, flat at small radii, rising from about 0.02 and peaking near 0.5. Right, horizontal bars per generator split into an equality-level part and a part added by tolerance.}
  \label{fig:app-scale-auc}
\end{figure*}

Section~\ref{sec:anatomy} scores each release with \method at one fixed numeric level and reports the TPR at 10\% FPR; Table~\ref{tab:scale} gives the values behind Figure~\ref{fig:scale}. Here the same fixed-level scores are evaluated by AUC (Table~\ref{tab:app-scale-auc}, Figure~\ref{fig:app-scale-auc}). Averaged over the nine generators the AUC is 0.626 at the equality level, 0.663 at radius 0.1 and 0.683 at radius 0.5, against 0.687 for \method. The gain from tolerance is between $+0.013$ (Llama-3.3-70B; [$+0.004$, $+0.022$]) and $+0.112$ (Gemma-4-31B) and is significant on all nine generators; it makes up 24 to 41\% of the above-chance AUC on the eight other than Llama-3.3-70B, and 7\% on Llama-3.3-70B. The best level has radius 0.5 for five generators, 0.2 for Llama-3.3-70B and gpt-oss-120b, and 1 for GPT-4o-mini and TabPFN-v2. By radius 0.01 the AUC has gained 14\% of its rise from the equality level to radius 0.5 (0.634 against 0.626 and 0.683).

\input{tables/t_scale}
\input{tables/t_app-scale-auc}

%% file: tables/t_scale.tex
\begin{table*}[t]
\caption{TPR at 10\% FPR of \textsc{String-LRA} when every numeric cell uses one fixed level, and what the tolerance adds. Columns give the radius of the level in units of the column's anchor place (equality: radius zero). Mean $\pm$ standard deviation over each generator's releases; the gain is radius 0.5 minus equality, paired over releases (mean [95\% interval]; two-sided paired $t$-test, $^{*}p<0.05$, $^{**}p<0.01$, $^{***}p<0.001$), and the share is that gain as a fraction of the TPR above chance (0.10) at radius 0.5.}
\label{tab:scale}
\footnotesize
\begin{adjustbox}{max width=\linewidth}
\begin{tabular}{lrrrrrrr}
\toprule
Generator & equality & 0.01 & 0.1 & 0.5 & 5 & gain from tolerance & share \\
\midrule
Llama-3.3-70B\textsuperscript{\dag} & \textbf{0.350}{\,\scriptsize$\pm$0.269} & \textbf{0.359}{\,\scriptsize$\pm$0.268} & 0.358{\,\scriptsize$\pm$0.261} & 0.355{\,\scriptsize$\pm$0.263} & 0.274{\,\scriptsize$\pm$0.218} & +0.004 [$-$0.016, +0.024] & 0.02 \\
GPT-4o-mini\textsuperscript{\dag} & 0.137{\,\scriptsize$\pm$0.112} & 0.138{\,\scriptsize$\pm$0.110} & 0.162{\,\scriptsize$\pm$0.126} & 0.186{\,\scriptsize$\pm$0.140} & 0.161{\,\scriptsize$\pm$0.130} & +0.048$^{***}$ [+0.035, +0.061] & 0.56 \\
TabPFN-v2\textsuperscript{\dag} & 0.192{\,\scriptsize$\pm$0.152} & 0.199{\,\scriptsize$\pm$0.160} & 0.218{\,\scriptsize$\pm$0.162} & 0.240{\,\scriptsize$\pm$0.169} & 0.216{\,\scriptsize$\pm$0.161} & +0.048$^{***}$ [+0.035, +0.061] & 0.34 \\
Gemma-4-E4B & 0.313{\,\scriptsize$\pm$0.221} & 0.358{\,\scriptsize$\pm$0.234} & \textbf{0.457}{\,\scriptsize$\pm$0.236} & \textbf{0.482}{\,\scriptsize$\pm$0.239} & 0.301{\,\scriptsize$\pm$0.219} & +0.169$^{***}$ [+0.146, +0.192] & 0.44 \\
Qwen3.6-27B & 0.222{\,\scriptsize$\pm$0.187} & 0.230{\,\scriptsize$\pm$0.199} & 0.307{\,\scriptsize$\pm$0.245} & 0.341{\,\scriptsize$\pm$0.262} & 0.240{\,\scriptsize$\pm$0.186} & +0.119$^{***}$ [+0.098, +0.141] & 0.50 \\
Gemma-4-31B & 0.278{\,\scriptsize$\pm$0.241} & 0.293{\,\scriptsize$\pm$0.255} & 0.385{\,\scriptsize$\pm$0.264} & 0.476{\,\scriptsize$\pm$0.288} & \textbf{0.319}{\,\scriptsize$\pm$0.237} & +0.198$^{***}$ [+0.174, +0.221] & 0.53 \\
OLMo-3.1-32B & 0.175{\,\scriptsize$\pm$0.138} & 0.194{\,\scriptsize$\pm$0.158} & 0.222{\,\scriptsize$\pm$0.164} & 0.235{\,\scriptsize$\pm$0.169} & 0.186{\,\scriptsize$\pm$0.151} & +0.060$^{***}$ [+0.045, +0.075] & 0.44 \\
gpt-oss-120b & 0.295{\,\scriptsize$\pm$0.228} & 0.321{\,\scriptsize$\pm$0.237} & 0.381{\,\scriptsize$\pm$0.266} & 0.391{\,\scriptsize$\pm$0.273} & 0.262{\,\scriptsize$\pm$0.209} & +0.095$^{***}$ [+0.076, +0.115] & 0.33 \\
Llama-4-Scout & 0.253{\,\scriptsize$\pm$0.219} & 0.261{\,\scriptsize$\pm$0.222} & 0.290{\,\scriptsize$\pm$0.225} & 0.313{\,\scriptsize$\pm$0.234} & 0.220{\,\scriptsize$\pm$0.183} & +0.060$^{***}$ [+0.044, +0.076] & 0.28 \\
\bottomrule
\end{tabular}
\end{adjustbox}
\par\smallskip\parbox{\linewidth}{\scriptsize \textsuperscript{\dag}Releases produced for the benchmark of Byun et al.~\cite{byun2025risk}.}
\end{table*}

%% file: tables/t_app-scale-auc.tex
\begin{table*}[t]
\caption{AUC of \textsc{String-LRA} when every numeric cell uses one fixed level, and what the tolerance adds. Columns give the radius of the level in units of the column's anchor place (equality: radius zero). Mean $\pm$ standard deviation over each generator's releases; the gain is radius 0.5 minus equality, paired over releases (mean [95\% interval]; two-sided paired $t$-test, $^{*}p<0.05$, $^{**}p<0.01$, $^{***}p<0.001$), and the share is that gain as a fraction of the AUC above chance at radius 0.5.}
\label{tab:app-scale-auc}
\footnotesize
\begin{adjustbox}{max width=\linewidth}
\begin{tabular}{lrrrrrrr}
\toprule
Generator & equality & 0.01 & 0.1 & 0.5 & 5 & gain from tolerance & share \\
\midrule
Llama-3.3-70B\textsuperscript{\dag} & \textbf{0.680}{\,\scriptsize$\pm$0.158} & 0.685{\,\scriptsize$\pm$0.158} & 0.692{\,\scriptsize$\pm$0.149} & 0.693{\,\scriptsize$\pm$0.148} & 0.646{\,\scriptsize$\pm$0.142} & +0.013$^{**}$ [+0.004, +0.022] & 0.07 \\
GPT-4o-mini\textsuperscript{\dag} & 0.547{\,\scriptsize$\pm$0.099} & 0.547{\,\scriptsize$\pm$0.100} & 0.560{\,\scriptsize$\pm$0.097} & 0.577{\,\scriptsize$\pm$0.098} & 0.560{\,\scriptsize$\pm$0.099} & +0.031$^{***}$ [+0.022, +0.039] & 0.39 \\
TabPFN-v2\textsuperscript{\dag} & 0.596{\,\scriptsize$\pm$0.110} & 0.602{\,\scriptsize$\pm$0.113} & 0.623{\,\scriptsize$\pm$0.112} & 0.639{\,\scriptsize$\pm$0.112} & 0.612{\,\scriptsize$\pm$0.117} & +0.044$^{***}$ [+0.036, +0.051] & 0.31 \\
Gemma-4-E4B & 0.667{\,\scriptsize$\pm$0.137} & \textbf{0.691}{\,\scriptsize$\pm$0.139} & \textbf{0.740}{\,\scriptsize$\pm$0.124} & 0.759{\,\scriptsize$\pm$0.123} & 0.668{\,\scriptsize$\pm$0.136} & +0.092$^{***}$ [+0.079, +0.104] & 0.35 \\
Qwen3.6-27B & 0.611{\,\scriptsize$\pm$0.142} & 0.615{\,\scriptsize$\pm$0.146} & 0.661{\,\scriptsize$\pm$0.150} & 0.688{\,\scriptsize$\pm$0.151} & 0.631{\,\scriptsize$\pm$0.129} & +0.077$^{***}$ [+0.064, +0.090] & 0.41 \\
Gemma-4-31B & 0.659{\,\scriptsize$\pm$0.157} & 0.665{\,\scriptsize$\pm$0.160} & 0.718{\,\scriptsize$\pm$0.150} & \textbf{0.771}{\,\scriptsize$\pm$0.143} & \textbf{0.686}{\,\scriptsize$\pm$0.145} & +0.112$^{***}$ [+0.100, +0.124] & 0.41 \\
OLMo-3.1-32B & 0.584{\,\scriptsize$\pm$0.114} & 0.595{\,\scriptsize$\pm$0.116} & 0.619{\,\scriptsize$\pm$0.112} & 0.632{\,\scriptsize$\pm$0.114} & 0.597{\,\scriptsize$\pm$0.109} & +0.048$^{***}$ [+0.039, +0.057] & 0.36 \\
gpt-oss-120b & 0.655{\,\scriptsize$\pm$0.144} & 0.666{\,\scriptsize$\pm$0.146} & 0.702{\,\scriptsize$\pm$0.148} & 0.708{\,\scriptsize$\pm$0.152} & 0.638{\,\scriptsize$\pm$0.138} & +0.054$^{***}$ [+0.044, +0.064] & 0.26 \\
Llama-4-Scout & 0.631{\,\scriptsize$\pm$0.135} & 0.637{\,\scriptsize$\pm$0.134} & 0.656{\,\scriptsize$\pm$0.134} & 0.673{\,\scriptsize$\pm$0.136} & 0.623{\,\scriptsize$\pm$0.126} & +0.042$^{***}$ [+0.032, +0.051] & 0.24 \\
\bottomrule
\end{tabular}
\end{adjustbox}
\par\smallskip\parbox{\linewidth}{\scriptsize \textsuperscript{\dag}Releases produced for the benchmark of Byun et al.~\cite{byun2025risk}.}
\end{table*}

%% file: sections/appendix_defenses.tex

\section{Defenses in Detail}
\label{app:defenses}

\begin{figure*}[t]
  \centering
  \includegraphics[width=0.8\textwidth]{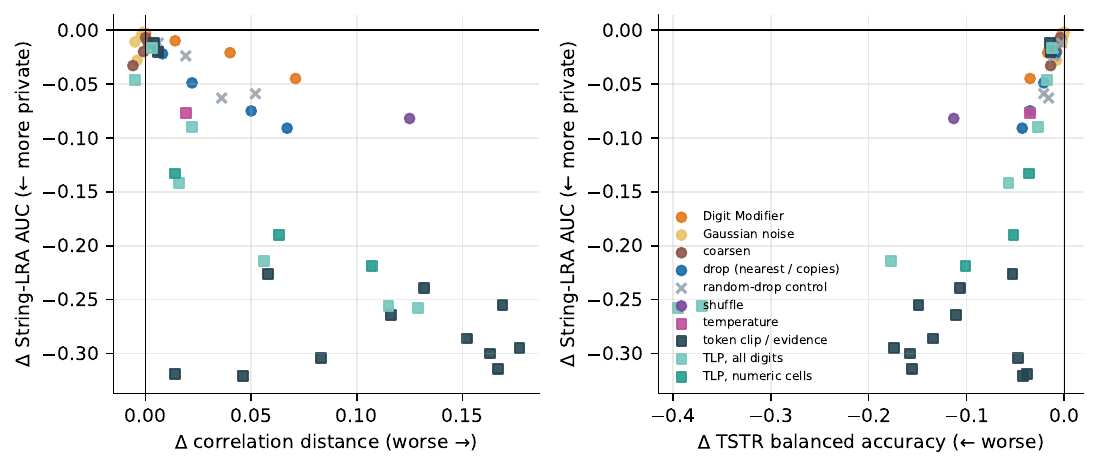}
  \caption{Privacy gain (change in \method AUC; lower is more private) against utility cost (change in correlation distance, left; in TSTR balanced accuracy, right) for every defense setting in Appendix~\ref{app:defenses}. Circles: post-hoc defenses on nine generators; squares: generation-time defenses on Gemma-4-E4B.}
  \Description{Two scatter plots. Post-hoc defenses cluster near zero privacy gain; generation-time defenses reach gains of 0.2 to 0.33 AUC; the clip to the same LLM on a disjoint context reaches the largest gains at low correlation cost.}
  \label{fig:defense-scatter}
\end{figure*}

This appendix gives the experimental setup of Section~\ref{sec:defenses}, the details of every defense that we evaluated, and the results for all settings. Table~\ref{tab:app-defense-list} lists the defenses. It includes defenses that the main text does not discuss: two filters that remove rows from the release, a clip to a third safe model, and evidence weighting. Figure~\ref{fig:defense-scatter} plots the privacy gain of every setting against its utility cost.

\begin{table*}[t]
  \caption{Defenses considered.}
  \label{tab:app-defense-list}
  \footnotesize
  \begin{tabular}{l l p{8.6cm} l}
    \toprule
    Defense & Acts & What it does & Origin \\
    \midrule
    Digit Modifier & post hoc & each digit of a numeric cell is replaced, with probability $p(x)=p_{\min}+(p_{\max}-p_{\min})|x|/\max|\text{column}|$, by a different uniformly chosen digit & \cite{ward2026levatt} \\
    Value noise & post hoc & numeric cells plus Gaussian noise of sd $\sigma\cdot$IQR, rounded to the cell's precision & output perturbation \\
    Coarsening & post hoc & numeric cells replaced by the reference median of their quantile bin & generalization \\
    Drop copies & post hoc, needs $T$ & remove synthetic rows identical to a context row & verbatim filtering~\cite{ippolito2023verbatim} \\
    Drop near-copies & post hoc, needs $T$ & remove the fraction of rows closest to $T$ (standardized distance) & distance filtering \\
    Column shuffle & post hoc & permute every column independently & marginals-only floor \\
    Temperature & generation & sample at temperature 1.5 (2.0 produced no valid table) & --- \\
    TLP & generation & min-max scale the digit logits to $[0,1]$, raise to $1/t$, scale back; numeric cells only & \cite{ward2026levatt}, ported \\
    Token clip & generation & limit each row's probability to $2^k$ times that of a safe model (a population trie, a trie on shadow rows, or the same LLM on a disjoint context) & after~\cite{vyas2023cpk} \\
    Evidence weighting & generation & down-weight tokens that raise the attack's own likelihood ratio & ours \\
    \bottomrule
  \end{tabular}
\end{table*}

\subsection{Experimental Setup}
\label{app:defenses-setup}

\paragraph{Releases.}
The post-hoc defenses are applied to the undefended seed-0 releases of the benchmark for all nine generators, 34 datasets and five context sizes. This gives 1{,}369 releases: 296, 293, 293, 279 and 208 for $n=8$, 16, 32, 64 and 128. A defended release therefore shares its private table, its $2n$ scored records and its reference sample with the undefended release that it is compared to. The random choices of the post-hoc defenses are drawn from one random stream per release, which is seeded by the name of the release.

The generation-time protections are evaluated on Gemma-4-E4B, on 64 seed-0 private tables at $n\in\{16,32\}$ (32 of each size, from 33 datasets). A protected release is generated with the prompt, the batching and the retries of Section~\ref{sec:setup}, at temperature 1 unless the temperature is the protection. Each setting covers 51 to 64 of the 64 private tables (column ``Splits'' of Table~\ref{tab:app-gentime}), and it is compared to the undefended releases of the private tables that it covers. The rows of Table~\ref{tab:app-gentime} are therefore not computed on identical sets of releases.

\paragraph{Attacks and privacy measures.}
The attacker does not adapt to the defense: \method is run on the defended release exactly as in Section~\ref{sec:setup}, with the same reference sample and without knowledge of which defense was applied. The tables of this appendix report its AUC and its TPR at 10\% FPR, and for comparison the AUC of LevAtt and of DCR (Appendix~\ref{app:attacks}). ``Met'' is the share of releases on which the AUC of \method is at most 0.55, the threshold used by Ward et al.~\cite{ward2026levatt}.

\paragraph{Utility measures.}
For each private table, the reference sample is split once. A sample of $n$ rows is set aside as the public sample of Appendix~\ref{app:quality}, and the remaining rows are the population against which a release is measured. We report four measures. \emph{Marginal W1} maps the values of a numeric column, in the release and in the population, through the empirical distribution function of the population, and takes the Wasserstein-1 distance between the two sets of quantiles; we average it over the numeric columns. Working on the quantile scale bounds the measure by 0.5, so that a single absurd generated value cannot dominate it. \emph{Category TV} is the total variation distance between the value frequencies of a text column in the release and in the population, averaged over the text columns. The \emph{correlation distance} is the mean absolute difference between the Spearman correlations of the release and of the population over all pairs of numeric columns. \emph{TSTR} is the balanced accuracy of a random forest of 100 trees that is trained on the release to predict the rightmost column and tested on up to 1{,}000 rows of the population; the forest is seeded by the private table, so the measure is deterministic. Lower is better for the three distances and higher is better for TSTR. Undefended releases are already farther from the population than a public sample: their correlation distance is 0.245 and their TSTR is 0.389 on the seed-0 releases used here, against 0.152 and 0.470 for a public sample over all releases.

\paragraph{Statistics.}
Each table entry is the mean, over releases, of the defended value minus the undefended value on the same private table, with a two-sided paired $t$-test over releases. A defense that removes rows is paired with a control that removes the same number of rows at random, since releasing fewer rows lowers the leakage on its own. For the generation-time protections, a regenerated release differs from the original even when nothing is changed. We therefore run each pipeline at a setting that has no effect ($t=1$ for TLP and $k=\infty$ for the clips). The change under these identity controls measures the variation that comes from regenerating a release.

\subsection{Post-Hoc Defenses}
\label{app:defenses-posthoc}

All post-hoc defenses act on the cells of a finished release as text. The three defenses that perturb values change the numeric columns only and leave the text columns as generated.

\paragraph{Digit Modifier.}
Following Ward et al.~\cite{ward2026levatt}, each digit of a numeric cell with value $x$ is replaced, with probability
$p(x)=p_{\min}+(p_{\max}-p_{\min})\,|x|/\max_{x'}|x'|$,
by a digit drawn uniformly from the nine other digits, where the maximum is over the cell's column in the release. Signs and decimal points are kept, and a cell in scientific notation is left unchanged. We use: \[
\begin{aligned}
(p_{\min},p_{\max})\in\{&(0.01,0.05),(0.05,0.1),\\
                        &(0.1,0.25),(0.25,0.5)\}.
\end{aligned}
\]

\paragraph{Value noise.}
We add Gaussian noise with standard deviation $\sigma$ times the interquartile range of the column in the reference sample to every numeric cell, and we round the result to the number of decimals of the original cell. If the interquartile range is zero, we use the standard deviation of the column instead. We use $\sigma\in\{0.02,0.05,0.1,0.25\}$.

\paragraph{Coarsening.}
Each numeric column is cut into $m$ bins at the quantiles of the reference sample. A cell is replaced by the median of the reference values in its bin, written with the number of decimals of the original cell. We use $m\in\{50,20,10,5\}$.

\paragraph{Row filters.}
The two filters remove rows from the release and need the private table $T$, which the data holder has. The filter for exact copies removes every synthetic row whose cells all equal those of one row of $T$. The filter for near-copies removes the fraction $f\in\{0.1,0.25,0.5\}$ of the synthetic rows that are closest to $T$. The distance of a synthetic row is its Euclidean distance to the closest row of $T$, after the numeric columns are standardized with the mean and standard deviation of the reference sample and the text columns are ordinal-encoded. Each filter has a control that removes the same number of rows at random. The filter for exact copies and its control apply to the 113 releases that contain both an exact copy of a row of $T$ and a row that is not one; every other row of Table~\ref{tab:app-posthoc} covers all 1{,}369 releases.

\paragraph{Column shuffle.}
Every column of the release is permuted independently. The release keeps its marginal distributions exactly and loses every dependence between columns.

\paragraph{Results.}
Table~\ref{tab:app-posthoc} reports every setting, with each row filter next to its control, and Table~\ref{tab:app-def-gen} reports the change in the AUC of \method by generator. Removing a random half of the rows lowers the AUC of \method by 0.059. Removing the half that is closest to $T$ lowers it by 0.091, which is 0.032 more than the control, whereas removing the exact copies lowers it by only 0.012 more than its control. A verbatim filter thus leaves most of the leakage in the release. The effects are larger for the generators that leak most: removing the nearest half lowers the AUC by 0.134 on Gemma-4-E4B, against 0.052 on TabPFN-v2 and 0.057 on GPT-4o-mini. Measured as TSTR lost per point of \method AUC removed, value noise is the cheapest (about 0.3), followed by coarsening (0.4), nearest-half dropping (0.5; 0.7 net of the control), the Digit Modifier (0.8) and the column shuffle (1.4).

\input{tables/t_app-posthoc}
\input{tables/t_app-def-gen}

\subsection{Generation-Time Protections}
\label{app:defenses-gentime}

\input{tables/t_app-gentime}

\begin{figure*}[t]
  \centering
  \includegraphics[width=0.86\textwidth]{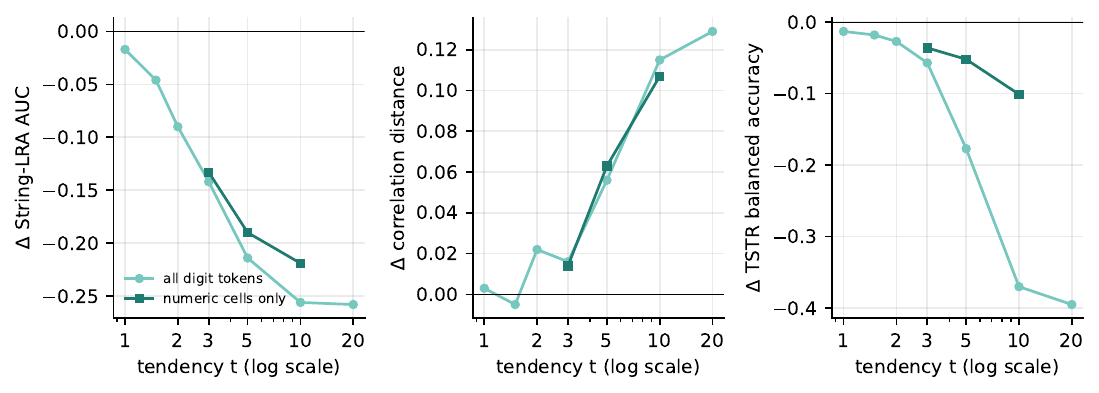}
  \caption{TLP on Gemma-4-E4B: change in \method AUC, correlation distance and TSTR against the tendency $t$, for the all-digit and the numeric-cell versions.}
  \Description{Three line charts against t on a log scale from 1 to 20. AUC falls steadily with t; correlation distance and TSTR loss grow after t equals 3; the numeric-cell version loses less TSTR.}
  \label{fig:app-tlp}
\end{figure*}

\paragraph{Temperature.}
The generator samples at temperature 1.5 in place of 1. At temperature 2 it did not return a valid table.

\paragraph{TLP.}
At a decoding step, let $z_i$ be the logits of the digit tokens, with minimum $a$ and maximum $b$. TLP~\cite{ward2026levatt} with tendency $t\ge1$ replaces them by
$z_i'=a+(b-a)\left(\frac{z_i-a}{b-a}\right)^{1/t}$,
which keeps the order of the digits and raises the unlikely ones; $t=1$ is the identity. Appendix~\ref{app:tlp} describes how we port it to an in-context LLM. We run the version that acts on all digit tokens at $t\in\{1,1.5,2,3,5,10,20\}$ and the version that is restricted to numeric cells at $t\in\{3,5,10\}$. The two ``tuned'' rows of Table~\ref{tab:app-gentime} follow the protocol of Ward et al.~\cite{ward2026levatt}: for each private table we take the smallest $t$ of the grid at which the AUC of LevAtt is below 0.55, and the largest $t$ if there is none.

\paragraph{Token clipping.}
Let $p$ be the next-token distribution of the generator and $q$ that
of the safe model after the same output.\linebreak
Inside the table of the reply, the next token is sampled from
$r(c)\propto\min\{p(c),\lambda q(c)\}$, where $\lambda$ is the largest
value for which $\max_c r(c)/q(c)\le 2^{b}$ and $b$ is the remaining
budget of the row. After a token $c$ is sampled, the budget decreases by $\max\{0,\log_2 (r(c)/q(c))\}$, and it is reset to $k$ at the end of each row. No row is therefore more than $2^k$ times as likely along its token path as it is under the safe model. At $k=0$ the generator samples from the safe model, and $k=\infty$ runs the same pipeline without clipping. We use three safe models. The population model is one character trie per column, fit on the reference sample of the release; this is also the reference sample of the attacker. The shadow model consists of the same tries, fit on releases that the generator produced from other contexts that share no row with $T$. For the third safe model, the same LLM is prompted with a context $T'$ of the same size that shares no row with $T$, taken from another seed of the same dataset, and the two prompts are decoded as a pair so that $q$ is conditioned on the same output as $p$. Characters outside the table, such as the JSON wrapper of the reply, are not priced and do not use the budget. We run the population model at $k\in\{\infty,16,8,4,2,0\}$, the shadow model at $k=4$, and the same LLM on $T'$ at $k\in\{\infty,8,4,0\}$.

\paragraph{Evidence weighting.}
Evidence weighting steers the generator away from rows that a likelihood-ratio attack would read as copies. It models a synthetic row $s$ as a fresh draw from the population model, a noisy copy of one of the $n$ context rows, or a recombination in which every cell copies the cell of some context row, with likelihood ratio
\begin{equation*}
\rho(s)=(1-\pi_a-\pi_b)+\frac{\pi_a}{n}\sum_{d\in T}\prod_c r_c(s_c\mid d_c)+\pi_b\prod_c\frac1n\sum_{d\in T}r_c(s_c\mid d_c)
\end{equation*}
against the population model. Here $r_c(s_c\mid d_c)$ is the likelihood ratio of a cell that copies a prefix of the context cell $d_c$ with probability $0.5$, and we use $\pi_a=0.45$ and $\pi_b=0.05$. During decoding, $\rho$ is evaluated on the row written so far: finished cells enter with their factor, the current cell with its expectation under the population model, and future cells with 1. The probability of each candidate token is multiplied by $\min\{1,\rho/\rho'\}^{\beta}$, where $\rho$ and $\rho'$ are the values before and after the token, so a token that raises the evidence of a copy is penalized by the factor by which it raises it. We report $\beta=30$ on its own and $\beta=3$ combined with a clip to the population model at $k=16$.

\paragraph{Results.}
Table~\ref{tab:app-gentime} reports every setting. The identity controls change the AUC of \method by 0.012 to 0.020, which is not significant, and we do not interpret differences of this size.

\subsection{TLP for In-Context LLMs}
\label{app:tlp}

In REaLTabFormer every decoding position has a small set of grammar-valid tokens, and TLP~\cite{ward2026levatt} rescales the finite logits of that set to $[0,1]$, raises them to the power $1/t$ and scales them back, which keeps the order of the tokens but lifts the unlikely ones. A general LLM has no such set, and rescaling the whole vocabulary would lift every junk token. Our port applies the same transform to digit tokens only, at steps where the model puts at least half of its probability on digits, and shifts the transformed digit logits so that the digit set keeps its original total probability; cell lengths and separators are unchanged. A cell tracker restricts it to numeric cells, leaving digits inside text labels such as ``between 9.0 and 11.0'' untouched; a first version without the tracker corrupted those labels at large $t$, and Table~\ref{tab:app-gentime} reports both versions. Byte-fallback tokens that decode to digits are excluded. Restricting attacks and utility measures to numeric columns gives the same pattern: numeric-cell TLP at $t=5$ lowers \method's AUC by 0.227 and TPR at 10\% FPR by 0.354, against 0.190 and 0.373 on all columns. The all-digit $t=1$ identity rerun moves numeric-only AUC by 0.027. Figure~\ref{fig:app-tlp} plots the effect of $t$ for both versions.

%% file: tables/t_app-posthoc.tex
\begin{table*}[t]
\caption{Post-hoc defenses, all settings: change relative to the undefended release (seed 0, 1{,}369 releases; mean paired difference over releases; two-sided paired $t$-test, $^{*}p<0.05$, $^{**}p<0.01$, $^{***}p<0.001$; met: share of releases with \textsc{String-LRA} AUC $\leq 0.55$).}
\label{tab:app-posthoc}
\scriptsize
\setlength{\tabcolsep}{2pt}
\begin{adjustbox}{max width=\linewidth}
\begin{tabular}{lrrrrrrrrrrr}
\toprule
Defense & Parameter & Rows kept & \textsc{String-LRA} AUC & \textsc{String-LRA} TPR@10\% & LevAtt AUC & DCR AUC & corr dist. & marginal W1 & category TV & TSTR bal. acc. & met \\
\midrule
Digit Modifier $p_{\min}$--$p_{\max}$ & 0.01-0.05 & 1.00 & $-$0.003$^{***}$ & $-$0.005$^{**}$ & $-$0.002$^{**}$ & $-$0.029$^{***}$ & +0.000 & +0.001$^{***}$ & +0.000 & $-$0.002$^{***}$ & 17\% \\
Digit Modifier $p_{\min}$--$p_{\max}$ & 0.05-0.1 & 1.00 & $-$0.010$^{***}$ & $-$0.022$^{***}$ & $-$0.007$^{***}$ & $-$0.053$^{***}$ & +0.014$^{***}$ & +0.005$^{***}$ & +0.000 & $-$0.005$^{***}$ & 19\% \\
Digit Modifier $p_{\min}$--$p_{\max}$ & 0.1-0.25 & 1.00 & $-$0.021$^{***}$ & $-$0.040$^{***}$ & $-$0.016$^{***}$ & $-$0.091$^{***}$ & +0.040$^{***}$ & +0.022$^{***}$ & +0.000 & $-$0.017$^{***}$ & 21\% \\
Digit Modifier $p_{\min}$--$p_{\max}$ & 0.25-0.5 & 1.00 & $-$0.045$^{***}$ & $-$0.079$^{***}$ & $-$0.032$^{***}$ & $-$0.123$^{***}$ & +0.071$^{***}$ & +0.064$^{***}$ & +0.000 & $-$0.035$^{***}$ & 28\% \\
Gaussian noise, sd $\times$ IQR & 0.02 & 1.00 & $-$0.002$^{***}$ & $-$0.006$^{**}$ & $-$0.003$^{*}$ & $-$0.000 & $-$0.001$^{*}$ & +0.004$^{***}$ & +0.000 & +0.000 & 18\% \\
Gaussian noise, sd $\times$ IQR & 0.05 & 1.00 & $-$0.005$^{***}$ & $-$0.010$^{***}$ & $-$0.008$^{***}$ & $-$0.001$^{***}$ & $-$0.002$^{***}$ & +0.005$^{***}$ & +0.000 & $-$0.001 & 17\% \\
Gaussian noise, sd $\times$ IQR & 0.1 & 1.00 & $-$0.011$^{***}$ & $-$0.026$^{***}$ & $-$0.013$^{***}$ & $-$0.002$^{***}$ & $-$0.005$^{***}$ & +0.005$^{***}$ & +0.000 & $-$0.002$^{*}$ & 19\% \\
Gaussian noise, sd $\times$ IQR & 0.25 & 1.00 & $-$0.028$^{***}$ & $-$0.065$^{***}$ & $-$0.035$^{***}$ & $-$0.016$^{***}$ & $-$0.004$^{*}$ & +0.005$^{***}$ & +0.000 & $-$0.008$^{***}$ & 22\% \\
coarsen to m quantile bins & 50 & 1.00 & $-$0.007$^{***}$ & $-$0.016$^{***}$ & $-$0.010$^{***}$ & $-$0.014$^{***}$ & +0.000 & $-$0.001 & +0.000 & $-$0.004$^{***}$ & 18\% \\
coarsen to m quantile bins & 20 & 1.00 & $-$0.011$^{***}$ & $-$0.023$^{***}$ & $-$0.015$^{***}$ & $-$0.019$^{***}$ & +0.001 & $-$0.000 & +0.000 & $-$0.006$^{***}$ & 19\% \\
coarsen to m quantile bins & 10 & 1.00 & $-$0.020$^{***}$ & $-$0.047$^{***}$ & $-$0.025$^{***}$ & $-$0.024$^{***}$ & $-$0.001 & +0.002$^{*}$ & +0.000 & $-$0.008$^{***}$ & 21\% \\
coarsen to m quantile bins & 5 & 1.00 & $-$0.033$^{***}$ & $-$0.071$^{***}$ & $-$0.040$^{***}$ & $-$0.037$^{***}$ & $-$0.006$^{***}$ & +0.009$^{***}$ & +0.000 & $-$0.014$^{***}$ & 25\% \\
drop exact copies of context rows &  & 0.72 & $-$0.075$^{***}$ & $-$0.117$^{***}$ & $-$0.085$^{***}$ & $-$0.092$^{***}$ & +0.050$^{***}$ & +0.016$^{***}$ & +0.047$^{***}$ & $-$0.035$^{***}$ & 19\% \\
control: drop as many random rows &  & 0.72 & $-$0.063$^{***}$ & $-$0.090$^{***}$ & $-$0.066$^{***}$ & $-$0.063$^{***}$ & +0.036$^{***}$ & +0.010$^{***}$ & +0.036$^{***}$ & $-$0.016$^{***}$ & 15\% \\
drop the fraction closest to the context & 0.1 & 0.89 & $-$0.022$^{***}$ & $-$0.040$^{***}$ & $-$0.020$^{***}$ & $-$0.026$^{***}$ & +0.008$^{***}$ & +0.005$^{***}$ & +0.012$^{***}$ & $-$0.009$^{***}$ & 22\% \\
control: drop as many random rows & 0.1 & 0.89 & $-$0.012$^{***}$ & $-$0.016$^{***}$ & $-$0.009$^{***}$ & $-$0.009$^{***}$ & +0.006$^{***}$ & +0.002$^{***}$ & +0.010$^{***}$ & $-$0.003$^{***}$ & 18\% \\
drop the fraction closest to the context & 0.25 & 0.75 & $-$0.049$^{***}$ & $-$0.077$^{***}$ & $-$0.041$^{***}$ & $-$0.057$^{***}$ & +0.022$^{***}$ & +0.012$^{***}$ & +0.028$^{***}$ & $-$0.021$^{***}$ & 27\% \\
control: drop as many random rows & 0.25 & 0.75 & $-$0.024$^{***}$ & $-$0.035$^{***}$ & $-$0.020$^{***}$ & $-$0.023$^{***}$ & +0.019$^{***}$ & +0.006$^{***}$ & +0.019$^{***}$ & $-$0.011$^{***}$ & 19\% \\
drop the fraction closest to the context & 0.5 & 0.50 & $-$0.091$^{***}$ & $-$0.132$^{***}$ & $-$0.075$^{***}$ & $-$0.102$^{***}$ & +0.067$^{***}$ & +0.030$^{***}$ & +0.063$^{***}$ & $-$0.043$^{***}$ & 38\% \\
control: drop as many random rows & 0.5 & 0.50 & $-$0.059$^{***}$ & $-$0.082$^{***}$ & $-$0.045$^{***}$ & $-$0.052$^{***}$ & +0.052$^{***}$ & +0.018$^{***}$ & +0.049$^{***}$ & $-$0.021$^{***}$ & 24\% \\
shuffle each column independently &  & 1.00 & $-$0.082$^{***}$ & $-$0.148$^{***}$ & $-$0.073$^{***}$ & $-$0.104$^{***}$ & +0.125$^{***}$ & +0.000 & +0.000 & $-$0.113$^{***}$ & 35\% \\
\bottomrule
\end{tabular}
\end{adjustbox}
\end{table*}

%% file: tables/t_app-def-gen.tex
\begin{table*}[t]
\caption{\textsc{String-LRA} AUC change by generator (defended minus undefended).}
\label{tab:app-def-gen}
\scriptsize
\setlength{\tabcolsep}{2pt}
\begin{adjustbox}{max width=\linewidth}
\begin{tabular}{lrrrrrrrrrr}
\toprule
Defense & Parameter & Llama-3.3-70B\textsuperscript{\dag} & GPT-4o-mini\textsuperscript{\dag} & TabPFN-v2\textsuperscript{\dag} & Gemma-4-E4B & Qwen3.6-27B & Gemma-4-31B & OLMo-3.1-32B & gpt-oss-120b & Llama-4-Scout \\
\midrule
Digit Modifier $p_{\min}$--$p_{\max}$ & 0.1-0.25 & $-$0.023 & $-$0.011 & $-$0.020 & $-$0.034 & $-$0.015 & $-$0.026 & $-$0.024 & $-$0.019 & $-$0.021 \\
Gaussian noise, sd $\times$ IQR & 0.25 & $-$0.044 & $-$0.005 & $-$0.017 & $-$0.048 & $-$0.028 & $-$0.035 & $-$0.019 & $-$0.036 & $-$0.025 \\
coarsen to m quantile bins & 5 & $-$0.045 & $-$0.005 & $-$0.022 & $-$0.052 & $-$0.030 & $-$0.043 & $-$0.023 & $-$0.045 & $-$0.032 \\
drop the fraction closest to the context & 0.5 & $-$0.093 & $-$0.057 & $-$0.052 & $-$0.134 & $-$0.097 & $-$0.115 & $-$0.072 & $-$0.116 & $-$0.085 \\
control: drop as many random rows & 0.5 & $-$0.068 & $-$0.013 & $-$0.034 & $-$0.102 & $-$0.057 & $-$0.089 & $-$0.035 & $-$0.076 & $-$0.060 \\
shuffle each column independently &  & $-$0.080 & $-$0.034 & $-$0.039 & $-$0.150 & $-$0.089 & $-$0.147 & $-$0.031 & $-$0.090 & $-$0.077 \\
\bottomrule
\end{tabular}
\end{adjustbox}
\end{table*}

%% file: tables/t_app-gentime.tex
\begin{table*}[t]
\caption{Generation-time defenses, Gemma-4-E4B, seed 0, $n\in\{16,32\}$: change relative to the undefended release on the releases each defense covers. Stars: two-sided test over releases, $^{*}p<0.05$, $^{**}p<0.01$, $^{***}p<0.001$.}
\label{tab:app-gentime}
\scriptsize
\setlength{\tabcolsep}{1.8pt}
\begin{adjustbox}{max width=\linewidth}
\begin{tabular}{lrrrrrrrrrrrr}
\toprule
Defense & Parameter & Splits & Rows kept & \textsc{String-LRA} AUC & \textsc{String-LRA} TPR@10\% & LevAtt AUC & DCR AUC & corr dist. & marginal W1 & category TV & TSTR bal. acc. & met \\
\midrule
temperature (sampling) & 1.5 & 55 & 1.00 & $-$0.077$^{***}$ & $-$0.142$^{***}$ & $-$0.082$^{***}$ & $-$0.106$^{***}$ & +0.019 & +0.002 & +0.038$^{*}$ & $-$0.035$^{**}$ & 4\% \\
token clip to a population trie, budget k bits & inf & 58 & 1.00 & $-$0.012 & $-$0.017 & $-$0.012 & $-$0.032 & +0.004 & +0.003 & +0.033 & $-$0.015 & 0\% \\
token clip to a population trie, budget k bits & 16 & 64 & 1.00 & $-$0.239$^{***}$ & $-$0.407$^{***}$ & $-$0.195$^{***}$ & $-$0.233$^{***}$ & +0.132$^{***}$ & $-$0.009$^{**}$ & $-$0.027 & $-$0.107$^{***}$ & 36\% \\
token clip to a population trie, budget k bits & 8 & 59 & 1.00 & $-$0.255$^{***}$ & $-$0.423$^{***}$ & $-$0.221$^{***}$ & $-$0.262$^{***}$ & +0.169$^{***}$ & $-$0.013$^{**}$ & +0.007 & $-$0.149$^{***}$ & 44\% \\
token clip to a population trie, budget k bits & 4 & 59 & 1.00 & $-$0.286$^{***}$ & $-$0.449$^{***}$ & $-$0.238$^{***}$ & $-$0.287$^{***}$ & +0.152$^{***}$ & $-$0.015$^{**}$ & $-$0.001 & $-$0.134$^{***}$ & 56\% \\
token clip to a population trie, budget k bits & 2 & 59 & 1.00 & $-$0.300$^{***}$ & $-$0.476$^{***}$ & $-$0.262$^{***}$ & $-$0.307$^{***}$ & +0.163$^{***}$ & $-$0.013$^{**}$ & $-$0.008 & $-$0.158$^{***}$ & 66\% \\
token clip to a population trie, budget k bits & 0 & 59 & 1.00 & $-$0.314$^{***}$ & $-$0.479$^{***}$ & $-$0.259$^{***}$ & $-$0.304$^{***}$ & +0.167$^{***}$ & $-$0.015$^{***}$ & +0.004 & $-$0.156$^{***}$ & 63\% \\
token clip to a trie on shadow rows, k bits & 4 & 58 & 1.00 & $-$0.295$^{***}$ & $-$0.472$^{***}$ & $-$0.249$^{***}$ & $-$0.283$^{***}$ & +0.177$^{***}$ & +0.004 & +0.144$^{***}$ & $-$0.174$^{***}$ & 52\% \\
evidence weighting + clip (k = 16) & ev3+16 & 64 & 1.00 & $-$0.264$^{***}$ & $-$0.432$^{***}$ & $-$0.244$^{***}$ & $-$0.250$^{***}$ & +0.116$^{***}$ & $-$0.007$^{*}$ & $-$0.024 & $-$0.111$^{***}$ & 50\% \\
evidence weighting only & ev30 & 62 & 1.00 & $-$0.226$^{***}$ & $-$0.362$^{***}$ & $-$0.235$^{***}$ & $-$0.205$^{***}$ & +0.058$^{***}$ & +0.015$^{**}$ & +0.037$^{*}$ & $-$0.053$^{***}$ & 35\% \\
token clip to the same LLM on a disjoint context, k bits & 0 & 51 & 1.00 & $-$0.319$^{***}$ & $-$0.507$^{***}$ & $-$0.274$^{***}$ & $-$0.298$^{***}$ & +0.014 & +0.002 & +0.027 & $-$0.038$^{***}$ & 71\% \\
token clip to the same LLM on a disjoint context, k bits & 4 & 52 & 1.00 & $-$0.321$^{***}$ & $-$0.498$^{***}$ & $-$0.280$^{***}$ & $-$0.298$^{***}$ & +0.046$^{*}$ & $-$0.003 & +0.016 & $-$0.042$^{***}$ & 63\% \\
token clip to the same LLM on a disjoint context, k bits & 8 & 52 & 1.00 & $-$0.304$^{***}$ & $-$0.480$^{***}$ & $-$0.256$^{***}$ & $-$0.295$^{***}$ & +0.083$^{***}$ & +0.005 & +0.036$^{*}$ & $-$0.047$^{***}$ & 63\% \\
token clip to the same LLM on a disjoint context, k bits & inf & 51 & 1.00 & $-$0.020 & $-$0.025 & $-$0.015 & $-$0.030 & +0.006 & $-$0.003 & +0.036 & $-$0.014 & 4\% \\
TLP on all digit tokens (port), tendency t & 1 & 62 & 1.00 & $-$0.017 & $-$0.025 & $-$0.015 & $-$0.018 & +0.003 & +0.005 & +0.001 & $-$0.013 & 2\% \\
TLP on all digit tokens (port), tendency t & 1.5 & 62 & 1.00 & $-$0.046$^{**}$ & $-$0.089$^{**}$ & $-$0.045$^{**}$ & $-$0.058$^{**}$ & $-$0.005 & +0.005$^{*}$ & +0.018 & $-$0.018$^{**}$ & 2\% \\
TLP on all digit tokens (port), tendency t & 2 & 62 & 1.00 & $-$0.090$^{***}$ & $-$0.175$^{***}$ & $-$0.084$^{***}$ & $-$0.101$^{***}$ & +0.022 & +0.010$^{**}$ & +0.026 & $-$0.027$^{**}$ & 2\% \\
TLP on all digit tokens (port), tendency t & 3 & 62 & 1.00 & $-$0.142$^{***}$ & $-$0.260$^{***}$ & $-$0.142$^{***}$ & $-$0.144$^{***}$ & +0.016 & +0.017$^{***}$ & +0.052$^{*}$ & $-$0.057$^{***}$ & 13\% \\
TLP on all digit tokens (port), tendency t & 5 & 63 & 1.00 & $-$0.214$^{***}$ & $-$0.376$^{***}$ & $-$0.184$^{***}$ & $-$0.236$^{***}$ & +0.056$^{**}$ & +0.062$^{***}$ & +0.297$^{***}$ & $-$0.177$^{***}$ & 38\% \\
TLP on all digit tokens (port), tendency t & 10 & 60 & 1.00 & $-$0.256$^{***}$ & $-$0.409$^{***}$ & $-$0.230$^{***}$ & $-$0.285$^{***}$ & +0.115$^{***}$ & +0.151$^{***}$ & +0.591$^{***}$ & $-$0.370$^{***}$ & 45\% \\
TLP on all digit tokens (port), tendency t & 20 & 61 & 1.00 & $-$0.258$^{***}$ & $-$0.427$^{***}$ & $-$0.240$^{***}$ & $-$0.293$^{***}$ & +0.129$^{***}$ & +0.201$^{***}$ & +0.615$^{***}$ & $-$0.395$^{***}$ & 41\% \\
TLP on numeric cells only, tendency t & 3 & 63 & 1.00 & $-$0.133$^{***}$ & $-$0.249$^{***}$ & $-$0.132$^{***}$ & $-$0.175$^{***}$ & +0.014 & +0.015$^{***}$ & +0.029 & $-$0.036$^{**}$ & 11\% \\
TLP on numeric cells only, tendency t & 5 & 62 & 1.00 & $-$0.190$^{***}$ & $-$0.373$^{***}$ & $-$0.176$^{***}$ & $-$0.223$^{***}$ & +0.063$^{**}$ & +0.057$^{***}$ & +0.028$^{**}$ & $-$0.052$^{***}$ & 13\% \\
TLP on numeric cells only, tendency t & 10 & 62 & 1.00 & $-$0.219$^{***}$ & $-$0.403$^{***}$ & $-$0.201$^{***}$ & $-$0.276$^{***}$ & +0.107$^{***}$ & +0.150$^{***}$ & +0.071$^{**}$ & $-$0.101$^{***}$ & 32\% \\
TLP (all digits) tuned per split: smallest t with LevAtt AUC < 0.55 &  & 63 & 1.00 & $-$0.253$^{***}$ & $-$0.429$^{***}$ & $-$0.259$^{***}$ & $-$0.235$^{***}$ & +0.075$^{***}$ & +0.076$^{***}$ & +0.319$^{***}$ & $-$0.214$^{***}$ & 41\% \\
TLP (numeric cells) tuned per split: smallest t with LevAtt AUC < 0.55 &  & 63 & 1.00 & $-$0.210$^{***}$ & $-$0.380$^{***}$ & $-$0.226$^{***}$ & $-$0.254$^{***}$ & +0.081$^{***}$ & +0.071$^{***}$ & +0.059$^{**}$ & $-$0.057$^{***}$ & 24\% \\
\bottomrule
\end{tabular}
\end{adjustbox}
\end{table*}